\documentclass[preprint,12pt,authoryear]{elsarticle}

\usepackage{color}
\usepackage{algorithm}
\usepackage{algorithmic}
\usepackage{float}

\usepackage{natbib}
\usepackage[
colorlinks=true,
citecolor=blue,
linkcolor=black,
urlcolor=blue
]{hyperref}

\usepackage{amsthm}
\usepackage{amsmath}
\usepackage{amsfonts}
\usepackage{amssymb}
\usepackage{amsbsy}

\usepackage{booktabs}    
\usepackage{tabularx}
\usepackage{array}
\usepackage{multirow}    
\usepackage{graphicx}    
\usepackage{adjustbox}   

\usepackage{mathrsfs}
\usepackage[pass]{geometry}

\newtheorem{theorem}{Theorem}
\newtheorem{proposition}[theorem]{Proposition}
\newtheorem{lemma}[theorem]{Lemma}
\newtheorem{corollary}[theorem]{Corollary}

\theoremstyle{definition}

\newtheorem{remark}{Remark}

\newtheorem{assumption}{\textit{Assumption}} 

\journal{XXX}

\begin{document}

\begin{frontmatter}



\title{Hilbert--Schmidt Fr\'echet Index Regression for Metric-Space Responses} 


\author[sustech]{Xin Chen\corref{cor1}}

\cortext[cor1]{Corresponding author.
Email: \texttt{chenx8@sustech.edu.cn}}

\author[sustech]{Yangzhou Chen}

\author[hku]{Shuaida He}

\author[swufe]{Jia Zhang}

\nonumnote{All authors contributed equally and are listed alphabetically
by surname.}

\address[sustech]{Department of Statistics and Data Science,
Southern University of Science and Technology}

\address[hku]{School of Computing and Data Science,
The University of Hong Kong}

\address[swufe]{School of Statistics and Data Science,
Southwestern University of Finance and Economics}


\begin{abstract}

    Single index models alleviate the curse of dimensionality while
retaining flexible regression relationships through an interpretable
scalar index. For metric space responses, mean-based approaches may
miss distributional changes and require repeated local regression fits.
    We propose Hilbert--Schmidt Fr\'echet Index Regression (HFIR), an integrated framework for estimation, inference, and prediction when the full conditional distribution depends on one linear index. HFIR estimates the direction by maximizing the Hilbert--Schmidt independence criterion using pairwise kernel evaluations, avoiding repeated Fr\'echet mean estimation.
    We establish identification, consistency, and asymptotic normality under suitable conditions, accounting for estimated predictor standardization.
    We also develop feasible Wald inference and a uniform convergence rate for Fr\'echet prediction based on the estimated index. 
    Simulations demonstrate stable directional recovery and satisfactory inferential performance. An application to household expenditure compositions reveals patterns associated with housing tenure and lifecycle characteristics that persist in the test quarter, with modest predictive gains.

\end{abstract}

%


\end{frontmatter}



\section{Introduction}
\label{sec:introduction}

Single index models provide a flexible approach to regression and dimension reduction. They assume that the effect of a possibly high dimensional predictor $X\in\mathbb R^p$ can be summarized by a scalar index $X^\top\beta_0$. The relationship between the index and the response remains largely unspecified. Single index models have a long history in econometrics and statistics, with extensive work on estimation and inference \citep{manski1985semiparametric,cosslett1983distribution,stoker1986consistent,han1987non,hardle1989investigating,powell1989semiparametric,horowitz1992smoothed,sherman1993limiting,ichimura1993semiparametric,klein1993efficient,newey1993efficiency}. Subsequent research developed smoothing methods, estimation procedures, and asymptotic theory for single index and partially linear single index models \citep{hardle1993optimal,hardle1993sensitive,horowitz1996direct,carroll1997generalized,hristache2001direct,yu2002penalized,xia2006semi,zhu2006empirical,kuchibhotla2020efficient}. 
The single index structure reduces a multivariate nonparametric regression problem to a one dimensional problem while retaining flexibility in the regression relationship.

Many modern responses take values in non-Euclidean spaces. Examples include probability distributions, covariance matrices, networks, shapes, trajectories, and compositions \citep{marron2014overview}. Fr\'echet regression provides a general framework for regression with metric space responses \citep{petersen2019frechet}. Local Fr\'echet regression further allows flexible regression with a scalar predictor \citep{chen2022uniform}. Single index Fr\'echet regression extends these ideas to high dimensional predictors \citep{bhattacharjee2023single,ghosal2023frechet}. These methods model the conditional Fr\'echet mean through a scalar index and provide a flexible approach to conditional location estimation.

The conditional distribution of a metric space response may vary with the predictors through dispersion, mixture structure, or anisotropy. These changes can occur even when the conditional Fr\'echet mean remains constant. In such cases, the conditional mean provides no information about the direction governing the distributional changes. This raises the question of how to estimate an index direction using information from the full conditional distribution.

There is also a computational challenge. Existing single index Fr\'echet regression methods evaluate candidate directions through fitted conditional Fr\'echet means. Each update of the index direction requires repeated local Fr\'echet regression. This nested optimization can be computationally demanding~\citep{ghosal2023frechet}, especially when computing Fr\'echet means requires numerical optimization over the response space.


This distributional perspective is central to sufficient dimension
reduction (SDR), which seeks a low-dimensional projection of $X$
that preserves all information about the conditional distribution
of $Y$ given $X$ \citep{li1991sliced,xia2002adaptive,cook2007fisher}. Recent work extends SDR to metric space responses \citep{ying2022frechet,zhang2024dimension,ying2025distance,huang2026frechet}.
The primary focus of these methods is on recovering a sufficient
subspace, while in single-index models, inference on the index direction
is also a central objective. Once its scale and sign are fixed,
confidence intervals and hypothesis tests for individual
coefficients and their linear combinations allow researchers to
assess predictor contributions and evaluate scientifically
meaningful restrictions on the index. Recovering a sufficient
subspace alone does not provide such uncertainty quantification.
This motivates our focus on feasible estimation and inference for a single
direction that captures the conditional distribution of a
metric space response.

Specifically, we study the single index model $Y\perp X\mid X^\top\beta_0$, where $Y$ takes values in a metric space $(\Omega,d)$. The conditional distribution of $Y$ given $X$ depends on $X$ only through $X^\top\beta_0$. The parameter of interest is a single direction $\beta_0$ that summarizes the conditional information about the response. This formulation allows the index to affect the conditional distribution through location, dispersion, and other distributional features. 
Our objective is to develop methods for estimating the single
index direction $\beta_0$ and conducting inference on its
individual components and linear combinations.
In particular, we seek feasible confidence intervals and
hypothesis tests that quantify uncertainty in predictor
contributions to the index.

To address these questions, we propose \emph{Hilbert--Schmidt Fr\'echet Index Regression} (HFIR). HFIR extends the HSIC approach to single index estimation developed for real responses~\citep{zhang2015direction} to responses in metric spaces. Let $Z$ denote the standardized predictor. We estimate the index direction by maximizing the Hilbert--Schmidt independence criterion (HSIC)~\citep{gretton2005measuring} between $Z^\top\theta$ and $Y$ over the unit sphere. The empirical criterion involves only pairwise kernel evaluations and avoids repeated local Fr\'echet regression during direction estimation. Once the direction is estimated, local Fr\'echet regression can be applied to the estimated index for prediction.

Extending this approach to metric space responses raises several theoretical challenges. The original identification argument relies on the joint characteristic function of the index and the response. A general metric space lacks the linear structure required for this representation. We address this difficulty by representing the response through a centered feature map in a reproducing kernel Hilbert space. This allows us to apply Fourier analysis to the scalar index while accommodating the geometry of the response through a suitable kernel.

A further difficulty concerns the identification of the structural direction. Characteristic kernels allow HSIC to detect dependence between a given projection and the response. However, several projections can be dependent on the response, and their population HSIC values must be compared. Under an independence condition on the orthogonal components of the standardized predictor, a departure from the structural direction introduces independent noise and rescales the structural index. The noise attenuates the dependence signal, while rescaling changes the frequencies at which this signal is evaluated. We develop spectral conditions that control these two effects and ensure that the structural direction uniquely maximizes population HSIC up to sign.

The paper makes three main contributions. First, we establish sufficient conditions for population identification and prove consistency of the feasible HFIR estimator for metric space responses. We also construct a spherical example in which the conditional Fr\'echet mean is constant across all predictor values. In this example, variation in conditional dispersion alone allows HFIR to identify the structural direction. Second, we establish asymptotic normality and derive an influence function representation that accounts for estimated predictor whitening and the transformation back to the original predictor scale. We develop a consistent covariance estimator and feasible Wald tests for individual coefficients and joint linear restrictions. Third, we establish a uniform convergence rate for local Fr\'echet prediction based on the estimated index. Our analysis controls the Fr\'echet estimator uniformly over both the index direction and the evaluation point. This allows us to separate the smoothing error from the additional error due to direction estimation.

Simulations assess direction recovery, Fr\'echet prediction, and the
finite-sample behavior of the Wald procedure. HFIR performs stably across
the mechanisms considered, with particularly clear gains in direction
estimation under quadratic links and mixture bifurcation. An application
to household expenditure compositions illustrates the full framework:
the estimated index captures a pattern of lower housing shares and higher
transportation and health care shares, Wald inference supports its
association with housing tenure and lifecycle characteristics, and
prediction is evaluated in the test quarter. The expenditure patterns
persist in that quarter, alongside modest predictive gains in held-out
households.

The remainder of the paper is organized as follows. Section~\ref{sec:hfir} introduces the HFIR model, the population HSIC criterion, the response kernels, and the feasible estimator, and gives sufficient conditions for identification. Section~\ref{sec:theory} establishes consistency and asymptotic normality. Section~\ref{sec:prediction} develops the theory for Fr\'echet prediction based on the estimated index. Section~\ref{sec:simulation} presents the simulation results. Section~\ref{sec:realdata} reports the household consumption application. The final section concludes. All proofs and technical arguments are provided in the Supplementary Appendix, together with numerical and analytical checks of the spectral identification condition.

\section{HFIR Model and Estimation}
\label{sec:hfir}

This section introduces the HFIR model and estimator. We first state the structural single-index model and standardize the predictors. We then define the population HSIC criterion, establish sufficient conditions for identification, and specify response kernels. Finally, we give the feasible estimator and its numerical implementation.

\subsection{Fr\'echet Single-Index Model}
\label{subsec:hfir-model}

Let $X\in\mathbb R^p$ and let $Y$ take values in a totally bounded metric space $(\Omega,d)$. We observe i.i.d. copies $\{(X_i,Y_i)\}_{i=1}^n$ of $(X,Y)$, with fixed $p$. We assume that the dependence of $Y$ on $X$ is summarized by a single linear index,
\[
Y\perp X\mid X^\top\beta_0,\qquad \beta_0\in\mathbb S^{p-1}.
\]
Here $\mathbb S^{p-1}=\{\beta\in\mathbb R^p:\|\beta\|=1\}$. Equivalently, the conditional distribution of $Y$ given $X$ depends on $X$ only through $X^\top\beta_0$. We normalize $\|\beta_0\|=1$ and impose the orientation convention $\beta_{0,1}>0$. Let $\Theta_\beta=\{\beta\in\mathbb S^{p-1}:\beta_1\geq0\}$.

Let $\mu_X=E(X)$ and $\Sigma_X=\operatorname{Var}(X)$, where $\Sigma_X$ is positive definite, and set $Z=\Sigma_X^{-1/2}(X-\mu_X)$. By the standard affine equivariance of sufficient dimension reduction \citep[Section~2.1]{ma2013efficient}, we reparametrize the index direction on the standardized predictor scale. To fix its orientation, assume $e_1^\top\Sigma_X^{1/2}\beta_0\neq0$, set $s_0=\operatorname{sign}(e_1^\top\Sigma_X^{1/2}\beta_0)$, and define
\[
\theta_0=s_0\frac{\Sigma_X^{1/2}\beta_0}{\|\Sigma_X^{1/2}\beta_0\|},\qquad \Theta_\theta=\{\theta\in\mathbb S^{p-1}:\theta_1\geq0\}.
\]
The sign convention gives $\theta_{0,1}>0$, and the identity
$
X^\top\beta_0=\mu_X^\top\beta_0+s_0\|\Sigma_X^{1/2}\beta_0\|Z^\top\theta_0
$
shows that the model is equivalently 
$$Y\perp Z\mid Z^\top\theta_0,$$ regardless of the geometry of the response space. We estimate $\theta_0$ over $\Theta_\theta$ and recover the direction on the original predictor scale via
\[
\beta_0=s_0\frac{\Sigma_X^{-1/2}\theta_0}{\|\Sigma_X^{-1/2}\theta_0\|}.
\]

\begin{remark}[Relation to mean-based single index models]
\label{rem:mean_index_relation}
When the conditional Fr\'echet mean $h_\oplus(x)$ exists and is unique, our model implies $h_\oplus(x)=g_\oplus(x^\top\beta_0)$ for some link $g_\oplus$. The mean-based single index models~\citep{bhattacharjee2023single,ghosal2023frechet} therefore target the same direction $\beta_0$ whenever this mean representation is identifiable under the same scale and sign normalization. A continuous, nonconstant mean function on a bounded convex predictor support with nonempty interior provides a sufficient setting~\citep[Proposition~1]{bhattacharjee2023single}.

The conditional distribution may also vary through dispersion or shape while the conditional Fr\'echet mean remains constant. In this case, the conditional mean provides no information about the index direction. Proposition~\ref{prop:constant_frechet_mean} in Supplementary Appendix~\ref{app:hsic_identification} gives a spherical example in which the conditional dispersion varies with the index and the population HFIR criterion uniquely identifies the structural direction up to sign.
\end{remark}

\subsection{Population HSIC Criterion and Response Kernels}
\label{subsec:hfir-population}
\label{subsec:spherical_kernel}

The model in Section~\ref{subsec:hfir-model} motivates estimating $\theta_0$ through dependence between a candidate index $U_\theta=Z^\top\theta$ and $Y$. We first introduce HSIC in its general form, then specify the kernels and population criterion used in HFIR.

\paragraph{HSIC and independence}
Let $U$ be a random element, and let $k$ and $l$ be measurable positive definite kernels on the spaces of $U$ and $Y$, with separable reproducing kernel Hilbert spaces $\mathcal H_k$ and $\mathcal H_l$. Write $\phi(u)=k(u,\cdot)$ and $\psi(y)=l(y,\cdot)$ for their feature maps, and let $\mu_U=E\{\phi(U)\}$ and $\mu_Y=E\{\psi(Y)\}$. When the required expectations exist, the cross-covariance operator and HSIC are defined by
\[
\begin{aligned}
&C_{UY}=E\big[(\phi(U)-\mu_U)\otimes(\psi(Y)-\mu_Y)\big],\\
&~~~~~~~~\operatorname{HSIC}_{k,l}(U,Y)=\|C_{UY}\|_{\mathrm{HS}}^2,
\end{aligned}
\]
where $\otimes$ denotes the tensor product and $\|\cdot\|_{\mathrm{HS}}$ is the Hilbert--Schmidt norm \citep{gretton2005measuring}. 
For independent copies $(U_i,Y_i)$, $i=1,2,3$, of $(U,Y)$, the equivalent kernel representation is
\[
\begin{aligned}
    \operatorname{HSIC}_{k,l}(U,Y)
    ={}&E\!\left[k(U_1,U_2)l(Y_1,Y_2)\right]\\
    &+E\!\left[k(U_1,U_2)\right]E\!\left[l(Y_1,Y_2)\right]-2E\!\left[k(U_1,U_2)l(Y_1,Y_3)\right].
\end{aligned}
\]

HSIC is nonnegative, and independence implies that it is zero. The converse requires additional properties of the kernels. For random elements in separable metric spaces, bounded characteristic kernels guarantee that $\operatorname{HSIC}_{k,l}(U,Y)=0$ if and only if $U\perp Y$ \citep[Theorem~3(i)]{szabo2018characteristic}. Thus the characteristic property ensures detection of general dependence.

\paragraph{HFIR criterion and identification}
For HFIR, we choose the Gaussian kernel $k$ with bandwidth one on the scalar index and fix a bounded characteristic positive definite response kernel $l$. For $\theta\in\mathbb R^p$, the induced kernel on the predictors is
\[
k_\theta(z,z')=k(\theta^\top z,\theta^\top z')
=\exp\left\{-\frac12[\theta^\top(z-z')]^2\right\}.
\]
For $\theta\in\Theta_\theta$, standardization gives $\operatorname{Var}(U_\theta)=1$, so this bandwidth compares candidate indices on a common scale. We define the population objective by
\[
M(\theta)=\operatorname{HSIC}_{k,l}(Z^\top\theta,Y).
\]
Its three-term expression is obtained above by setting $U_i=Z_i^\top\theta$. These kernel choices ensure that $M(\theta)=0$ exactly when the candidate index and response are independent.

Motivated by this dependence characterization, HFIR targets a maximizer of $M(\theta)$ over $\Theta_\theta$. The next theorem gives sufficient conditions under which this maximizer equals the structural direction $\theta_0$:
\[
\theta_0 =\operatorname*{arg\,max}_{\theta\in\Theta_\theta}M(\theta).
\]

\begin{theorem}
    \label{thm:hsic_identification}
    Let $(\Omega,d)$ be a metric space equipped with a bounded characteristic positive definite kernel $l$. Let $Q=(\theta_0,Q_2)$ be an orthogonal matrix, where $\theta_0\in\Theta_\theta$, $Q_2^\top\theta_0=0$, and $Q_2^\top Q_2=I_{p-1}$. Suppose that $Y\perp Z\mid Z^\top\theta_0$, $\theta_0^\top Z\perp Q_2^\top Z$, and $Y\not\perp Z^\top\theta_0$. Suppose further that the spectral condition stated in Assumption~\ref{ass:spectral_identification} in Supplementary Appendix~\ref{app:hsic_identification} holds. Then $M(\theta)\leq M(\theta_0)$ for $\theta\in\mathbb S^{p-1}$, with equality if and only if $\theta=\pm\theta_0$. Consequently, under the orientation convention $\theta_{0,1}>0$, $\theta_0=\operatorname*{arg\,max}_{\theta\in\Theta_\theta}M(\theta)$.
\end{theorem}

The condition $\theta_0^\top Z\perp Q_2^\top Z$ separates variation along the structural index from variation in orthogonal directions. Together with the spectral condition, it provides a sufficient route to identification. 

\paragraph{Response kernels}
The criterion and identification result above apply to any response kernel satisfying the stated requirements. One general construction is available when $\Omega$ is compact and admits a continuous injective map $\varphi$ into a separable Hilbert space $\mathcal H$. For $\gamma>0$, the kernel
\[
l_{\gamma,\varphi}(y,y')
=\exp\left\{-\gamma\|\varphi(y)-\varphi(y')\|_{\mathcal H}^2\right\}
\]
is bounded, positive definite, and universal, and hence characteristic \citep{christmann2010universal,sriperumbudur2011universality}. On compact response domains, examples of $\varphi$ include the identity map for Euclidean vectors, the quantile-function map into $L^2(0,1)$ for univariate distributions with finite second moments, and the matrix logarithm with the Frobenius norm for symmetric positive definite matrices; see also \citet{zhang2024dimension}. A kernel constructed from a metric must be shown to be positive definite and characteristic; these properties do not follow from the metric axioms alone.

Our simulations and household expenditure application concern the positive-spherical response space
\[
\mathbb S_{+}^{q-1}=\{y\in\mathbb R^q:\|y\|=1,\ y_j\geq0,\ j=1,\ldots,q\},
\]
equipped with the geodesic distance $d_{\mathbb S}(y,y')=\arccos(y^\top y')$. 
A composition $w=(w_1,\ldots,w_q)^\top$, with $w_j\geq0$ and $\sum_jw_j=1$, is represented on this sphere by $y=(\sqrt{w_1},\ldots,\sqrt{w_q})^\top$. For $\gamma>0$, we adopt the geodesic Laplacian kernel studied by \citet{zhang2024dimension}, restricted to $\mathbb S_{+}^{q-1}$:
\[
l_\gamma(y,y')=\exp\{-\gamma d_{\mathbb S}(y,y')\}
=\exp\{-\gamma\arccos(y^\top y')\}.
\]
The next lemma is a consequence of \citet[Proposition~4]{zhang2024dimension}, obtained by restricting the universal spherical kernel to the closed subset $\mathbb S_{+}^{q-1}$. We provide a direct proof in Supplementary Appendix~\ref{app:geodesic_kernel} for completeness.

\begin{lemma}
    \label{lem:geodesic_kernel_universal}
    For every $\gamma>0$, $l_\gamma$ is a continuous positive definite kernel on $\mathbb S_{+}^{q-1}$, and its reproducing kernel Hilbert space is dense in $C(\mathbb S_{+}^{q-1})$ under the uniform norm. Consequently, $l_\gamma$ is universal and characteristic.
\end{lemma}

With this response kernel, the conditions of Theorem~\ref{thm:hsic_identification} ensure identification of $\theta_0$. The next subsection constructs the sample counterpart of $M(\theta)$ and the feasible estimator.

\subsection{Feasible Estimation and Computation}
\label{subsec:hfir_estimator}

Given observations $\{(X_i,Y_i)\}_{i=1}^n$, define $\bar X=n^{-1}\sum_{i=1}^nX_i$, $\widehat\Sigma_X=n^{-1}\sum_{i=1}^n(X_i-\bar X)(X_i-\bar X)^\top$, and $\widehat Z_i=\widehat\Sigma_X^{-1/2}(X_i-\bar X)$. For $\theta\in\Theta_\theta$, let $L_{ij}=l(Y_i,Y_j)$, $H=I_n-n^{-1}\mathbf 1_n\mathbf 1_n^\top$, and
\[
\widehat K_{\theta,ij}
=\exp\left\{-\frac12[\theta^\top(\widehat Z_i-\widehat Z_j)]^2\right\}.
\]
The empirical HFIR criterion and standardized estimator are
\[
\widehat M_n(\theta)=\frac1{n^2}\operatorname{tr}(\widehat K_\theta HLH),\qquad
\widehat\theta\in\operatorname*{arg\,max}_{\theta\in\Theta_\theta}\widehat M_n(\theta).
\]
Letting $\widehat v=\widehat\Sigma_X^{-1/2}\widehat\theta$, the estimated direction on the original predictor scale is
\[
\widehat\beta
=\operatorname{sign}(e_1^\top\widehat v)\frac{\widehat v}{\|\widehat v\|},
\]
with fitted indices $\widehat\eta_i=X_i^\top\widehat\beta$.

To compute $\widehat\theta$, write $\widetilde L=HLH$, $d_{ij}(\theta)=\theta^\top(\widehat Z_i-\widehat Z_j)$, and $K_{ij}(\theta)=\exp\{-d_{ij}^2(\theta)/2\}$. The Euclidean gradient is
\[
\nabla\widehat M_n(\theta)
=-\frac{1}{n^2}\sum_{i,j=1}^n
\widetilde L_{ij}K_{ij}(\theta)d_{ij}(\theta)
(\widehat Z_i-\widehat Z_j),
\]
and the Riemannian gradient is $\operatorname{grad}\widehat M_n(\theta)=(I_p-\theta\theta^\top)\nabla\widehat M_n(\theta)$. For a tangent direction $g$, updates use
\[
\operatorname{Exp}_{\theta}(\alpha g)
=\cos(\alpha\|g\|)\theta
+\sin(\alpha\|g\|)g/\|g\|.
\]
We use $S$ starting values and at most $T$ iterations per start. The remaining parameters control convergence and the Armijo line search. Algorithm~\ref{alg:hfir_estimation} summarizes the computation.

\begin{algorithm}[t]
    \caption{Computation of the HFIR estimator}
    \label{alg:hfir_estimation}
    \begin{algorithmic}[1]
        
        \item[\textbf{Input:}]
        $X$, $L$, $S$, $T$, $\varepsilon_g$, $\varepsilon_f$,
        $\alpha_0$, $\rho$, $c$, $\alpha_{\min}$
        
        \STATE Compute $\bar X$, $\widehat\Sigma_X$, $\widehat Z_i=\widehat\Sigma_X^{-1/2}(X_i-\bar X)$, and $\widetilde L=HLH$
        \STATE Generate $S$ random starting directions $\theta_s^{(0)}\in\mathbb S^{p-1}$
        \FOR{$s=1,\ldots,S$}
        \STATE Set $\theta\leftarrow\theta_s^{(0)}$ and $m\leftarrow\widehat M_n(\theta)$
        \FOR{$t=1,\ldots,T$}
        \STATE Compute $g=\operatorname{grad}\widehat M_n(\theta)$; stop if $\|g\|<\varepsilon_g$
        \STATE Starting from $\alpha=\alpha_0$, shrink $\alpha\leftarrow\rho\alpha$ until $\widehat M_n\{\operatorname{Exp}_{\theta}(\alpha g)\}\geq m+c\alpha\|g\|^2$; stop if $\alpha<\alpha_{\min}$
        \STATE Set $\theta_{\rm new}=\operatorname{Exp}_{\theta}(\alpha g)$, $m_{\rm new}=\widehat M_n(\theta_{\rm new})$, $r=|m_{\rm new}-m|/(|m|+\varepsilon)$
        \STATE Update $(\theta,m)\leftarrow(\theta_{\rm new},m_{\rm new})$; stop if $r<\varepsilon_f$
        \ENDFOR
        \STATE Orient $\theta$ to have positive first coordinate and store $(\widehat\theta_s,m_s)=(\theta,m)$
        \ENDFOR
        \STATE Set $s^\ast=\operatorname*{arg\,max}_{1\leq s\leq S}m_s$ and $\widehat\theta=\widehat\theta_{s^\ast}$
        \STATE Set $\widehat v=\widehat\Sigma_X^{-1/2}\widehat\theta$ and $\widehat\beta=\operatorname{sign}(e_1^\top\widehat v)\widehat v/\|\widehat v\|$
        
        \item[\textbf{Output:}]
        $\widehat\theta$ and $\widehat\beta$
        
    \end{algorithmic}
\end{algorithm}


\section{Large-Sample Theory}
\label{sec:theory}

This section establishes consistency and asymptotic normality of the feasible HFIR estimator. We first state the regularity conditions, including the high-level identification condition supported by Theorem~\ref{thm:hsic_identification}, and then derive the large-sample results.

\begin{assumption}
    \label{ass:moment}
    The covariance matrix $\Sigma_X$ is positive definite, $E\|X\|^4<\infty$, and $e_1^\top\Sigma_X^{1/2}\beta_0\neq0$.
\end{assumption}

\begin{assumption}
    \label{ass:identification}
    For every $\varepsilon>0$, $\sup_{\theta\in\Theta_\theta:\|\theta-\theta_0\|\geq\varepsilon}M(\theta)<M(\theta_0)$.
\end{assumption}

\begin{assumption}
    \label{ass:Local curvature}
    Let $Q=(\theta_0,Q_2)$ be orthogonal with $Q_2^\top\theta_0=0$ and $Q_2^\top Q_2=I_{p-1}$. For $\|u\|<1$, define $\theta(u)=\theta_0\sqrt{1-\|u\|^2}+Q_2u$ and $m(u)=M\{\theta(u)\}$. Assume $J=-\nabla_u^2m(0)\succ0$.
\end{assumption}

Assumption~\ref{ass:moment} provides the moment conditions needed for standardization and the stochastic expansions below. Assumption~\ref{ass:identification} gives global separation of the population maximizer. Assumption~\ref{ass:Local curvature} requires local strict concavity along the tangent space at $\theta_0$.

\subsection{Consistency}
\label{subsec:identification-consistency}

We first establish consistency under the moment and global identification conditions.

\begin{theorem}
    \label{thm:beta_consistency}
    Under Assumptions~\ref{ass:moment} and~\ref{ass:identification}, the feasible HFIR estimator satisfies $\widehat\theta\xrightarrow{p}\theta_0$ and $\widehat\beta\xrightarrow{p}\beta_0$.
\end{theorem}

The result remains valid when both $\mu_X$ and $\Sigma_X$ are estimated from the data. Thus the use of feasible standardized predictors $\widehat Z_i$ does not alter consistency of either the standardized direction or the direction on the original predictor scale.

\subsection{Asymptotic Normality and Inference}
\label{subsec:asymptotic-inference}

We next derive the first-order distribution of the feasible estimator. The expansion accounts for estimation of the whitening transformation $\Sigma_X^{-1/2}$.

Let $A_0=\Sigma_X^{-1/2}$, $r_0=\|A_0\theta_0\|$, and $P_{\beta_0}=I_p-\beta_0\beta_0^\top$. The influence function of $\widehat\beta$ is
\[
\xi_\beta(X,Y)
=
\frac{s_0}{r_0}P_{\beta_0}
\left[
A_0Q_2J^{-1}Q_2^\top\phi(O)
+
\zeta_A(X)\theta_0
\right],
\]
where $O=(Z,Y)$. Here $\phi(O)$ is the first-order contribution from estimation of the HSIC criterion, while $\zeta_A(X)$ accounts for estimation of the whitening transformation $\Sigma_X^{-1/2}$. The second term is therefore specific to the feasible estimator and would disappear if the predictor standardization were known.

\begin{theorem}
    \label{thm:beta_asymptotic_normality}
    Under Assumptions~\ref{ass:moment}, \ref{ass:identification}, and~\ref{ass:Local curvature},
    \[
    \sqrt n(\widehat\beta-\beta_0)=\frac1{\sqrt n}\sum_{i=1}^n\xi_\beta(X_i,Y_i)+o_p(1),
    \]
    and consequently $\sqrt n(\widehat\beta-\beta_0)\overset{d}{\longrightarrow}N_p(0,\Sigma_\beta)$, where $\Sigma_\beta=\operatorname{Var}\{\xi_\beta(X,Y)\}$.
\end{theorem}

The influence function has two sources of variation: estimation of the HSIC
index direction and estimation of the predictor standardization. This
representation also makes feasible inference on the original-scale index
coefficients possible.

Let $\widehat\xi_{\beta,i}$ denote the feasible plug-in estimate of
$\xi_\beta(X_i,Y_i)$ and define
\[
\bar\xi_\beta
=
\frac1n\sum_{i=1}^n\widehat\xi_{\beta,i},
\qquad
\widehat\Sigma_\beta
=
\frac1n\sum_{i=1}^n
(\widehat\xi_{\beta,i}-\bar\xi_\beta)
(\widehat\xi_{\beta,i}-\bar\xi_\beta)^\top.
\]

\begin{theorem}
    \label{thm:feasible_wald_inference}
    Suppose the conditions of
    Theorem~\ref{thm:beta_asymptotic_normality} hold. Then
    \[
    \widehat\Sigma_\beta\xrightarrow{p}\Sigma_\beta.
    \]
    Let $R\in\mathbb R^{d\times p}$ have row rank $d$, let $r\in\mathbb R^d$,
    and suppose $R\Sigma_\beta R^\top\succ0$. Under
    $H_0:R\beta_0=r$,
    \[
    W_n
    =
    n(R\widehat\beta-r)^\top
    (R\widehat\Sigma_\beta R^\top)^{-1}
    (R\widehat\beta-r)
    \overset{d}{\longrightarrow}
    \chi_d^2.
    \]
\end{theorem}

The theorem provides feasible standard errors and Wald tests for individual
coefficients and joint linear restrictions. These procedures are used in the
simulation study and empirical application.

\section{Fr\'echet Prediction after HFIR Reduction}
\label{sec:prediction}

Fr\'echet regression provides a regression framework for responses taking values in general metric spaces; see \citet{petersen2019frechet}. For nonparametric estimation with a scalar predictor, we build on the local Fr\'echet regression framework and its uniform theory developed by \citet{chen2022uniform}. The estimated HFIR direction reduces prediction with a $p$-dimensional covariate to one-dimensional Fr\'echet regression along the estimated index. We formalize this second-stage predictor and quantify the additional effect of estimating the index direction.

\subsection{Local Fr\'echet Predictor}
\label{subsec:frechet-predictor}

For a direction $\beta$, write $U_\beta=X^\top\beta$ and define
\[
\mathcal F(\omega,t,\beta)=E\{d^2(Y,\omega)\mid U_\beta=t\},\qquad m_\oplus(t,\beta)=\operatorname*{arg\,min}_{\omega\in\Omega}\mathcal F(\omega,t,\beta).
\]
The population prediction target is therefore $Y_\oplus(x)=m_\oplus(x^\top\beta_0,\beta_0)$. Let $\mathcal K_h(u)=h^{-1}\mathcal K(u/h)$. For $U_i(\beta)=X_i^\top\beta$, define
\[
\widehat\mu_j(t,\beta)=\frac1n\sum_{i=1}^n\mathcal K_h\{U_i(\beta)-t\}\{U_i(\beta)-t\}^j,\qquad j=0,1,2,
\]
and $\widehat\Delta(t,\beta)=\widehat\mu_0(t,\beta)\widehat\mu_2(t,\beta)-\widehat\mu_1^2(t,\beta)$. The local-linear weights are
\[
\widehat s_i(t,\beta)=\frac{\mathcal K_h\{U_i(\beta)-t\}\left[\widehat\mu_2(t,\beta)-\widehat\mu_1(t,\beta)\{U_i(\beta)-t\}\right]}{\widehat\Delta(t,\beta)},
\]
and the local Fr\'echet estimator is
\[
\widehat m_{\oplus,h}(t,\beta)=\operatorname*{arg\,min}_{\omega\in\Omega}\frac1n\sum_{i=1}^n\widehat s_i(t,\beta)d^2(Y_i,\omega).
\]
Using the HFIR estimate $\widehat\beta$, prediction at a new covariate value $x$ is $\widehat Y_\oplus(x)=\widehat m_{\oplus,h}(x^\top\widehat\beta,\widehat\beta)$. Algorithm~\ref{alg:hfir_prediction} summarizes the prediction step.

\begin{algorithm}[t]
    \caption{Fr\'echet prediction after HFIR reduction}
    \label{alg:hfir_prediction}
    \begin{algorithmic}[1]
        
        \item[\textbf{Input:}]
        $\{(X_i,Y_i)\}_{i=1}^n$, $\widehat\beta$,
        bandwidth $h$, target covariate $x$
        
        \STATE Compute $U_i=X_i^\top\widehat\beta$
        and $t=x^\top\widehat\beta$
        
        \STATE Compute $\widehat\mu_j(t,\widehat\beta)$,
        $j=0,1,2$, and the weights
        $\widehat s_i(t,\widehat\beta)$
        
        \STATE Set
        $\widehat Y_\oplus(x)=
        \operatorname*{arg\,min}_{\omega\in\Omega}
        n^{-1}\sum_{i=1}^n
        \widehat s_i(t,\widehat\beta)d^2(Y_i,\omega)$
        
        \item[\textbf{Output:}]
        $\widehat Y_\oplus(x)$
        
    \end{algorithmic}
\end{algorithm}

In implementation, $\widehat\beta$ is obtained by Algorithm~\ref{alg:hfir_estimation}, while the one-dimensional local Fr\'echet regression step in Algorithm~\ref{alg:hfir_prediction} is implemented using the R package \texttt{frechet}.

\subsection{Uniform Prediction Theory}
\label{subsec:prediction-theory}

Let $\mathcal N_0$ be a fixed compact neighborhood of $\beta_0$ relative to $\Theta_\beta$ and let $\mathcal T_\beta=\{x^\top\beta:x\in\mathcal X\}$.

\begin{assumption}
    \label{ass:prediction_target}
    For every $\beta\in\mathcal N_0$ and $t\in\mathcal T_\beta$, $m_\oplus(t,\beta)$ exists and is unique. Moreover, $E_\oplus(Y\mid X=x)=m_\oplus(x^\top\beta_0,\beta_0)$ for every $x\in\mathcal X$. The prediction region $\mathcal X$ is compact, and $\mathcal T_\beta$ is contained in a common compact interval $\mathcal T$ for every $\beta\in\mathcal N_0$.
\end{assumption}

\begin{assumption}
    \label{ass:smoothing}
    The kernel $\mathcal K$ is a symmetric and absolutely continuous probability density satisfying $\int |u|^4\mathcal K(u)\,du<\infty$ and $\int(1+|u|^2)|\mathcal K'(u)|\,du<\infty$. For every $\beta\in\mathcal N_0$, the densities $f_{U_\beta}$ and $f_{U_\beta\mid Y}(\cdot\mid y)$ exist and are twice continuously differentiable in their first argument, with
    \[
    \sup_{\beta\in\mathcal N_0}\sup_{u\in\mathbb R}\sup_{y\in\Omega}\left\{|\partial_u^\ell f_{U_\beta}(u)|+|\partial_u^\ell f_{U_\beta\mid Y}(u\mid y)|\right\}<\infty,\qquad \ell=0,1,2.
    \]
    Moreover, $\inf_{\beta\in\mathcal N_0}\inf_{t\in\mathcal T_\beta}f_{U_\beta}(t)>0$, and the bandwidth satisfies $h\to0$ and $nh^2/\{-\log h\}\to\infty$.
\end{assumption}

For the next condition, let $\mu_j(t,\beta)=E[\mathcal K_h(U_\beta-t)(U_\beta-t)^j]$, $\sigma_0^2(t,\beta)=\mu_0(t,\beta)\mu_2(t,\beta)-\mu_1^2(t,\beta)$, and
\[
S_h(u,t,\beta)=\frac{\mathcal K_h(u-t)\{\mu_2(t,\beta)-\mu_1(t,\beta)(u-t)\}}{\sigma_0^2(t,\beta)}.
\]
Define $\widetilde{\mathcal F}_h(\omega,t,\beta)=E\{S_h(U_\beta,t,\beta)d^2(Y,\omega)\}$ and $\widetilde m_{\oplus,h}(t,\beta)=\operatorname*{arg\,min}_{\omega\in\Omega}\widetilde{\mathcal F}_h(\omega,t,\beta)$.

\begin{assumption}
    \label{ass:frechet_separation}
    The smoothed population minimizer $\widetilde m_{\oplus,h}(t,\beta)$ exists and is unique for all sufficiently small $h$. For every $\varepsilon>0$,
    \[
    \inf_{\beta\in\mathcal N_0}\inf_{t\in\mathcal T_\beta}\inf_{d\{\omega,m_\oplus(t,\beta)\}>\varepsilon}\left[\mathcal F(\omega,t,\beta)-\mathcal F\{m_\oplus(t,\beta),t,\beta\}\right]>0,
    \]
    and
    \[
    \liminf_{h\to0}\inf_{\beta\in\mathcal N_0}\inf_{t\in\mathcal T_\beta}\inf_{d\{\omega,\widetilde m_{\oplus,h}(t,\beta)\}>\varepsilon}\left[\widetilde{\mathcal F}_h(\omega,t,\beta)-\widetilde{\mathcal F}_h\{\widetilde m_{\oplus,h}(t,\beta),t,\beta\}\right]>0.
    \]
    Moreover,
    \[
    P\left\{\widehat m_{\oplus,h}(t,\beta)\text{ exists and is unique for every }\beta\in\mathcal N_0,\ t\in\mathcal T_\beta\right\}\to1.
    \]
\end{assumption}

\begin{assumption}
    \label{ass:frechet_entropy}
    Let $N(\varepsilon,A,d)$ denote the covering number of $A\subset\Omega$. Assume
    \[
    \limsup_{r\downarrow0}\int_0^1\sup_{\beta\in\mathcal N_0}\sup_{t\in\mathcal T_\beta}\sqrt{1+\log N\!\left(rs,B_r\{m_\oplus(t,\beta)\},d\right)}\,ds<\infty.
    \]
\end{assumption}

\begin{assumption}
    \label{ass:frechet_curvature}
    There exist constants $c_1,c_2,r_1,r_2>0$ and $\kappa_1,\kappa_2>1$ such that, uniformly over $\beta\in\mathcal N_0$ and $t\in\mathcal T_\beta$,
    \[
    \mathcal F(\omega,t,\beta)-\mathcal F\{m_\oplus(t,\beta),t,\beta\}\geq c_1d\{\omega,m_\oplus(t,\beta)\}^{\kappa_1}
    \]
    whenever $d\{\omega,m_\oplus(t,\beta)\}<r_1$, and
    \[
    \widetilde{\mathcal F}_h(\omega,t,\beta)-\widetilde{\mathcal F}_h\{\widetilde m_{\oplus,h}(t,\beta),t,\beta\}\geq c_2d\{\omega,\widetilde m_{\oplus,h}(t,\beta)\}^{\kappa_2}
    \]
    whenever $d\{\omega,\widetilde m_{\oplus,h}(t,\beta)\}<r_2$.
\end{assumption}

\begin{assumption}
    \label{ass:link_stability}
    There exist $C<\infty$ and $0<\tau\leq1$ such that
    \[
    \sup_{x\in\mathcal X}d\!\left\{m_\oplus(x^\top\beta,\beta),m_\oplus(x^\top\beta_0,\beta_0)\right\}\leq C\|\beta-\beta_0\|^\tau
    \]
    for every $\beta\in\mathcal N_0$.
\end{assumption}

Assumptions~\ref{ass:prediction_target}--\ref{ass:frechet_curvature} follow the general structure of the existence, separation, entropy, and curvature conditions used in local Fr\'echet regression; see \citet{petersen2019frechet} and, for uniform convergence, \citet{chen2022uniform}. Assumption~\ref{ass:link_stability} is specific to the generated-index setting and controls the effect of estimating $\beta_0$. By Theorem~\ref{thm:beta_asymptotic_normality}, $\|\widehat\beta-\beta_0\|=O_p(n^{-1/2})$, so the resulting contribution is of order $n^{-\tau/2}$.

For any fixed $\varepsilon>0$, define
\[
a_n=\max\left\{h^{2/(\kappa_1-1)},(nh^2)^{-1/\{2(\kappa_2-1)+\varepsilon\}},\left(\frac{nh^2}{-\log h}\right)^{-1/\{2(\kappa_2-1)\}}\right\}.
\]

The next result adapts the uniform local Fr\'echet analysis of \citet{chen2022uniform} to a family indexed jointly by $(t,\beta)$.

\begin{theorem}
    \label{thm:uniform_frechet_rate}
    Under Assumptions~\ref{ass:moment}, \ref{ass:prediction_target}, and \ref{ass:smoothing}--\ref{ass:frechet_curvature},
    \[
    \sup_{\beta\in\mathcal N_0}\sup_{t\in\mathcal T_\beta}d\!\left\{\widehat m_{\oplus,h}(t,\beta),m_\oplus(t,\beta)\right\}=O_p(a_n).
    \]
\end{theorem}

Theorem~\ref{thm:uniform_frechet_rate} controls the second-stage smoothing error uniformly over both the index direction and the evaluation point. Combining this result with the first-stage rate gives the prediction rate for HFIR.

\begin{theorem}
    \label{thm:frechet_prediction_rate}
    Under Assumptions~\ref{ass:moment}, \ref{ass:identification}, \ref{ass:Local curvature}, and~\ref{ass:prediction_target}--\ref{ass:link_stability},
    \[
    \sup_{x\in\mathcal X}d\!\left\{\widehat Y_\oplus(x),Y_\oplus(x)\right\}=O_p\!\left(a_n+n^{-\tau/2}\right).
    \]
\end{theorem}

The two terms have different sources. The term $a_n$ is the local Fr\'echet smoothing error. The term $n^{-\tau/2}$ comes from estimating the HFIR direction. Thus the original $p$-dimensional prediction problem is reduced to one-dimensional smoothing, with an additional error from the estimated index.

\begin{corollary}
    \label{cor:frechet_prediction_rate}
    Suppose the conditions of Theorem~\ref{thm:frechet_prediction_rate} hold and $\kappa_1=\kappa_2=2$. For any fixed $\varepsilon>0$, the order-optimal bandwidth for the upper bound $a_n$ satisfies $h_n\asymp n^{-1/(6+2\varepsilon)}$, yielding $a_n=O\{n^{-1/(3+\varepsilon)}\}$ and
    \[
    \sup_{x\in\mathcal X}d\!\left\{\widehat Y_\oplus(x),Y_\oplus(x)\right\}=O_p\!\left(n^{-1/(3+\varepsilon)}+n^{-\tau/2}\right).
    \]
    If, in addition, $\tau=1$, then $\sup_{x\in\mathcal X}d\{\widehat Y_\oplus(x),Y_\oplus(x)\}=O_p\{n^{-1/(3+\varepsilon)}\}$.
\end{corollary}

\section{Monte Carlo Experiments}
\label{sec:simulation}

We conduct Monte Carlo experiments to examine the finite-sample performance of HFIR in index estimation, Fr\'echet prediction, and statistical inference. All experiments use sample size $n=200$ and spherical responses in $\mathbb S_{+}^{9}$. We consider ten single-index data-generating mechanisms. The first six combine two conventional spherical response mechanisms with three different link functions, whereas the remaining four allow the index to affect the response distribution through richer geometric and distributional mechanisms. For index estimation, we compare HFIR with the single-index Fr\'echet regression method (IFR) of \citet{bhattacharjee2023single}, the weighted inverse regression ensemble (WIRE) of \citet{ying2022frechet}, and the distance-covariance-based Fr\'echet sufficient dimension-reduction method (Fd-SDR) of \citet{huang2026frechet}. For prediction, we compare HFIR and IFR, which directly provide the corresponding Fr\'echet prediction estimators. Finally, we examine the finite-sample size and power of the HFIR Wald procedure under all ten data-generating mechanisms.

\subsection{Simulation Design}
\label{subsec:simulation_design}

All simulations use $n=200$, $p=12$, and $q=10$. We generate
\[
X_i\sim N_p(0,\Sigma),\qquad \Sigma_{jk}=0.2^{|j-k|},\qquad
\beta_0=\frac1{\sqrt5}(1,1,1,1,1,0,\ldots,0)^\top,
\]
and write $\eta_i=X_i^\top\beta_0$ and $\mu_0=q^{-1/2}\mathbf 1_q\in\mathbb S_+^{q-1}$.

\paragraph{Models 1--6: conventional single-index designs}
We combine two spherical response mechanisms with
\[
g(\eta)\in\{\eta,\sin(\eta),\eta^2\},\qquad
\widetilde g_i=\frac{g(\eta_i)}{\max_{1\leq j\leq n}|g(\eta_j)|},
\]
corresponding to the Linear, Sin, and Square designs.

For the \emph{Expmap} family, let $b$ be a fixed unit tangent vector at $\mu_0$. The conditional center moves along a fixed geodesic,
\[
\mu_i=\cos(0.30\widetilde g_i)\mu_0+\sin(0.30\widetilde g_i)b.
\]
Given $\mu_i$, draw $V_i$ uniformly over the unit tangent directions in $T_{\mu_i}\mathbb S^{q-1}$ and set
\[
Y_i=\cos(R_i)\mu_i+\sin(R_i)V_i,
\qquad
R_i=\min\left\{|N(0,0.10^2)|,\,
0.8\arcsin\!\left(\min_j\mu_{ij}\right)\right\}.
\]
The truncation keeps $Y_i$ in $\mathbb S_+^{q-1}$. This yields Expmap--Linear, Expmap--Sin, and Expmap--Square.

For the \emph{Radial-lognormal} family, let $a_j$ be equally spaced over $[-1,1]$ and generate
\[
Z_{ij}=0.30\widetilde g_i a_j+\varepsilon_{ij},
\qquad
\varepsilon_{ij}\overset{\mathrm{iid}}{\sim}N(0,0.10^2),
\]
followed by
\[
Y_{ij}
=
\frac{\exp(Z_{ij})}
{\{\sum_{k=1}^q\exp(2Z_{ik})\}^{1/2}}.
\]
The same three links yield Radial-lognormal--Linear, Radial-lognormal--Sin, and Radial-lognormal--Square.

\paragraph{Models 7--10: distributional and geometric designs}
Let
\[
u_i=\frac{\eta_i}{(\beta_0^\top\Sigma\beta_0)^{1/2}},
\]
and let $b_1,b_2,b_3$ be orthonormal tangent directions at $\mu_0$. For Models 7--9, isotropic spherical perturbations around a center $\mu_i$ are generated as
\[
Y_i=\cos(R_i)\mu_i+\sin(R_i)V_i,
\qquad
R_i=\min\left\{|N(0,\sigma_i^2)|,\,
0.8\arctan\!\left(\min_j\mu_{ij}\right)\right\},
\]
where $V_i$ is uniform over the unit tangent directions in $T_{\mu_i}\mathbb S^{q-1}$.

\emph{Model 7: Rotating center.}
The geodesic radius of the conditional center is fixed, while its direction rotates with the index:
\[
\mu_i
=
\cos(0.22)\mu_0
+
\sin(0.22)\{\cos(1.5u_i)b_1+\sin(1.5u_i)b_2\},
\qquad
\sigma_i=0.07.
\]

\emph{Model 8: Mixture bifurcation.}
Define
\[
\mu_\pm=\cos(0.23)\mu_0\pm\sin(0.23)b_1,
\]
and let the response be generated around $\mu_+$ with probability
\[
\pi(u_i)
=
0.10+
0.80\left[1+\exp\{-2(u_i^2-1)\}\right]^{-1},
\]
and around $\mu_-$ otherwise, with $\sigma_i=0.055$. Thus the primitive index-dependent mechanism is the mixture weight.

\emph{Model 9: Mean--dispersion.}
Both the conditional center and dispersion vary with the index:
\[
\mu_i
=
\cos\{0.11\tanh(u_i)\}\mu_0
+
\sin\{0.11\tanh(u_i)\}b_1,
\]
and
\[
\sigma_i
=
0.025+
0.14\left[1+\exp\{-2(u_i^2-1)\}\right]^{-1}.
\]

\emph{Model 10: Rotating anisotropy.}
The conditional center undergoes a mild geodesic location shift,
\[
\mu_i
=
\cos\{0.08\tanh(u_i)\}\mu_0
+
\sin\{0.08\tanh(u_i)\}b_1.
\]
The principal tangent directions rotate according to
\[
a_{1i}=\cos(1.5u_i)b_2+\sin(1.5u_i)b_3,\qquad
a_{2i}=-\sin(1.5u_i)b_2+\cos(1.5u_i)b_3,
\]
and
\[
w_i=\xi_{1i}a_{1i}+\xi_{2i}a_{2i}+\varepsilon_i,
\xi_{1i}\sim N(0,0.11^2),
\xi_{2i}\sim N(0,0.018^2),
\varepsilon_i\sim N_q(0,0.003^2I_q).
\]
Let
\[
\widetilde w_i=(I_q-\mu_i\mu_i^\top)w_i,\qquad
r_i=\|\widetilde w_i\|,\qquad
V_i=\widetilde w_i/r_i,
\]
and truncate the perturbation radius as
\[
R_i
=
\min\left\{
r_i,\,
0.8\arctan\!\left(\min_j\mu_{ij}\right)
\right\}.
\]
The response is then
\[
Y_i=\cos(R_i)\mu_i+\sin(R_i)V_i.
\]

The four additional models vary, respectively, the center direction, mixture weight, center and dispersion magnitude, and center and anisotropy orientation. All competing methods are applied to the same simulated sample within each Monte Carlo replication.

\subsection{Evaluation Criteria}
\label{subsec:simulation_criteria}

Because the single-index coefficient is a direction on the unit sphere, estimation accuracy is evaluated geometrically. For the $r$th Monte Carlo replication, let $\widehat\beta^{(r)}$ denote the estimated index direction. We use the angular and cosine errors
\[
A_\beta^{(r)}
=
\arccos
\left(
\left|
(\widehat\beta^{(r)})^\top\beta_0
\right|
\right),
\qquad
C_\beta^{(r)}
=
1-
\left|
(\widehat\beta^{(r)})^\top\beta_0
\right|.
\]
Both measures are invariant to the arbitrary sign of the single-index direction, and the angular error directly measures the geodesic discrepancy between the estimated and true directions.

For HFIR and IFR, fitted Fr\'echet prediction accuracy is evaluated using the intrinsic distance on the response sphere. Let
\[
\widehat Y_{\oplus,i}
=
\widehat m_{\oplus,h}
\left(
X_i^\top\widehat\beta,
\widehat\beta
\right)
\]
denote the fitted Fr\'echet response. We report the mean squared and mean absolute geodesic prediction errors,
\[
\operatorname{PMSE}
=
\frac1n
\sum_{i=1}^{n}
d_{\mathbb S}^2
\left(
Y_i,
\widehat Y_{\oplus,i}
\right),
\qquad
\operatorname{PMAE}
=
\frac1n
\sum_{i=1}^{n}
d_{\mathbb S}
\left(
Y_i,
\widehat Y_{\oplus,i}
\right).
\]
For each performance measure, we report the Monte Carlo mean and standard deviation across replications. Prediction errors are reported only for HFIR and IFR because WIRE and Fd-SDR do not directly provide the corresponding Fr\'echet prediction estimator used in our comparison.

\subsection{Estimation Results}
\label{subsec:simulation_estimation}

Table~\ref{tab:simulation_results_classic} reports the results for the six conventional designs. The main advantage of HFIR is its stability across different index links. Fd-SDR has the smallest directional errors under the two sinusoidal designs, and WIRE performs best under the two linear designs. Their performance, however, deteriorates sharply under the quadratic links. HFIR remains accurate in all six settings and has the smallest angular and cosine errors under both quadratic designs. This pattern is consistent with the distributional dependence target of HFIR, which does not require the index effect to be well represented by a particular conditional location structure.

The prediction results show a similar advantage. HFIR has smaller fitted Fr\'echet prediction errors than IFR in all six designs. The gains are especially large when IFR has difficulty recovering the index direction. For example, under the exponential-map sinusoidal design, PMSE decreases from $0.0448$ for IFR to $0.0086$ for HFIR. Thus the more stable directional recovery of HFIR also translates into more accurate Fr\'echet prediction.

\begin{table}[!htbp] 
    \centering
    \caption{Estimation and prediction performance for $n=200$ under the six conventional single-index models. Each entry reports the Monte Carlo mean with the standard deviation in parentheses. Smaller values indicate better performance. Prediction errors are reported only for HFIR and IFR.}
    \label{tab:simulation_results_classic}
    \renewcommand{\arraystretch}{1.15}
    \setlength{\tabcolsep}{5pt}
    \resizebox{\textwidth}{!}{
        \begin{tabular}{lllcccc}
            \toprule
            Model & Link & Method
            & Angle error
            & Cosine error
            & Prediction MSE
            & Prediction MAE \\
            \midrule
            
            \multirow{9}{*}{Expmap}
            & \multirow{4}{*}{Square}
            & HFIR & \textbf{0.2164 (0.0718)} & \textbf{0.0258 (0.0186)} & \textbf{0.0094 (0.0009)} & \textbf{0.0798 (0.0040)} \\ 
            & & IFR & 1.3798 (0.1389) & 0.8123 (0.1334) & 0.0119 (0.0011) & 0.0923 (0.0051) \\ 
            & & WIRE & 1.2234 (0.2571) & 0.6724 (0.2283) & -- & -- \\ 
            & & Fd-SDR & 0.8167 (0.6131) & 0.4357 (0.4256) & -- & -- \\ 
            \cmidrule(lr){2-7}
            
            & \multirow{4}{*}{Sin}
            & HFIR & 0.1434 (0.0357) & 0.0109 (0.0054) & 0.0086 (0.0008) & 0.0804 (0.0040) \\ 
            & & IFR & 1.2616 (0.1644) & 0.6999 (0.1545) & 0.0448 (0.0044) & 0.1920 (0.0117) \\ 
            & & WIRE & 0.1803 (0.0537) & 0.0176 (0.0105) & -- & -- \\ 
            & & Fd-SDR & \textbf{0.1337 (0.0347)} & \textbf{0.0095 (0.0049)} & -- & -- \\ 
            \cmidrule(lr){2-7}
            
            & \multirow{4}{*}{Linear}
            & HFIR & 0.1559 (0.0397) & 0.0129 (0.0066) & 0.0093 (0.0008) & 0.0797 (0.0039) \\ 
            & & IFR & 1.3128 (0.1913) & 0.7506 (0.1756) & 0.0184 (0.0025) & 0.1198 (0.0087) \\ 
            & & WIRE & \textbf{0.0999 (0.0255)} & \textbf{0.0053 (0.0028)} & -- & -- \\ 
            & & Fd-SDR & 0.1307 (0.0327) & 0.0091 (0.0046) & -- & -- \\
            
            \midrule
            
            \multirow{9}{*}{Radial lognormal}
            & \multirow{4}{*}{Square}
            & HFIR & \textbf{0.4066 (0.2717)} & \textbf{0.1098 (0.1829)} & \textbf{0.0087 (0.0003)} & \textbf{0.0907 (0.0017)} \\ 
            & & IFR & 1.3786 (0.1431) & 0.8114 (0.1361) & 0.0098 (0.0004) & 0.0958 (0.0020) \\ 
            & & WIRE & 1.2756 (0.2211) & 0.7174 (0.2013) & -- & -- \\
            & & Fd-SDR & 1.0132 (0.4990) & 0.5424 (0.3714) & -- & -- \\ 
            \cmidrule(lr){2-7}
            
            & \multirow{4}{*}{Sin}
            & HFIR & 0.1550 (0.0383) & 0.0127 (0.0064) & 0.0088 (0.0003) & 0.0909 (0.0018) \\ 
            & & IFR & 1.2775 (0.1717) & 0.7152 (0.1617) & 0.0233 (0.0018) & 0.1444 (0.0062) \\ 
            & & WIRE & 0.1855 (0.0539) & 0.0186 (0.0109) & -- & -- \\ 
            & & Fd-SDR & \textbf{0.1471 (0.0372)} & \textbf{0.0115 (0.0060)} & -- & -- \\ 
            \cmidrule(lr){2-7}
            
            & \multirow{4}{*}{Linear}
            & HFIR & 0.2322 (0.0626) & 0.0287 (0.0161) & 0.0088 (0.0003) & 0.0912 (0.0017) \\ 
            & & IFR & 1.3289 (0.1768) & 0.7650 (0.1649) & 0.0125 (0.0010) & 0.1074 (0.0041) \\ 
            & & WIRE & \textbf{0.1457 (0.0392)} & \textbf{0.0114 (0.0061)} & -- & -- \\ 
            & & Fd-SDR & 0.1852 (0.0469) & 0.0182 (0.0092) & -- & -- \\ 
            
            \bottomrule
        \end{tabular}
    }
\end{table}

Table~\ref{tab:simulation_results_distributional} reports the results for the four distributional and geometric designs. These models are particularly informative because the index affects different aspects of the conditional response distribution. HFIR has the smallest directional errors under both rotating center and mixture bifurcation. Its advantage is especially clear under mixture bifurcation, where the mean angular error is $0.4058$, compared with $1.3629$, $1.3599$, and $1.1090$ for IFR, WIRE, and Fd-SDR, respectively. Under mean--dispersion and rotating anisotropy, Fd-SDR and WIRE attain slightly smaller directional errors, but HFIR remains close to the best method in both cases. Hence HFIR is the only method among those considered that avoids a severe loss of accuracy across all four distributional mechanisms.

This pattern is consistent with the motivation for HFIR. The HSIC objective targets dependence between the index and the full response distribution, rather than only a particular conditional location feature. This becomes important in designs such as mixture bifurcation, dispersion change, and rotating anisotropy, where the index changes features beyond the conditional center. The prediction results lead to the same conclusion: HFIR has smaller PMSE and PMAE than IFR in all four designs. Under rotating center, for example, PMSE decreases from $0.0440$ for IFR to $0.0048$ for HFIR.

\begin{table}[!htbp] 
    \centering
    \caption{Estimation and prediction performance for $n=200$ under the four distributional and geometric single-index models. Each entry reports the Monte Carlo mean with the standard deviation in parentheses. Smaller values indicate better performance. Prediction errors are reported only for HFIR and IFR.}
    \label{tab:simulation_results_distributional}
    \renewcommand{\arraystretch}{1.15}
    \setlength{\tabcolsep}{6pt}
    \resizebox{\textwidth}{!}{
        \begin{tabular}{llcccc}
            \toprule
            Model & Method
            & Angle error
            & Cosine error
            & Prediction MSE
            & Prediction MAE \\
            \midrule
            
            \multirow{4}{*}{Rotating center}
            & HFIR   & \textbf{0.0559 (0.0136)} & \textbf{0.0017 (0.0008)} & \textbf{0.0048 (0.0006)} & \textbf{0.0590 (0.0047)} \\ 
            & IFR & 1.1770 (0.1468) & 0.6204 (0.1339) & 0.0440 (0.0023) & 0.2011 (0.0068) \\ 
            & WIRE & 0.2968 (0.0884) & 0.0474 (0.0284) & -- & -- \\ 
            & Fd-SDR & 0.0657 (0.0167) & 0.0023 (0.0012) & -- & -- \\ 
            \cmidrule(lr){1-6}
            
            \multirow{4}{*}{Mixture bifurcation}
            & HFIR   & \textbf{0.4058 (0.1746)} & \textbf{0.0933 (0.1118)} & \textbf{0.0379 (0.0032)} & \textbf{0.1715 (0.0121)} \\ 
            & IFR & 1.3629 (0.1626) & 0.7971 (0.1534) & 0.0529 (0.0014) & 0.2238 (0.0054) \\ 
            & WIRE & 1.3599 (0.1623) & 0.7941 (0.1530) & -- & -- \\ 
            & Fd-SDR & 1.1090 (0.4721) & 0.6136 (0.3617) & -- & -- \\ 
            \cmidrule(lr){1-6}
            
            \multirow{4}{*}{Mean--dispersion}
            & HFIR   & 0.1440 (0.0365) & 0.0110 (0.0057) & 0.0067 (0.0008) & 0.0633 (0.0038) \\ 
            & IFR & 1.3358 (0.1629) & 0.7706 (0.1551) & 0.0111 (0.0011) & 0.0894 (0.0046) \\ 
            & WIRE & 0.1581 (0.0382) & 0.0132 (0.0063) & -- & -- \\ 
            & Fd-SDR & \textbf{0.1307 (0.0332)} & \textbf{0.0091 (0.0047)} & -- & -- \\ 
            \cmidrule(lr){1-6}
            
            \multirow{4}{*}{Rotating anisotropy}
            & HFIR   & 0.1559 (0.0410) & 0.0130 (0.0070) & 0.0114 (0.0010) & 0.0898 (0.0043) \\ 
            & IFR & 1.2188 (0.1830) & 0.6611 (0.1684) & 0.0136 (0.0011) & 0.1029 (0.0044) \\ 
            & WIRE & \textbf{0.1193 (0.0301)} & \textbf{0.0076 (0.0040)} & -- & -- \\ 
            & Fd-SDR & 0.1236 (0.0327) & 0.0082 (0.0045) & -- & -- \\ 
            
            \bottomrule
        \end{tabular}
    }
\end{table}

\subsection{Finite-Sample Inference}
\label{subsec:simulation_inference}

We evaluate the finite-sample performance of the Wald-type procedure based on the asymptotic normal approximation in Section~\ref{subsec:asymptotic-inference}. The inference experiments use the same ten response-generating mechanisms as in the estimation experiments. To generate a sequence of alternatives, we vary the sixth component of the structural direction and define
\[
\beta_0(\delta)
=
\left(
\sqrt{\frac{1-\delta^2}{5}},
\ldots,
\sqrt{\frac{1-\delta^2}{5}},
\delta,
0,\ldots,0
\right)^\top,
\]
where the first five coordinates are equal. We test
\[
H_0:\beta_{0,6}=0
\]
against the two-sided alternative using the nominal $5\%$ HFIR Wald test. Hence $\delta=0$ corresponds to the null hypothesis, while larger values of $\delta$ represent stronger departures from the null.

We do not report comparative power curves for WIRE and Fd-SDR because these methods do not provide a directly applicable coefficient-level testing procedure for the present hypothesis. IFR does provide asymptotic inference and Wald-type tests \citep{bhattacharjee2023single}, but a full power comparison over all ten designs is computationally demanding. As an additional check, we implemented the IFR procedure in a simpler $\mathbb S_+^2$ setting. In that experiment, under our implementation, the empirical rejection probability of IFR was zero over the entire grid considered, whereas HFIR was close to the nominal size under the null and gained power rapidly under the alternatives. The full comparison is reported in Supplementary Appendix~\ref{app:ifr_inference}. We therefore focus the main inference study on the finite-sample calibration and power of the proposed HFIR Wald-type procedure across all ten response-generating mechanisms.

\begin{figure}[!htbp]
    \centering
    \includegraphics[width=0.75\textwidth]{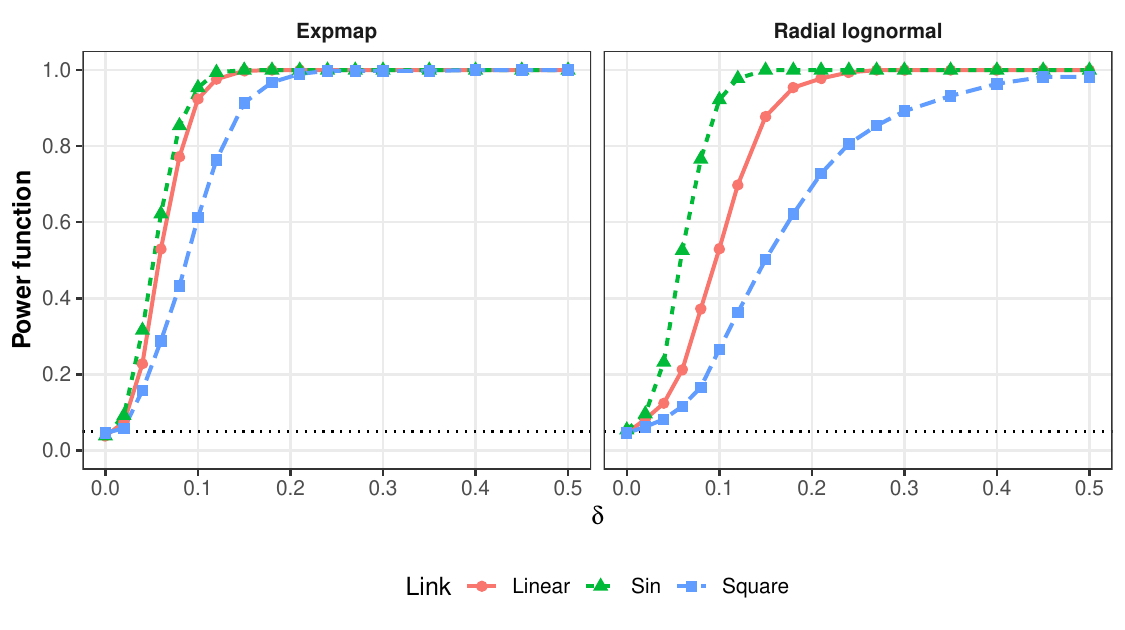}
    \caption{Empirical rejection probabilities of the HFIR Wald-type test under the six conventional single-index models with $n=200$. The horizontal dotted line denotes the nominal $5\%$ significance level.}
    \label{fig:power_classic}
\end{figure}

Figure~\ref{fig:power_classic} reports the rejection probabilities for the six conventional designs. At $\delta=0$, the empirical rejection frequencies remain close to the nominal $5\%$ level across both response mechanisms and all three links. Power then increases with the signal strength in every design. The increase is faster under the linear and sinusoidal links and slower under the quadratic links, but rejection probabilities approach one in all six settings. Thus the Wald-type procedure remains reasonably calibrated despite the different link structures and responds systematically to departures from the null.

\begin{figure}[!htbp]
    \centering
    \includegraphics[width=0.75\textwidth]{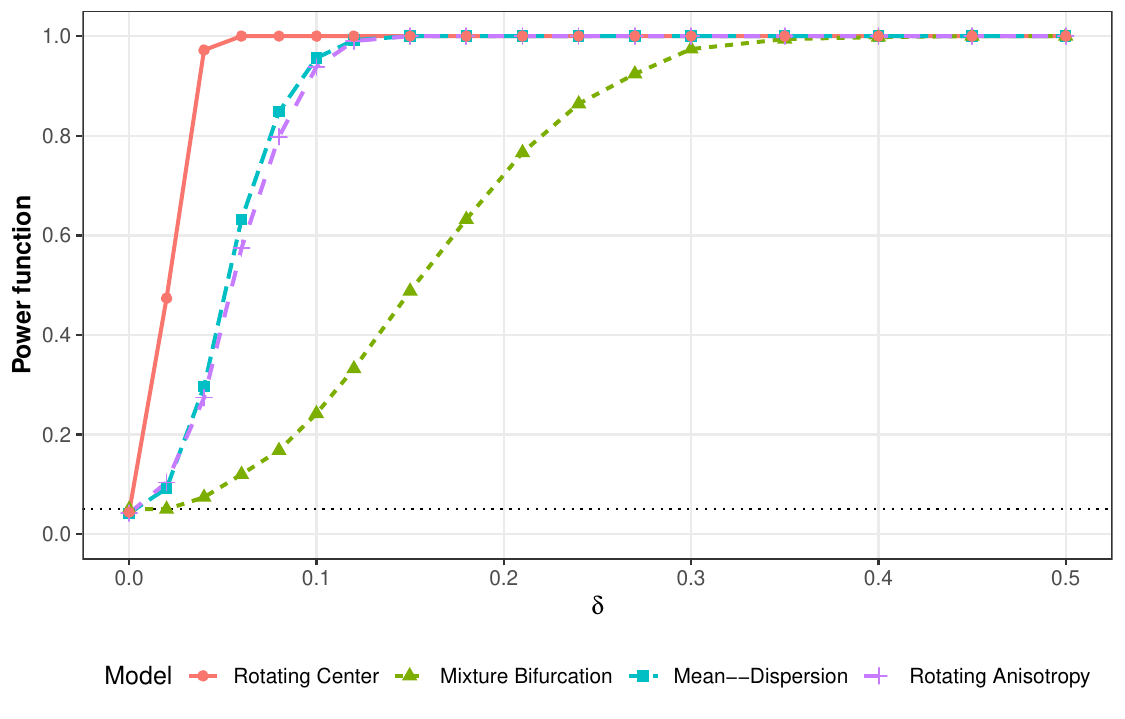}
    \caption{Empirical rejection probabilities of the HFIR Wald-type test under the four distributional and geometric single-index models with $n=200$. The horizontal dotted line denotes the nominal $5\%$ significance level.}
    \label{fig:power_distributional}
\end{figure}

Figure~\ref{fig:power_distributional} gives the corresponding results for the four distributional and geometric designs. The null rejection frequencies again remain close to the nominal level despite the different ways in which the index enters the conditional distribution. Power increases most rapidly under rotating center and more gradually under mixture bifurcation, which is also the most difficult design for index estimation. Nevertheless, rejection probabilities increase steadily with the signal and approach one in all four settings. These results suggest that the feasible HFIR inference procedure remains useful beyond conventional location-type response mechanisms.

Overall, the simulations highlight the main advantage of HFIR: stable performance across qualitatively different single-index mechanisms. WIRE and Fd-SDR can achieve smaller directional errors in particular designs, but their relative performance depends more strongly on the form of the index-response relationship. HFIR remains accurate across conventional links as well as mixture, dispersion, and anisotropy mechanisms, and it has a particularly clear advantage in the quadratic and mixture-bifurcation settings. It also yields smaller fitted Fr\'echet prediction errors than IFR in all ten designs. Finally, the feasible Wald-type procedure is close to the nominal size under the null and gains power across all ten response-generating mechanisms.

\section{Empirical Application: Household Consumption Composition}\label{sec:realdata}

We apply HFIR to household expenditure data from the 2024 Consumer Expenditure Survey (CEX) Interview Survey. We use the third quarter (Q3) for estimation and the fourth quarter (Q4) for test. The Q3 and Q4 samples contain 4521 and 4504 consumer units, respectively. The analysis includes 29 predictors covering household resources, lifecycle characteristics, household composition, education, marital status, housing tenure, region, race and ethnicity, and urban status. All predictors are standardized using the Q3 sample means and standard deviations.
Household expenditure is divided into six categories: {\it food, grocery, and alcohol}; {\it housing}; {\it transportation}; {\it health care}; {\it personal and other expenditure}; and {\it leisure and education}. Let $W_i=(w_{i1},\ldots,w_{i6})^\top$ denote the expenditure shares, where $w_{ij}\geq0$ and $\sum_{j=1}^6w_{ij}=1$. We define the spherical response as $Y_i=(\sqrt{w_{i1}},\ldots,\sqrt{w_{i6}})^\top\in\mathbb S_+^5$. This transformation represents household expenditure composition on the positive unit sphere. Table~\ref{tab:application_descriptive} summarizes the Q3 sample. Housing has the largest mean expenditure share at $40.40\%$, followed by food, grocery, and alcohol at $24.95\%$ and transportation at $15.00\%$.

\begin{table}[t]
\centering
\caption{Descriptive statistics for the Q3 CEX analysis sample}
\label{tab:application_descriptive}
\renewcommand{\arraystretch}{1.0}
\setlength{\tabcolsep}{8pt}
\small
\begin{tabular}{lrr}
\toprule
Variable & Mean & SD \\
\midrule
\multicolumn{3}{l}{\textit{Panel A: Household characteristics}} \\
Total consumption & 17197.09 & 14653.87 \\
Income & 93399.23 & 103129.22 \\
Age & 53.78 & 18.01 \\
Household size & 2.32 & 1.36 \\
Children under 18 & 0.47 & 0.93 \\
Number age 65+ & 0.51 & 0.73 \\
Number of earners & 1.24 & 0.98 \\
Number of vehicles & 1.84 & 1.47 \\
Female reference person (\%) & 51.16 & 49.99 \\
Bachelor's degree or higher (\%) & 42.38 & 49.42 \\
Married (\%) & 50.50 & 50.00 \\
Homeowner (\%) & 65.32 & 47.60 \\
Mortgage-free homeowner (\%) & 29.29 & 45.51 \\
Renter (\%) & 33.44 & 47.18 \\
\midrule
\multicolumn{3}{l}{\textit{Panel B: Budget composition (\%)}} \\
Food, grocery, and alcohol & 24.95 & 12.06 \\
Housing & 40.40 & 16.16 \\
Transportation & 15.00 & 14.05 \\
Health care & 9.86 & 9.24 \\
Personal and other & 4.50 & 5.22 \\
Leisure and education & 5.29 & 7.46 \\
\bottomrule
\end{tabular}
\begin{flushleft}
\footnotesize Notes: The sample contains 4521 consumer units. Indicator variables are reported in percentage terms. The six budget shares sum to one for each household.
\end{flushleft}
\end{table}

\begin{figure}[t]
\centering
\includegraphics[width=0.88\textwidth]{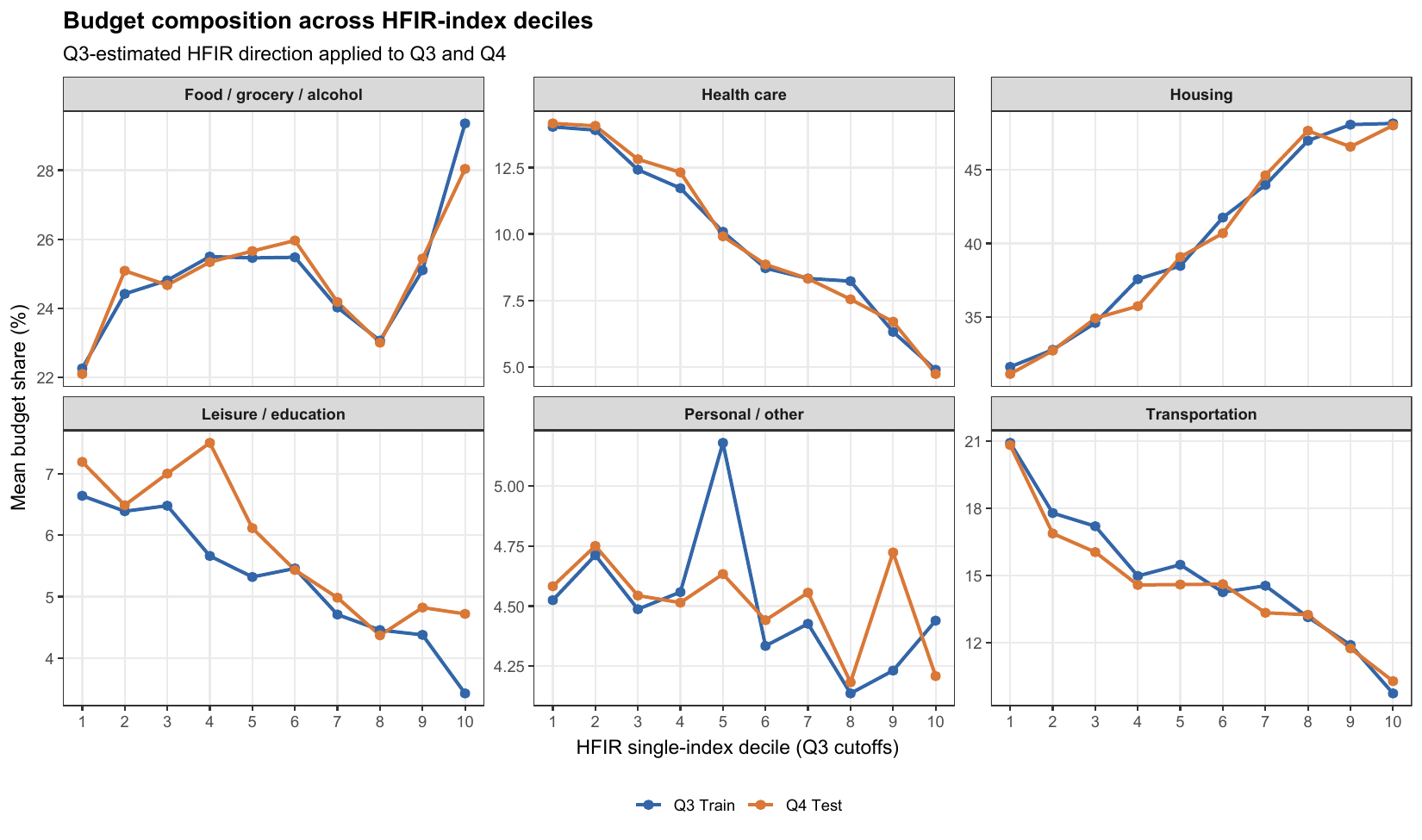}
\caption{Mean expenditure shares across HFIR index deciles in Q3 and Q4. The index direction and decile cutoffs are determined using Q3 and applied to both quarters.}
\label{fig:application_hfir_deciles}
\end{figure}

We first examine the consumption patterns captured by the estimated HFIR indices. The index direction is estimated using Q3 and then applied to Q4. We divide the Q3 indices into ten groups using their empirical deciles. The same cutoffs are applied to Q4. We then calculate the mean expenditure shares within each group. 
Figure~\ref{fig:application_hfir_deciles} shows how household expenditure composition varies across HFIR index deciles in the training and test quarters. Higher index values are associated with a larger housing share and smaller transportation and health care shares. The index thus distinguishes households with different patterns of budget allocation across these major expenditure categories. The food, grocery, and alcohol share exhibits a nonlinear pattern, while the leisure and education share generally declines and the personal and other share shows no clear trend. The Q4 profiles broadly reproduce the patterns observed in Q3, with particularly close agreement for housing, transportation, and health care. With both the index direction and decile cutoffs determined using Q3, this agreement supports the stability of the consumption patterns captured by HFIR in the test quarter.



\begin{figure}[p]
\centering
\includegraphics[width=0.85\textwidth]{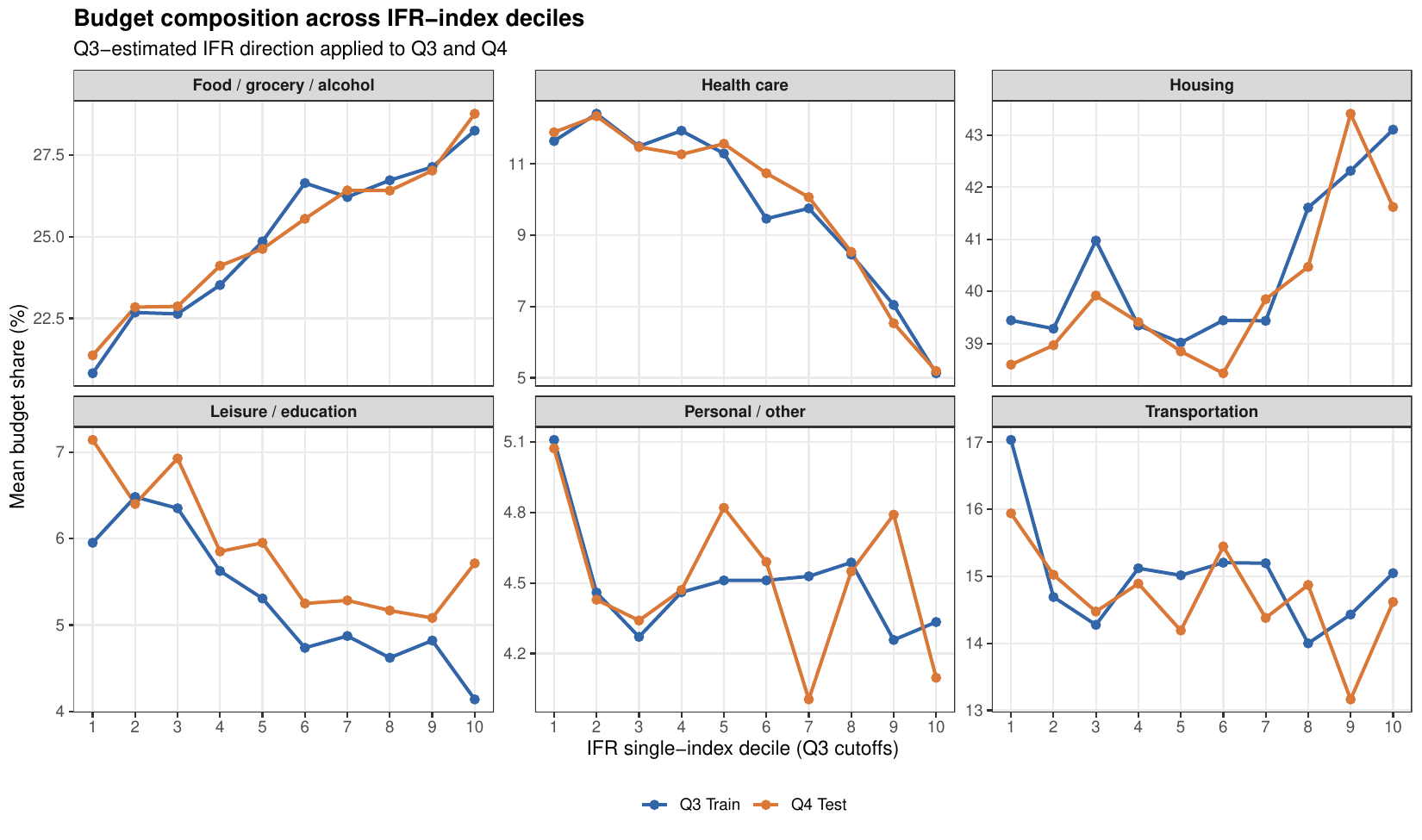}
\par\vspace{0.6em}
\includegraphics[width=0.85\textwidth]{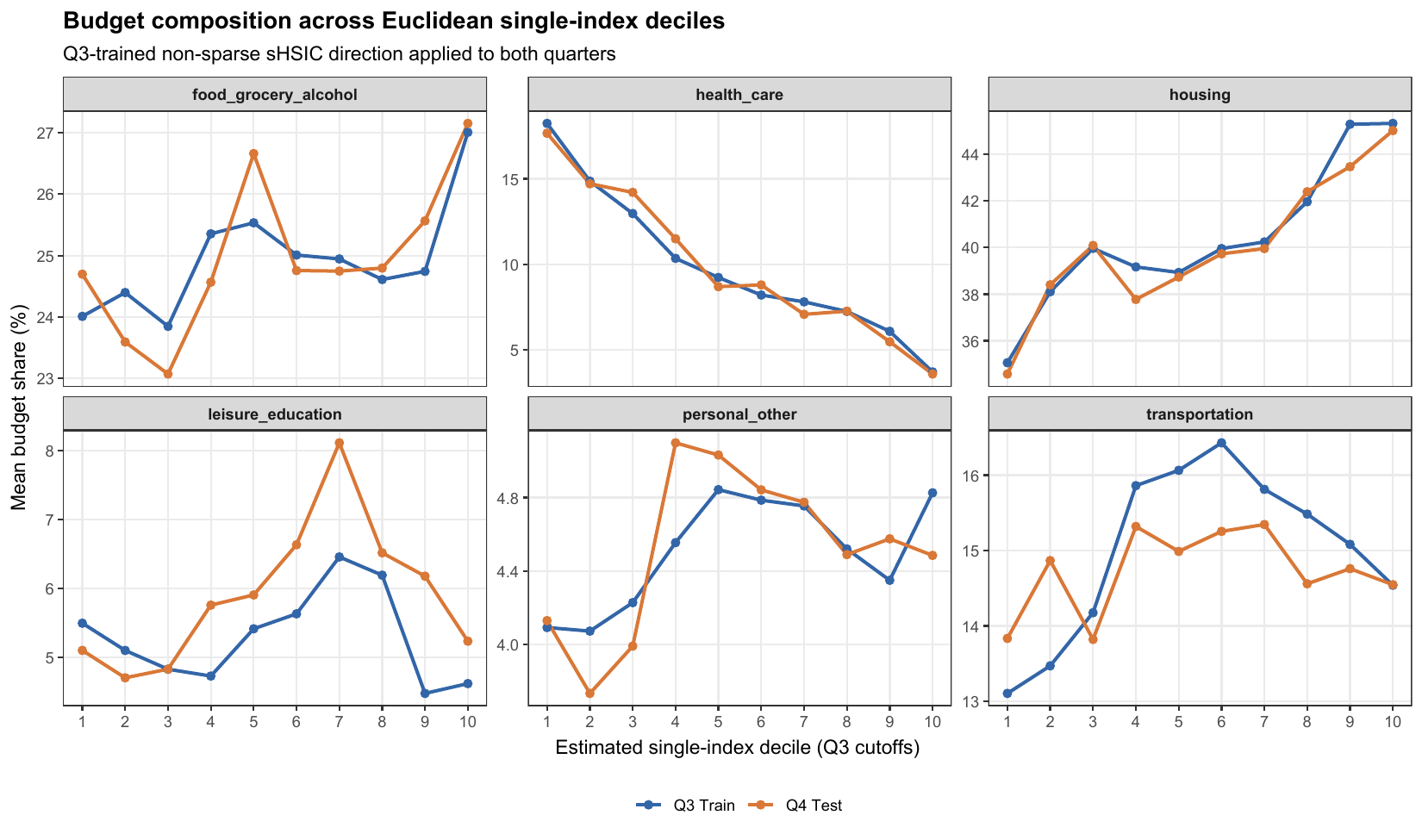}
\caption{Mean expenditure shares across index deciles in Q3 and Q4 for IFR (top) and the Euclidean single index method (bottom). The index directions and decile cutoffs are determined using Q3 and applied to both quarters.}
\label{fig:application_benchmark_deciles}
\end{figure}

For comparison, we also investigate the indexes generated by two other methods: single index Fr\'echet regression (IFR)~\citep{bhattacharjee2023single} and a Euclidean single index method based on sHSIC~\citep{chen2024high}, with the sparsity penalty set to zero. 
Figure~\ref{fig:application_benchmark_deciles} presents the corresponding results for IFR and the Euclidean single index method. 
Both benchmarks show generally higher housing shares and lower health care shares at higher index values, as in Figure~\ref{fig:application_hfir_deciles}, but transportation shares fluctuate under IFR and follow a broadly hump-shaped pattern under the Euclidean method.
To further assess cross-quarter generalizability, we calculate the mean absolute difference between the Q3 and Q4 expenditure profiles across the six categories and ten index groups. The resulting differences are $0.456$, $0.492$, and $0.562$ percentage points for HFIR, IFR, and the Euclidean method, respectively. HFIR achieves the smallest difference, showing the best cross-quarter agreement among the three methods.

We also assess prediction performance on Q4, with all index directions estimated and prediction bandwidths selected using Q3 only. HFIR and IFR use local spherical Fr\'echet regression, while the Euclidean benchmark uses local linear regression of expenditure shares. Table \ref{tab:application_prediction} shows that HFIR achieves the lowest Euclidean MSE among the three methods  and a lower geodesic MSE than IFR. 
Its predicted shares are nonnegative and sum to one, while the Euclidean method violates the simplex constraint.
These results complement the cross-quarter profile comparison by demonstrating the predictive performance of HFIR at the household level.

\begin{table}[t]
\centering
\caption{Prediction performance and simplex constraint violations on the Q4 test sample}
\label{tab:application_prediction}
\renewcommand{\arraystretch}{1.12}
\setlength{\tabcolsep}{6pt}
\small
\begin{tabular}{lrrrrr}
\toprule
& \multicolumn{2}{c}{Euclidean loss} & \multicolumn{2}{c}{Geodesic loss} & \\
\cmidrule(lr){2-3}\cmidrule(lr){4-5}
Method & MAE & MSE & MAE & MSE & Violation (\%) \\
\midrule
IFR & 0.2439 & 0.0802 & 0.3151 & 0.1215 & 0.00 \\
HFIR & \textbf{0.2349} & \textbf{0.0752} & \textbf{0.3062} & \textbf{0.1151} & 0.00 \\
Euclidean SI & 0.2381 & 0.0763 & -- & -- & 100.00 \\
\bottomrule
\end{tabular}
\begin{flushleft}
\footnotesize Notes: Euclidean losses are evaluated on expenditure shares, and geodesic losses are evaluated on spherical responses. The Euclidean method uses separate bandwidths selected by Q3 cross validation. A violation occurs if a predicted share lies outside $[0,1]$ or the six predicted shares fail to sum to one, with a tolerance of $10^{-8}$. Geodesic losses are not reported for the Euclidean method because its predictions violate the simplex constraint.
\end{flushleft}
\end{table}

To interpret the consumption patterns captured by HFIR, we compare the household profiles at the lower and upper ends of the index. As shown in Table~\ref{tab:application_profiles}, households with low index values are predominantly older homeowners without mortgages, with higher incomes, more vehicles, and a higher prevalence of marriage. Households with high index values are typically younger renters with lower incomes and fewer vehicles. These contrasting profiles align with the expenditure patterns in Figure~\ref{fig:application_hfir_deciles}: the larger housing share at the upper end accompanies a predominance of renters, while the larger transportation and health care shares at the lower end coincide with greater vehicle ownership and an older household composition. The HFIR index thus captures differences in budget allocation associated with housing tenure and household lifecycle.


\begin{table}[t]
\centering
\caption{Household characteristics and budget composition at the extremes of the HFIR index}
\label{tab:application_profiles}
\renewcommand{\arraystretch}{1.08}
\setlength{\tabcolsep}{7pt}
\small
\begin{tabular}{lrrr}
\toprule
& Low index & High index & Difference \\
\midrule
\multicolumn{4}{l}{\textit{Panel A: Household characteristics}} \\
Total consumption & 26446.73 & 8398.85 & -18047.87 \\
Income & 129676.01 & 30079.72 & -99596.30 \\
Age & 69.33 & 39.84 & -29.49 \\
Household size & 2.32 & 1.87 & -0.45 \\
Children under 18 & 0.11 & 0.47 & 0.36 \\
Number age 65+ & 1.42 & 0.12 & -1.29 \\
Number of earners & 1.05 & 0.92 & -0.13 \\
Number of vehicles & 3.36 & 0.64 & -2.72 \\
Bachelor's degree or higher (\%) & 47.90 & 26.27 & -21.63 \\
Married (\%) & 87.20 & 14.13 & -73.07 \\
Homeowner (\%) & 98.90 & 0.44 & -98.45 \\
Mortgage-free homeowner (\%) & 88.74 & 0.00 & -88.74 \\
Renter (\%) & 0.00 & 99.34 & 99.34 \\
\midrule
\multicolumn{4}{l}{\textit{Panel B: Budget composition (\%)}} \\
Food, grocery, and alcohol & 22.26 & 29.37 & 7.11 \\
Housing & 31.62 & 48.15 & 16.52 \\
Transportation & 20.93 & 9.76 & -11.17 \\
Health care & 14.03 & 4.88 & -9.15 \\
Personal and other & 4.52 & 4.43 & -0.09 \\
Leisure and education & 6.64 & 3.41 & -3.23 \\
\bottomrule
\end{tabular}
\begin{flushleft}
\footnotesize Notes: Low and high index households belong to the bottom and top deciles of the HFIR index displayed in Figure~\ref{fig:application_hfir_deciles}. Differences are calculated as high minus low. Differences for indicator variables and expenditure shares are expressed in percentage points.
\end{flushleft}
\end{table}

\begin{figure}[t]
\centering
\includegraphics[width=0.95\textwidth]{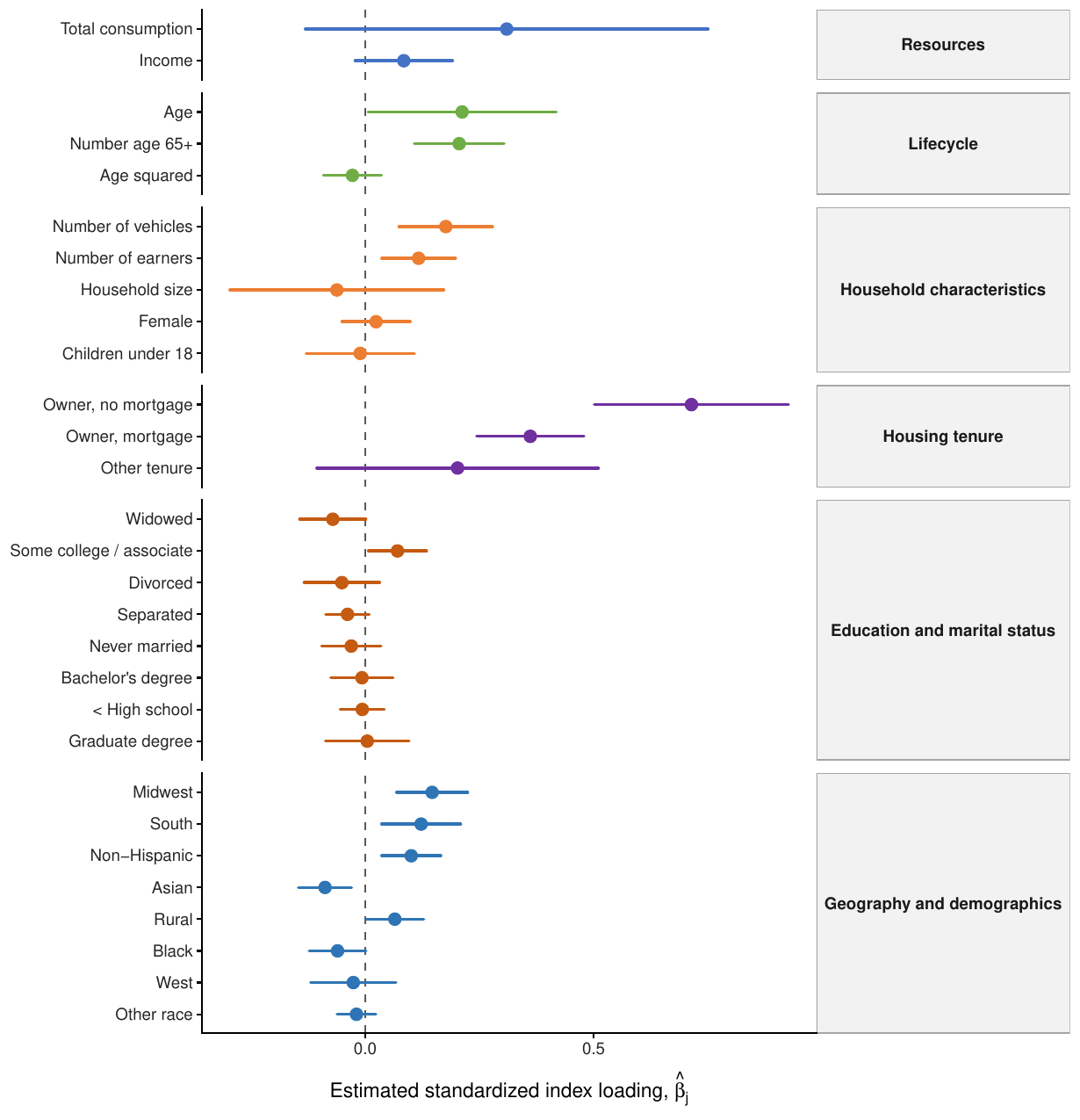}
\caption{Estimated standardized HFIR index loadings and $95\%$ Wald intervals. The reference categories for categorical predictors are male reference person, high school education, married, renter, Northeast, White, Hispanic, and urban, respectively.}
\label{fig:application_loadings}
\end{figure}

We finally examine the estimated HFIR direction and the household characteristics associated with it. Figure~\ref{fig:application_loadings} presents the standardized coefficients and their $95\%$ Wald intervals. Housing tenure has the largest absolute loadings, approximately $0.714$ for mortgage-free homeownership and $0.361$ for homeownership with a mortgage. Age, the number of household members aged 65 or older, the number of vehicles, and several geographic and demographic indicators also contribute to the estimated direction. These results are consistent with the household differences in Table~\ref{tab:application_profiles}.

The joint Wald tests in Table~\ref{tab:application_wald} provide further evidence on the estimated direction. Housing tenure has the largest Wald statistic at $157.023$, with a $p$ value of $8.04\times10^{-34}$. Lifecycle characteristics are also significant ($p=1.65\times10^{-4}$). Household demographics, region, race and ethnicity, and urban status show significant associations with the estimated direction. 
These results highlight the importance of housing tenure and lifecycle characteristics in household consumption composition.

\begin{table}[t]
\centering
\caption{Group Wald tests for the HFIR index direction}
\label{tab:application_wald}
\renewcommand{\arraystretch}{1.10}
\setlength{\tabcolsep}{8pt}
\small
\begin{tabular}{lrrr}
\toprule
Group & df & Wald statistic & $p$-value \\
\midrule
Resources & 2 & 2.618 & 0.270 \\
Lifecycle & 3 & 20.061 & $1.65\times10^{-4}$ \\
Household demographics & 5 & 21.720 & $5.92\times10^{-4}$ \\
Education & 4 & 8.968 & 0.062 \\
Marital status & 4 & 5.789 & 0.215 \\
Housing tenure & 3 & 157.023 & $8.04\times10^{-34}$ \\
Region & 3 & 23.628 & $2.99\times10^{-5}$ \\
Race / ethnicity & 4 & 17.107 & 0.002 \\
Urban & 1 & 3.996 & 0.046 \\
\bottomrule
\end{tabular}
\begin{flushleft}
\footnotesize Notes: Each row tests the joint null hypothesis that all HFIR loadings in the corresponding covariate group are zero. The tests use the asymptotic normal approximation in Section~\ref{subsec:asymptotic-inference}.
\end{flushleft}
\end{table}


Overall, HFIR identifies a meaningful pattern of household expenditure allocation that remains stable across quarters. The index captures substantial variation in housing, transportation, and health care expenditure shares. 
Moreover, the estimated direction supports statistical inference on the household characteristics associated with consumption composition.

\section{Conclusion}
\label{sec:conclusion}

We proposed HFIR for single index regression with metric space responses. By maximizing HSIC, the method captures general distributional dependence and provides a framework for estimation, inference, and Fr\'echet prediction. Simulations and an application to household expenditure compositions demonstrate its practical performance.

Future research may extend HFIR to high-dimensional settings with sparse index estimation and valid inference. Another direction is to develop multiple-index models with identification and inference for the resulting sufficient subspace. Scalable HSIC computation and data-adaptive response kernels also warrant further investigation.







\clearpage
\bibliographystyle{elsarticle-harv}
\bibliography{references}


\newgeometry{margin=2cm}

\appendix
\renewcommand{\thesection}{\Alph{section}}

\counterwithin{theorem}{section}
\counterwithin{assumption}{section}
\counterwithin{remark}{section}
\counterwithin{figure}{section}
\counterwithin{table}{section}

\begin{center}
    {\Large\bfseries Supplementary Appendix\par}
\end{center}

This Supplementary Appendix contains the technical proofs and additional results for the main paper. It includes a direct proof of the positive-spherical kernel lemma, an analytical and numerical study of the spectral conditions underlying population identification, the proofs of consistency and asymptotic inference, and the technical arguments for Fr\'echet prediction.


\section{Proof of the Positive-Spherical Kernel Lemma}
\label{app:geodesic_kernel}

Lemma~\ref{lem:geodesic_kernel_universal} follows from \citet[Proposition~4]{zhang2024dimension} by restriction to $\mathbb S_{+}^{q-1}$. We give a direct proof for completeness.

\begin{proof}[Proof of Lemma~\ref{lem:geodesic_kernel_universal}]
	For $x,y\in\mathbb S_{+}^{q-1}$, we have
	$0\leq x^\top y\leq1$. Using
	$\arccos z=\pi/2-\arcsin z$, write
	\[
	e^{-\gamma\arccos z}
	=
	e^{-\gamma\pi/2}e^{\gamma\arcsin z},
	\qquad 0\leq z\leq1.
	\]
	
	The power-series expansion of the inverse sine is
	\[
	\arcsin z
	=
	z+
	\sum_{m=1}^{\infty}
	\frac{(2m)!}
	{4^m(m!)^2(2m+1)}
	z^{2m+1},
	\qquad |z|<1.
	\]
	In particular, all its nonzero coefficients are positive. Write
	\[
	e^{\gamma\arcsin z}
	=
	\sum_{n=0}^{\infty}a_nz^n,
	\qquad |z|<1.
	\]
	Then $a_0=1$. For every $n\geq1$, the expansion
	\[
	e^{\gamma\arcsin z}
	=
	\sum_{r=0}^{\infty}
	\frac{\gamma^r}{r!}
	\{\arcsin z\}^r
	\]
	shows that all contributions to $a_n$ are nonnegative. Moreover, the
	term corresponding to $r=n$ contributes $\gamma^n/n!$, because
	$\{\arcsin z\}^n$ has leading term $z^n$. Hence
	\[
	a_n\geq\frac{\gamma^n}{n!}>0,
	\qquad n\geq1.
	\]
	
	Let $b_n=e^{-\gamma\pi/2}a_n$. Then $b_n>0$ for every $n\geq0$, and
	\[
	e^{-\gamma\arccos z}
	=
	\sum_{n=0}^{\infty}b_nz^n,
	\qquad 0\leq z<1.
	\]
	Since $b_n\geq0$, monotone convergence and continuity at $z=1$ give
	\[
	\sum_{n=0}^{\infty}b_n
	=
	\lim_{z\uparrow1}
	\sum_{n=0}^{\infty}b_nz^n
	=
	\lim_{z\uparrow1}
	e^{-\gamma\arccos z}
	=
	1.
	\]
	Therefore, the series converges absolutely and uniformly on $[0,1]$.
	Consequently,
	\[
	l_\gamma(x,y)
	=
	\sum_{n=0}^{\infty}
	b_n(x^\top y)^n
	\]
	uniformly on
	$\mathbb S_{+}^{q-1}\times\mathbb S_{+}^{q-1}$.
	
	For a multi-index
	$\alpha=(\alpha_1,\ldots,\alpha_q)\in\mathbb N_0^q$, write
	$|\alpha|=\sum_{j=1}^q\alpha_j$,
	$x^\alpha=\prod_{j=1}^qx_j^{\alpha_j}$, and
	\[
	\binom{|\alpha|}{\alpha}
	=
	\frac{|\alpha|!}
	{\alpha_1!\cdots\alpha_q!}.
	\]
	The multinomial formula yields
	\[
	(x^\top y)^n
	=
	\sum_{|\alpha|=n}
	\binom{n}{\alpha}
	x^\alpha y^\alpha.
	\]
	It follows that
	\[
	l_\gamma(x,y)
	=
	\sum_{\alpha\in\mathbb N_0^q}
	\phi_\alpha(x)\phi_\alpha(y),
	\]
	where
	\[
	\phi_\alpha(x)
	=
	\left\{
	b_{|\alpha|}
	\binom{|\alpha|}{\alpha}
	\right\}^{1/2}
	x^\alpha.
	\]
	The convergence is uniform, since for every $N$,
	\[
	\begin{aligned}
		&\sup_{x,y\in\mathbb S_{+}^{q-1}}
		\sum_{n>N}
		b_n
		\sum_{|\alpha|=n}
		\binom{n}{\alpha}
		x^\alpha y^\alpha=
		\sup_{x,y\in\mathbb S_{+}^{q-1}}
		\sum_{n>N}b_n(x^\top y)^n
		\leq
		\sum_{n>N}b_n
		\longrightarrow0.
	\end{aligned}
	\]
	
	This feature representation also establishes positive definiteness.
	Indeed, for any $x_1,\ldots,x_N\in\mathbb S_{+}^{q-1}$ and
	$c_1,\ldots,c_N\in\mathbb R$,
	\[
	\begin{aligned}
		\sum_{i,\ell=1}^N
		c_ic_\ell l_\gamma(x_i,x_\ell)
		&=
		\sum_{\alpha\in\mathbb N_0^q}
		\left\{
		\sum_{i=1}^N
		c_i\phi_\alpha(x_i)
		\right\}^2\geq0.
	\end{aligned}
	\]
	The continuity of $l_\gamma$ follows directly from the continuity of
	the inner product, $\arccos$, and the exponential function.
	
	It remains to establish universality. Since $b_n>0$ for every $n$,
	each monomial $x^\alpha$ is a nonzero constant multiple of
	$\phi_\alpha(x)$. Therefore, the linear span of
	$\{\phi_\alpha:\alpha\in\mathbb N_0^q\}$ is precisely the set of
	restrictions to $\mathbb S_{+}^{q-1}$ of polynomials on
	$\mathbb R^q$.
	
	These polynomial restrictions form a subalgebra of
	$C(\mathbb S_{+}^{q-1})$, contain the constant functions, and separate
	points. Indeed, if $x\neq y$, then $x_j\neq y_j$ for at least one
	$j$, and the coordinate polynomial $z\mapsto z_j$ separates $x$ and
	$y$. Since $\mathbb S_{+}^{q-1}$ is compact, the
	Stone--Weierstrass theorem implies that
	\[
	\overline{
		\operatorname{span}
		\{\phi_\alpha:\alpha\in\mathbb N_0^q\}
	}^{\,\|\cdot\|_\infty}
	=
	C(\mathbb S_{+}^{q-1}).
	\]
	Hence, by
	Micchelli et al.~\cite[Theorem~7]{micchelli2006universal},
	$l_\gamma$ is universal on $\mathbb S_{+}^{q-1}$.
	
	Finally, $\mathbb S_{+}^{q-1}$ is compact, so
	$C_0(\mathbb S_{+}^{q-1})=C(\mathbb S_{+}^{q-1})$.
	Universality therefore implies injectivity of the kernel mean
	embedding of Borel probability measures; see
	Sriperumbudur et al.~\cite[Proposition~2 and Remark~3(c)]
	{sriperumbudur2011universality}.
	Thus $l_\gamma$ is characteristic.
\end{proof}


\section{Population Identification and the Spectral Condition}
\label{app:hsic_identification}

This section provides the technical details underlying the population identification result in Theorem~\ref{thm:hsic_identification}. We first state a sufficient spectral condition, then prove the identification theorem, and finally provide analytical and numerical evidence for the spectral condition in the simulation designs and broad classes of commonly used single-index models.

\subsection{Spectral identification condition}

Let $l$ be the bounded characteristic response kernel and define $\xi(Y)=l(Y,\cdot)-E\{l(Y,\cdot)\}$.

\begin{assumption}
	\label{ass:spectral_identification}
	Let $U_0=\theta_0^\top Z$, $V_0=Q_2^\top Z$, and $W_\omega=\omega^\top V_0$ for $\omega\in\mathbb S^{p-2}$. Define
	\[
	G(t)=E\{e^{itU_0}\xi(Y)\},\qquad
    \mathcal J(a)=\int_{\mathbb R}e^{-at^2}\|G(t)\|_{\mathcal H_l^{\mathbb C}}^2\,dt,\qquad a\geq\frac12.
	\]
	Assume that
	\[
	|\varphi_{W_\omega}(t)|\leq\frac{1}{1+t^2/2},
	\qquad
	\omega\in\mathbb S^{p-2},\quad t\in\mathbb R,
	\]
	and that there exists $\nu\in[0,2]$ such that $a\mapsto(a+\nu)\mathcal J(a)$ is nonincreasing on $[1/2,\infty)$.
\end{assumption}

Assumption~\ref{ass:spectral_identification} is only a sufficient condition for population identification. Its first component controls the distribution of variation orthogonal to the structural index, whereas its second component controls the spectral concentration of the dependence between $Y$ and $U_0$. Neither component is imposed in the subsequent consistency or inference theory, which relies directly on Assumption~\ref{ass:identification}.

\subsection{Proof of the population identification result}
\label{app:proof_hsic_identification}

\begin{proof}[\textbf{Proof of Theorem~\ref{thm:hsic_identification}}]
	Let $U_0=\theta_0^\top Z$ and $V_0=Q_2^\top Z$. By the Fourier representation of the Gaussian kernel, there exists a constant $C>0$, independent of $\theta$, such that
	\[
	M(\theta)=C\int_{\mathbb R}e^{-t^2/2}\left\|E\left\{e^{it\theta^\top Z}\xi(Y)\right\}\right\|_{\mathcal H_l^{\mathbb C}}^2dt.
	\]
	Since $M(\theta)=M(-\theta)$, let $c=|\theta^\top\theta_0|\in[0,1]$ and, without loss of generality, take $\theta^\top\theta_0=c$. For $0<c<1$, there exists $\omega\in\mathbb S^{p-2}$ such that
	\[
	\theta=c\theta_0+\sqrt{1-c^2}\,Q_2\omega,
	\]
	and hence
	\[
	\theta^\top Z=cU_0+\sqrt{1-c^2}\,W_\omega,\qquad W_\omega=\omega^\top V_0.
	\]
	The assumptions $Y\perp Z\mid U_0$ and $U_0\perp V_0$ imply $V_0\perp(U_0,Y)$, and therefore $W_\omega\perp(U_0,Y)$. Thus
	\[
	E\left\{e^{it\theta^\top Z}\xi(Y)\right\}
	=
	\varphi_{W_\omega}\!\left(\sqrt{1-c^2}\,t\right)G(ct).
	\]
	Consequently,
	\[
	M(\theta)
	=
	C\int_{\mathbb R}e^{-t^2/2}
	\left|\varphi_{W_\omega}\!\left(\sqrt{1-c^2}\,t\right)\right|^2
	\|G(ct)\|_{\mathcal H_l^{\mathbb C}}^2dt,
	\]
	whereas
	\[
	M(\theta_0)
	=
	C\int_{\mathbb R}e^{-t^2/2}\|G(t)\|_{\mathcal H_l^{\mathbb C}}^2dt
	=
	C\mathcal J(1/2).
	\]
	By Assumption~\ref{ass:spectral_identification},
	\[
	\left|\varphi_{W_\omega}(t)\right|
	\leq
	\frac{1}{1+t^2/2},
	\]
	and therefore
	\[
	M(\theta)
	\leq
	C\int_{\mathbb R}e^{-t^2/2}
	\left\{1+\frac{(1-c^2)t^2}{2}\right\}^{-2}
	\|G(ct)\|_{\mathcal H_{l}^{\mathbb C}}^2dt.
	\]
	Using $(1+x)^{-2}=\int_0^\infty re^{-r}e^{-rx}\,dr$ for $x\geq0$ and the change of variable $s=ct$ gives
	\[
	M(\theta)
	\leq
	\frac{C}{c}
	\int_0^\infty re^{-r}
	\mathcal J\!\left(\frac{1+(1-c^2)r}{2c^2}\right)dr.
	\]
	Since $a\mapsto(a+\nu)\mathcal J(a)$ is nonincreasing for some $\nu\in[0,2]$,
	\[
	\mathcal J(a)
	\leq
	\mathcal J(1/2)
	\frac{\nu+1/2}{\nu+a},
	\qquad a\geq\frac12.
	\]
	It follows that
	\[
	\frac{M(\theta)}{M(\theta_0)}
	\leq
	\frac1c
	\int_0^\infty re^{-r}
	\frac{\nu+1/2}
	{\nu+\{1+(1-c^2)r\}/(2c^2)}
	\,dr.
	\]
	For fixed $a\geq1/2$, $(\nu+1/2)/(\nu+a)$ is nondecreasing in $\nu$, so the right-hand side is maximized over $\nu\in[0,2]$ at $\nu=2$. Hence
	\[
	\frac{M(\theta)}{M(\theta_0)}
	\leq
	\frac1c
	\int_0^\infty re^{-r}
	\frac{5c^2}{1+4c^2+(1-c^2)r}
	\,dr.
	\]
	Set $x=(1+4c^2)/(1-c^2)>1$ and
	\[
	A(x)=\int_0^\infty\frac{re^{-r}}{x+r}\,dr.
	\]
	Since $c^2=(x-1)/(x+4)$, the preceding bound becomes
	\[
	\frac{M(\theta)}{M(\theta_0)}
	\leq
	\sqrt{(x-1)(x+4)}\,A(x).
	\]
	Moreover,
	\[
	A(x)=\frac1x-\frac2xE\left\{\frac1{x+R}\right\},
	\]
	where $R\sim\operatorname{Gamma}(3,1)$. Since $r\mapsto(x+r)^{-1}$ is strictly convex, Jensen's inequality yields
	\[
	A(x)
	<
	\frac1x-\frac{2}{x(x+3)}
	=
	\frac{x+1}{x(x+3)}.
	\]
	For $x>1$,
	\[
	\frac{x+1}{x(x+3)}
	<
	\frac{1}{\sqrt{(x-1)(x+4)}},
	\]
	because
	\[
	x^2(x+3)^2-(x+1)^2(x-1)(x+4)
	=
	x^3+6x^2+5x+4
	>
	0.
	\]
	Hence $M(\theta)<M(\theta_0)$ whenever $0<c<1$. If $c=0$, then $\theta^\top Z=W_\omega\perp Y$, so $M(\theta)=0$. Since $Y\not\perp U_0$ and both the Gaussian predictor kernel and $l$ are characteristic, $M(\theta_0)>0$. If $c=1$, then $\theta=\pm\theta_0$. Therefore
	\[
	M(\theta)\leq M(\theta_0),\qquad \theta\in\mathbb S^{p-1},
	\]
	with equality if and only if $\theta=\pm\theta_0$. Under the orientation convention $\theta_{0,1}>0$, only $\theta_0$ belongs to $\Theta_\theta$, and hence
	\[
	\theta_0=\operatorname*{arg\,max}_{\theta\in\Theta_\theta}M(\theta).
	\]
\end{proof}

\begin{remark}
	\label{rem:identification_separation}
	Theorem~\ref{thm:hsic_identification} provides sufficient primitive conditions for Assumption~\ref{ass:identification}. Indeed, $\Theta_\theta$ is compact and $M$ is continuous on $\Theta_\theta$. Since Theorem~\ref{thm:hsic_identification} and the orientation convention imply that $\theta_0$ is the unique maximizer of $M$ over $\Theta_\theta$, for every $\varepsilon>0$,
	\[
	\sup_{\substack{\theta\in\Theta_\theta:\|\theta-\theta_0\|\geq\varepsilon}}M(\theta)<M(\theta_0).
	\]
	Thus Assumption~\ref{ass:identification} follows. The subsequent asymptotic theory is developed directly under Assumption~\ref{ass:identification}; Assumption~\ref{ass:spectral_identification} is not otherwise required for consistency or inference.
\end{remark}

\subsection{Assessment for the simulation models}
\label{app:simulation_spectral_verification}

For the simulation models, we take $l=l_\gamma$, where $l_\gamma$ is the geodesic Laplacian kernel in Lemma~\ref{lem:geodesic_kernel_universal} of the main paper.

We first assess Assumption~\ref{ass:spectral_identification} for the ten simulation models considered in Section~\ref{sec:simulation}. The first part follows analytically from the Gaussian predictor design, whereas the second can be evaluated from the population joint distribution of $(U_0,Y)$ without explicitly constructing the complexified RKHS.

All simulation models generate $X$ from a multivariate Gaussian distribution. After standardization, $Z\sim N_p(0,I_p)$ and $U_0=\theta_0^\top Z\sim N(0,1)$. Since $Q=(\theta_0,Q_2)$ is orthogonal, $V_0=Q_2^\top Z\sim N_{p-1}(0,I_{p-1})$ and $U_0\perp V_0$. Hence, for every $\omega\in\mathbb S^{p-2}$,
\[
W_\omega=\omega^\top V_0\sim N(0,1),
\]
and therefore
\[
|\varphi_{W_\omega}(t)|
=
e^{-t^2/2}
\leq
\frac{1}{1+t^2/2},
\qquad t\in\mathbb R.
\]
Thus the first part of Assumption~\ref{ass:spectral_identification} holds for all ten simulation models.

It remains to verify the condition on $\mathcal J(a)$. Let $(U_0,Y)$ and $(U_0',Y')$ be independent copies, and define the population-centered response kernel
\[
\widetilde l_\gamma(y,y')
=
l_\gamma(y,y')
-E\{l_\gamma(y,Y')\}
-E\{l_\gamma(Y,y')\}
+E\{l_\gamma(Y,Y')\}.
\]
Since
\[
\langle\xi(Y),\xi(Y')\rangle_{\mathcal H_{l_\gamma}^{\mathbb C}}
=
\widetilde l_\gamma(Y,Y'),
\]
we have
\[
\|G(t)\|_{\mathcal H_{l_\gamma}^{\mathbb C}}^2
=
E\left[
e^{it(U_0-U_0')}
\widetilde l_\gamma(Y,Y')
\right].
\]
By Fubini's theorem and the Gaussian integral,
\[
\mathcal J(a)
=
\sqrt{\frac{\pi}{a}}\,
E\left[
\widetilde l_\gamma(Y,Y')
\exp\left\{-\frac{(U_0-U_0')^2}{4a}\right\}
\right],
\qquad a\geq\frac12.
\]
Differentiating under the integral gives
\[
-\mathcal J'(a)
=
\sqrt{\pi}\,a^{-5/2}
E\left[
\widetilde l_\gamma(Y,Y')
\exp\left\{-\frac{(U_0-U_0')^2}{4a}\right\}
\left\{\frac a2-\frac{(U_0-U_0')^2}{4}\right\}
\right].
\]
Since $Y\not\perp U_0$, $\mathcal J(a)>0$ and $-\mathcal J'(a)>0$. Define
\[
\mathcal L(a)=\frac{\mathcal J(a)}{-\mathcal J'(a)}
\]
and
\[
\nu_\star
=
\left[
\sup_{a\geq1/2}\{\mathcal L(a)-a\}
\right]_+.
\]
Since
\[
\frac{d}{da}\log\{(a+\nu)\mathcal J(a)\}
=
\frac{1}{a+\nu}
-\frac{1}{\mathcal L(a)},
\]
the second part of Assumption~\ref{ass:spectral_identification} holds for some $\nu\in[0,2]$ if and only if $\nu_\star\leq2$. Thus the second condition reduces to evaluating the one-dimensional function $a\mapsto\mathcal L(a)-a$.

For the numerical evaluation, we use
\[
l_\gamma(y,y')
=
\exp\{-\gamma d_{\mathbb S}(y,y')\}
\]
with $\gamma=1$. For numerical stability at large $a$, we use $E\{\widetilde l_\gamma(Y,Y')\}=0$ to remove the vanishing constant term in the Monte Carlo evaluation of $\mathcal J(a)$ and $-\mathcal J'(a)$. Table~\ref{tab:spectral_verification_simulation} reports the resulting values of $\widehat\nu_\star$.

\begin{table}[htbp]
	\centering
	\caption{Numerical assessment of the spectral identification condition for the ten simulation models. The quantity $\widehat\nu_\star$ estimates $\nu_\star=[\sup_{a\geq1/2}\{\mathcal J(a)/[-\mathcal J'(a)]-a\}]_+$. The sufficient condition requires $\nu_\star\leq2$.}
	\label{tab:spectral_verification_simulation}
	\renewcommand{\arraystretch}{1.10}
	\setlength{\tabcolsep}{7pt}
	\begin{tabular}{clccc}
		\toprule
		Model & Response mechanism & $\widehat\nu_\star$ & $a_\star$ & $2-\widehat\nu_\star$ \\
		\midrule
		1 & Expmap--Linear & 0.272 & 0.50 & 1.728 \\
		2 & Expmap--Sin & 0.164 & 0.50 & 1.836 \\
		3 & Expmap--Square & 0.035 & 0.50 & 1.965 \\
		4 & Radial-lognormal--Linear & 0.330 & 0.50 & 1.670 \\
		5 & Radial-lognormal--Sin & 0.181 & 0.50 & 1.819 \\
		6 & Radial-lognormal--Square & 0.050 & 0.50 & 1.950 \\
		7 & Rotating center & 0.030 & 0.50 & 1.970 \\
		8 & Mixture bifurcation & 0.000 & 0.50 & 2.000 \\
		9 & Mean--dispersion & 0.172 & 0.50 & 1.828 \\
		10 & Rotating anisotropy & 0.202 & 0.50 & 1.798 \\
		\bottomrule
	\end{tabular}
\end{table}

All ten values are well below the threshold $2$. The largest value is $\widehat\nu_\star=0.330$ for the Radial-lognormal--Linear model, leaving a margin of approximately $1.670$ relative to the sufficient bound in Assumption~\ref{ass:spectral_identification}. Moreover, the maximizing value is $a_\star=1/2$ for all ten models. Thus the numerical evaluation provides substantial support for the second part of Assumption~\ref{ass:spectral_identification} across all simulation mechanisms. Combined with the analytical Gaussian calculation above, these numerical results provide strong evidence that the spectral identification condition is satisfied for the simulation designs considered here.

\subsection{Analytical verification for broad classes of single-index models}
\label{app:broad_spectral_classes}

Assumption~\ref{ass:spectral_identification} consists of two conceptually distinct requirements. The first controls the characteristic function of the orthogonal component $W_\omega=\omega^\top V_0$, whereas the second controls the spectral behavior of the dependence between $Y$ and the true index $U_0$. We verify these requirements separately and then combine the resulting classes.

\subsubsection{The orthogonal-noise condition}

\begin{proposition}
	\label{prop:cf_noise_closure}
	Let $V_0=(V_1,\ldots,V_{p-1})^\top$, where $V_1,\ldots,V_{p-1}$ are mutually independent, standardized random variables satisfying
	\[
	|\varphi_{V_j}(t)|\leq\frac{1}{1+t^2/2},
	\qquad
	t\in\mathbb R,\quad j=1,\ldots,p-1.
	\]
	Then, for every $\omega\in\mathbb S^{p-2}$,
	\[
	|\varphi_{\omega^\top V_0}(t)|
	\leq
	\frac{1}{1+t^2/2},
	\qquad t\in\mathbb R.
	\]
\end{proposition}

\begin{proof}[\textbf{Proof of Proposition~\ref{prop:cf_noise_closure}}]
	By independence,
	\[
	|\varphi_{\omega^\top V_0}(t)|
	=
	\prod_{j=1}^{p-1}|\varphi_{V_j}(\omega_jt)|
	\leq
	\prod_{j=1}^{p-1}
	\left(1+\frac{\omega_j^2t^2}{2}\right)^{-1}.
	\]
	Since $\prod_j(1+a_j)\geq1+\sum_j a_j$ for $a_j\geq0$ and $\sum_j\omega_j^2=1$,
	\[
	\prod_{j=1}^{p-1}
	\left(1+\frac{\omega_j^2t^2}{2}\right)
	\geq
	1+\frac{t^2}{2},
	\]
	which proves the result.
\end{proof}

\begin{corollary}
	\label{cor:cf_noise_examples}
	The condition in Proposition~\ref{prop:cf_noise_closure} is satisfied when each coordinate of $V_0$ belongs, possibly with different distributions across coordinates, to any of the following standardized families: Gaussian, Laplace, logistic, or the symmetric generalized-Laplace family with characteristic function
	\[
	\varphi_\alpha(t)
	=
	\left(1+\frac{t^2}{2\alpha}\right)^{-\alpha},
	\qquad \alpha\geq1.
	\]
\end{corollary}

\begin{proof}[\textbf{Proof of Corollary~\ref{cor:cf_noise_examples}}]
	For a standard Gaussian variable, $|\varphi(t)|=e^{-t^2/2}\leq(1+t^2/2)^{-1}$. For a standardized Laplace variable, $|\varphi(t)|=(1+t^2/2)^{-1}$. For a standardized logistic variable,
	\[
	|\varphi(t)|
	=
	\frac{\sqrt3\,|t|}{\sinh(\sqrt3\,|t|)}
	\leq
	\frac{1}{1+t^2/2},
	\]
	where the inequality follows from $\sinh x\geq x+x^3/6$. Finally, for the generalized-Laplace family, Bernoulli's inequality gives
	\[
	\left(1+\frac{t^2}{2\alpha}\right)^\alpha
	\geq
	1+\frac{t^2}{2},
	\qquad \alpha\geq1,
	\]
	which yields the desired bound.
\end{proof}

For non-Gaussian predictors, the independence condition $U_0\perp V_0$ can be accommodated through the index-aligned construction
\[
Z=\theta_0U_0+Q_2V_0,
\]
where $U_0\perp V_0$, $EU_0=0$, $\operatorname{Var}(U_0)=1$, $EV_0=0$, and $\operatorname{Var}(V_0)=I_{p-1}$. Then $EZ=0$, $\operatorname{Var}(Z)=I_p$, $\theta_0^\top Z=U_0$, and $Q_2^\top Z=V_0$.

\subsubsection{Gaussian indices with nonnegative Hermite spectrum}

Suppose $U_0\sim N(0,1)$ and define
\[
\mu_\xi(u)=E\{\xi(Y)\mid U_0=u\}.
\]
Since $l$ is bounded, $\mu_\xi(U_0)$ is square integrable and admits a Hilbert-valued Hermite expansion
\[
\mu_\xi(u)=\sum_{r\geq1}v_rH_r(u),
\]
where the normalization constants are absorbed into $v_r$.

\begin{proposition}
	\label{prop:gaussian_positive_spectrum}
	Suppose $U_0\sim N(0,1)$ and
	\[
	\left\|
	\sum_{r\geq1}(i\sqrt{s})^rv_r
	\right\|_{\mathcal H_{l}^{\mathbb C}}^2
	=
	\sum_{j\geq1}a_js^j,
	\qquad a_j\geq0.
	\]
	Then $a\mapsto(a+1/2)\mathcal J(a)$ is nonincreasing on $[1/2,\infty)$. Hence the second part of Assumption~\ref{ass:spectral_identification} holds with $\nu=1/2$.
\end{proposition}

\begin{proof}[\textbf{Proof of Proposition~\ref{prop:gaussian_positive_spectrum}}]
	The Gaussian--Hermite identity gives
	\[
	G(t)
	=
	e^{-t^2/2}
	\sum_{r\geq1}(it)^rv_r,
	\]
	and hence
	\[
	\|G(t)\|_{\mathcal H_{l}^{\mathbb C}}^2
	=
	e^{-t^2}
	\sum_{j\geq1}a_jt^{2j}.
	\]
	Therefore
	\[
	\mathcal J(a)
	=
	\sum_{j\geq1}
	a_j\Gamma\left(j+\frac12\right)
	(a+1)^{-(j+1/2)}.
	\]
	For every $j\geq1$ and $a\geq1/2$,
	\[
	\frac{d}{da}
	\left\{
	\left(a+\frac12\right)
	(a+1)^{-(j+1/2)}
	\right\}
	\leq0.
	\]
	Since $a_j\geq0$, summation preserves monotonicity.
\end{proof}

\subsubsection{Identification under constant conditional Fr\'echet means}

We consider a spherical response whose conditional dispersion varies with the index while its conditional Fr\'echet mean remains constant. This example illustrates how distributional information can identify the structural direction when conditional location provides no information about it.

Let $Z\sim N_p(0,I_p)$ and $U_0=\theta_0^\top Z$, where $\theta_0\in\Theta_\theta$ and $\theta_{0,1}>0$. Let $\mu\in\mathbb S_+^{q-1}$ have strictly positive coordinates and let $b$ be a unit tangent vector at $\mu$. Choose $0<r<\pi/4$ sufficiently small that $y_\pm=\cos(r)\mu\pm\sin(r)b$ belong to $\mathbb S_+^{q-1}$. Define $\rho(u)=1-\exp(-u^2/2)$. Conditional on $Z$, let
\[
P(Y=\mu\mid Z)=1-\rho(U_0),\qquad
P(Y=y_+\mid Z)=P(Y=y_-\mid Z)=\frac{\rho(U_0)}{2}.
\]

\begin{proposition}
\label{prop:constant_frechet_mean}
Suppose that $l$ is a bounded characteristic positive definite kernel on $\mathbb S_+^{q-1}$. Under the preceding model, the conditional Fr\'echet mean satisfies $E_\oplus(Y\mid Z)=\mu$, and the conditional Fr\'echet variance equals $r^2\rho(U_0)$. Moreover, Assumption~\ref{ass:spectral_identification} holds with $\nu=1/2$. Consequently, the population HFIR criterion identifies $\theta_0$ up to sign.
\end{proposition}

\begin{proof}[\textbf{Proof of Proposition~\ref{prop:constant_frechet_mean}}]
Since $d_{\mathbb S}(y_+,y_-)=2r$, the triangle inequality gives
\[
\frac{d_{\mathbb S}^2(y,y_+)+d_{\mathbb S}^2(y,y_-)}{2}
\geq\frac{d_{\mathbb S}^2(y_+,y_-)}{4}=r^2
\]
for every $y\in\mathbb S_+^{q-1}$. Equality holds at $y=\mu$. Since $1-\rho(u)>0$ for every finite $u$, the conditional Fr\'echet loss has the unique minimizer $\mu$. Evaluating the loss at $\mu$ gives the conditional Fr\'echet variance $r^2\rho(U_0)$.

Define
\[
v_l=\frac{l(y_+,\cdot)+l(y_-,\cdot)}{2}-l(\mu,\cdot).
\]
The characteristic property of $l$ implies $v_l\neq0$. Since $E\{\rho(U_0)\}=1-1/\sqrt{2}$, the centered conditional kernel embedding satisfies
\[
\mu_\xi(u)=E\{\xi(Y)\mid U_0=u\}
=\left\{\frac{1}{\sqrt{2}}-e^{-u^2/2}\right\}v_l.
\]
Using $U_0\sim N(0,1)$ and the identity $E\{\exp(itU_0-U_0^2/2)\}=2^{-1/2}\exp(-t^2/4)$, we obtain
\[
G(t)=E\{e^{itU_0}\xi(Y)\}
=-\frac{1}{\sqrt{2}}e^{-t^2/2}\left(e^{t^2/4}-1\right)v_l.
\]
It follows that
\[
\|G(t)\|_{\mathcal H_l^{\mathbb C}}^2
=\frac12e^{-t^2}\left(e^{t^2/4}-1\right)^2\|v_l\|_{\mathcal H_l}^2.
\]
The power series of $(e^{s/4}-1)^2$ has nonnegative coefficients. Proposition~\ref{prop:gaussian_positive_spectrum} therefore establishes the second part of Assumption~\ref{ass:spectral_identification} with $\nu=1/2$.

Since $Z$ is standard Gaussian, $U_0\perp V_0$ and $W_\omega\sim N(0,1)$ for every $\omega\in\mathbb S^{p-2}$. Hence $|\varphi_{W_\omega}(t)|=e^{-t^2/2}\leq(1+t^2/2)^{-1}$, which verifies the first part of Assumption~\ref{ass:spectral_identification}. Finally, $Y\perp Z\mid U_0$ by construction, and $Y\not\perp U_0$ because $\rho$ is nonconstant. The conclusion follows from Theorem~\ref{thm:hsic_identification}.
\end{proof}

For every candidate direction $\theta\in\mathbb S^{p-1}$, the conditional Fr\'echet mean given $\theta^\top Z$ remains equal to $\mu$. The corresponding population prediction loss is therefore constant across directions. The population HSIC criterion attains its maximum only at $\pm\theta_0$. This example shows that variation in conditional dispersion alone can provide sufficient information for HFIR to recover the structural direction.

\subsubsection{Probit, logit, and robit binary-index models}

Let $y_0,y_1\in\mathbb S_+^{q-1}$ be distinct and consider
\[
P(Y=y_1\mid U_0=u)=F(au),
\qquad
P(Y=y_0\mid U_0=u)=1-F(au),
\]
where $a\neq0$ and $F(-x)=1-F(x)$.

\begin{proposition}
	\label{prop:binary_normal_mixture}
	Suppose $U_0\sim N(0,1)$ and the symmetric link distribution admits the normal scale-mixture representation
	\[
	F(x)=\int_0^\infty\Phi(x/s)\,dH(s)
	\]
	for some probability distribution $H$ on $(0,\infty)$. Then $a\mapsto(a+1/2)\mathcal J(a)$ is nonincreasing on $[1/2,\infty)$. Hence the second part of Assumption~\ref{ass:spectral_identification} holds with $\nu=1/2$.
\end{proposition}

\begin{proof}[\textbf{Proof of Proposition~\ref{prop:binary_normal_mixture}}]
	Symmetry of $F$ and $U_0$ gives $P(Y=y_1)=1/2$, and therefore
	\[
	\mu_\xi(u)
	=
	\{F(au)-1/2\}v,
	\qquad
	v=l(y_1,\cdot)-l(y_0,\cdot).
	\]
	For fixed $s>0$, let $\rho_s=a/\sqrt{a^2+s^2}$. A Gaussian calculation yields
	\[
	E\left[
	e^{itU_0}
	\left\{
	\Phi(aU_0/s)-\frac12
	\right\}
	\right]
	=
	\frac{i}{2}
	e^{-t^2/2}
	\operatorname{erfi}
	\left(
	\frac{\rho_st}{\sqrt2}
	\right).
	\]
	Since
	\[
	\operatorname{erfi}(x)
	=
	\frac{2}{\sqrt\pi}
	\sum_{k=0}^\infty
	\frac{x^{2k+1}}{k!(2k+1)},
	\]
	all odd-power coefficients have the same sign. Integration with respect to $H$ preserves this property, and consequently
	\[
	\|G(t)\|_{\mathcal H_{l}^{\mathbb C}}^2
	=
	e^{-t^2}
	\sum_{j\geq1}a_jt^{2j},
	\qquad a_j\geq0.
	\]
	Proposition~\ref{prop:gaussian_positive_spectrum} therefore applies.
\end{proof}

\begin{corollary}
	\label{cor:binary_standard_links}
	The second part of Assumption~\ref{ass:spectral_identification} holds with $\nu=1/2$ for zero-intercept probit, logit, and robit single-index models with a standard Gaussian index.
\end{corollary}

\begin{proof}[\textbf{Proof of Corollary~\ref{cor:binary_standard_links}}]
	The probit distribution corresponds to a degenerate mixing distribution in Proposition~\ref{prop:binary_normal_mixture}. The logistic distribution admits an exact normal scale-mixture representation, and the Student-$t$ distribution underlying the robit link is a normal scale mixture. Hence Proposition~\ref{prop:binary_normal_mixture} applies to all three links.
\end{proof}

\subsubsection{Non-Gaussian score-link models}

Let $U_0$ have an absolutely continuous density $f$, characteristic function $\varphi_U$, and score
\[
\psi(u)=-\frac{f'(u)}{f(u)}.
\]
Suppose, for some nonzero $v\in\mathcal H_{l}$ and constant $c\neq0$,
\[
E\{\xi(Y)\mid U_0=u\}=c\psi(u)v.
\]

\begin{proposition}
	\label{prop:score_link}
	Suppose the required integration-by-parts operations are valid, $\varphi_U(t)\neq0$, and
	\[
	A_U(t)
	:=
	-t\frac{d}{dt}\log|\varphi_U(t)|
	\leq
	t^2,
	\qquad t\in\mathbb R.
	\]
	Then $a\mapsto(a+1)\mathcal J(a)$ is strictly decreasing on $[1/2,\infty)$. Hence the second part of Assumption~\ref{ass:spectral_identification} holds with $\nu=1$.
\end{proposition}

\begin{proof}[\textbf{Proof of Proposition~\ref{prop:score_link}}]
	Integration by parts gives
	\[
	G(t)=cit\varphi_U(t)v.
	\]
	Up to a positive multiplicative constant,
	\[
	\mathcal J(a)
	=
	\int_{\mathbb R}
	t^2e^{-at^2}
	|\varphi_U(t)|^2dt.
	\]
	Let $P_a$ denote the probability measure with density proportional to the integrand and define
	\[
	R(a)
	=
	-\frac{\mathcal J'(a)}{\mathcal J(a)}
	=
	E_a(T^2).
	\]
	Integrating the derivative of $t^3e^{-at^2}|\varphi_U(t)|^2$ over $\mathbb R$ yields
	\[
	aR(a)+E_a\{A_U(T)\}
	=
	\frac32.
	\]
	Since $A_U(T)\leq T^2$,
	\[
	(a+1)R(a)\geq\frac32.
	\]
	Consequently,
	\[
	\frac{d}{da}
	\log\{(a+1)\mathcal J(a)\}
	=
	\frac1{a+1}-R(a)
	\leq
	-\frac{1}{2(a+1)}
	<
	0,
	\]
	which proves the result.
\end{proof}

The score-link condition is a sufficient response construction rather than a restriction in Theorem~\ref{thm:hsic_identification}. For example, if $\psi$ is bounded, choose two distinct points $y_0,y_1\in\mathbb S_+^{q-1}$ and, for sufficiently small $\delta>0$, define
\[
P(Y=y_1\mid U_0=u)
=
\frac12+\delta\psi(u).
\]
Since $E\{\psi(U_0)\}=0$, the resulting conditional mean embedding is proportional to $\psi(u)$ and Proposition~\ref{prop:score_link} applies.

\begin{corollary}
	\label{cor:score_link_examples}
	Proposition~\ref{prop:score_link} applies to standardized Laplace and symmetric generalized-Laplace indices with
	\[
	\varphi_\alpha(t)
	=
	\left(1+\frac{t^2}{2\alpha}\right)^{-\alpha},
	\qquad \alpha\geq1.
	\]
\end{corollary}

\begin{proof}[\textbf{Proof of Corollary~\ref{cor:score_link_examples}}]
	For this family,
	\[
	A_U(t)
	=
	\frac{t^2}{1+t^2/(2\alpha)}
	\leq
	t^2.
	\]
	The standardized Laplace distribution corresponds to $\alpha=1$.
\end{proof}

\begin{corollary}[Heavy-tailed Student-$t$ indices]
	\label{cor:student_score_link}
	Let $U_0$ follow a standardized Student-$t$ distribution with $\kappa>2$ degrees of freedom. Then the attenuation condition in Proposition~\ref{prop:score_link} holds, and therefore $a\mapsto(a+1)\mathcal J(a)$ is nonincreasing for the corresponding score-link model.
\end{corollary}

\begin{proof}[\textbf{Proof of Corollary~\ref{cor:student_score_link}}]
	Let $\lambda=\kappa/2$ and $x=\sqrt{\kappa-2}\,|t|$. For $t\neq0$, the characteristic function of the standardized Student-$t$ distribution is
	\[
	\varphi_U(t)
	=
	\frac{2^{1-\lambda}}{\Gamma(\lambda)}
	x^\lambda K_\lambda(x),
	\]
	where $K_\lambda$ is the modified Bessel function of the second kind. Using
	\[
	\frac{d}{dx}\{x^\lambda K_\lambda(x)\}
	=
	-x^\lambda K_{\lambda-1}(x),
	\]
	we obtain
	\[
	A_U(t)
	=
	x\frac{K_{\lambda-1}(x)}{K_\lambda(x)}.
	\]
	The recurrence relation
	\[
	K_\lambda(x)
	=
	K_{\lambda-2}(x)
	+
	\frac{2(\lambda-1)}{x}
	K_{\lambda-1}(x)
	\]
	and positivity of $K_\nu(x)$ imply
	\[
	\frac{K_{\lambda-1}(x)}{K_\lambda(x)}
	<
	\frac{x}{2(\lambda-1)}.
	\]
	Since $2(\lambda-1)=\kappa-2$,
	\[
	A_U(t)
	<
	\frac{x^2}{\kappa-2}
	=
	t^2,
	\qquad t\neq0.
	\]
	At $t=0$, $A_U(0)=0$ by continuity. Proposition~\ref{prop:score_link} therefore applies.
\end{proof}

\begin{corollary}
	\label{cor:broad_spectral_classes}
	Assumption~\ref{ass:spectral_identification} holds whenever $U_0\perp V_0$, the orthogonal component $V_0$ satisfies Proposition~\ref{prop:cf_noise_closure}, and the index--response pair $(U_0,Y)$ satisfies Proposition~\ref{prop:gaussian_positive_spectrum}, Proposition~\ref{prop:binary_normal_mixture}, or Proposition~\ref{prop:score_link}.
\end{corollary}

\begin{proof}[\textbf{Proof of Corollary~\ref{cor:broad_spectral_classes}}]
	Proposition~\ref{prop:cf_noise_closure} verifies the first part of Assumption~\ref{ass:spectral_identification}, while Propositions~\ref{prop:gaussian_positive_spectrum}, \ref{prop:binary_normal_mixture}, and \ref{prop:score_link} verify its second part for the corresponding index--response classes. Combining the two components proves the result.
\end{proof}

\begin{remark}
\label{rem:spectral_condition_scope}
The preceding results establish Assumption~\ref{ass:spectral_identification} for several classes of single index models. These include Gaussian index models with nonnegative Hermite spectra, probit, logit, and robit models with standard Gaussian indices, and score link models with non-Gaussian indices. Proposition~\ref{prop:constant_frechet_mean} also verifies the spectral condition for a spherical response with constant conditional Fr\'echet mean and varying conditional dispersion. The admissible orthogonal components include Gaussian, Laplace, logistic, and generalized Laplace distributions under the conditions of Proposition~\ref{prop:cf_noise_closure}. These results illustrate the scope of the spectral condition across different predictor distributions and response mechanisms. The condition provides a sufficient criterion for population identification.
\end{remark}

\section{Consistency of the HFIR Estimator}
\label{app:consistency}

Before proving Theorem~\ref{thm:beta_consistency}, we first establish several auxiliary results needed for the uniform convergence of the empirical HSIC criterion and the treatment of the estimated standardization.

In this section, we rescale $l$, if necessary, so that $|l(y,y')|\leq1$ for all $y,y'\in\Omega$. A fixed positive rescaling multiplies the population and empirical HSIC criteria by the same constant, preserving their maximizers and uniform convergence properties.

\begin{lemma}
	\label{lem:kernel-regularity}
	Under Assumption~\ref{ass:moment}, $0<k_\theta(Z_1,Z_2)\leq1$ for $\theta\in\Theta_\theta$. Moreover, for any $\theta_1,\theta_2\in\Theta_\theta$,
	\[
	\left|k_{\theta_1}(Z_1,Z_2)-k_{\theta_2}(Z_1,Z_2)\right|
	\leq
	\|Z_1-Z_2\|^2\|\theta_1-\theta_2\|.
	\]
	Furthermore, $E\|Z_1-Z_2\|^2=2p<\infty$.
\end{lemma}

\begin{proof}[\textbf{Proof of Lemma~\ref{lem:kernel-regularity}}]
	The boundedness follows immediately from the definition of the Gaussian kernel. Let $\Delta Z=Z_1-Z_2$. Then
	\[
	\nabla_\theta k_\theta(Z_1,Z_2)
	=
	-(\theta^\top\Delta Z)\Delta Z\,k_\theta(Z_1,Z_2).
	\]
	For every $\theta$ in the closed unit ball, $\|\nabla_\theta k_\theta(Z_1,Z_2)\|\leq\|\Delta Z\|^2$. Hence, by the mean value theorem,
	\[
	\left|k_{\theta_1}(Z_1,Z_2)-k_{\theta_2}(Z_1,Z_2)\right|
	\leq
	\|Z_1-Z_2\|^2\|\theta_1-\theta_2\|.
	\]
	Since $E(Z)=0$ and $\operatorname{Var}(Z)=I_p$, $E\|Z\|^2=\operatorname{tr}\{\operatorname{Var}(Z)\}=p$. Since $Z_1$ and $Z_2$ are independent,
	\[
	E\|Z_1-Z_2\|^2
	=
	E\|Z_1\|^2+E\|Z_2\|^2-2E(Z_1^\top Z_2)
	=
	2p.
	\]
\end{proof}

\vspace{1em}

\begin{lemma}
	\label{lem:uniform-convergence}
	Under Assumption~\ref{ass:moment},
	\[
	\sup_{\theta\in\Theta_\theta}
	\left|
	\widetilde M_n(\theta)-M(\theta)
	\right|
	\xrightarrow{p}0.
	\]
\end{lemma}

\begin{proof}[\textbf{Proof of Lemma~\ref{lem:uniform-convergence}}]
	It is sufficient to prove the uniform convergence of $\widetilde A_n$, $\widetilde B_n$, and $\widetilde C_n$ to $A$, $B$, and $C$, respectively. Set $G_{ij}={\|Z_i-Z_j\|^2}$. By Lemma~\ref{lem:kernel-regularity}, for any $\theta,\theta'\in\Theta_\theta$,
	\[
	|k_\theta(Z_i,Z_j)-k_{\theta'}(Z_i,Z_j)|
	\leq G_{ij}\|\theta-\theta'\|.
	\]
	
	We first consider $\widetilde A_n$. Since $|l|\leq1$,
	\[
	|\widetilde A_n(\theta)-\widetilde A_n(\theta')|
	\leq
	\|\theta-\theta'\|\frac{1}{n^2}\sum_{i,j=1}^nG_{ij},
	\qquad
	|A(\theta)-A(\theta')|
	\leq
	E(G_{12})\|\theta-\theta'\|.
	\]
	Fix $\varepsilon>0$, and choose a fixed $\delta>0$ such that $\delta E(G_{12})<\frac{\varepsilon}{3}$. Since $\Theta_\theta$ is compact, there exists a finite $\delta$-net $\{\theta_1,\ldots,\theta_{N_\delta}\}\subset\Theta_\theta$. For every $\theta\in\Theta_\theta$, choose $\theta_j$ such that $\|\theta-\theta_j\|\leq\delta$. By the triangle inequality,
	\[
	|\widetilde A_n(\theta)-A(\theta)|
	\leq
	|\widetilde A_n(\theta)-\widetilde A_n(\theta_j)|
	+
	|\widetilde A_n(\theta_j)-A(\theta_j)|
	+
	|A(\theta_j)-A(\theta)|.
	\]
	Consequently,
	\[
	\sup_{\theta\in\Theta_\theta}|\widetilde A_n(\theta)-A(\theta)|
	\leq
	R_{n,\delta}+\delta G_n+\delta E(G_{12}),
	\]
	where $R_{n,\delta}=\max_{1\leq j\leq N_\delta}|\widetilde A_n(\theta_j)-A(\theta_j)|$ and $G_n=\frac{1}{n^2}\sum_{i,j=1}^nG_{ij}$. Therefore,
	\begin{align*}
		&P\left\{\sup_{\theta\in\Theta_\theta}|\widetilde A_n(\theta)-A(\theta)|>\varepsilon\right\}\\
		&\qquad\leq
		P\left\{R_{n,\delta}>\frac{\varepsilon}{3}\right\}
		+
		P\left\{\delta G_n>\frac{\varepsilon}{3}\right\}
		+
		\mathbf 1\left\{\delta E(G_{12})>\frac{\varepsilon}{3}\right\}.
	\end{align*}
	The last term is zero by the choice of $\delta$.
	
	For each fixed $j$, the weak law of large numbers for bounded $V$-statistics gives $\widetilde A_n(\theta_j)\xrightarrow{p}A(\theta_j)$. Since $N_\delta<\infty$,
	\[
	P\left\{R_{n,\delta}>\frac{\varepsilon}{3}\right\}
	\leq
	\sum_{j=1}^{N_\delta}
	P\left\{|\widetilde A_n(\theta_j)-A(\theta_j)|>\frac{\varepsilon}{3}\right\}
	\to0.
	\]
	Moreover, $G_n\xrightarrow{p}E(G_{12})$. Because $E(G_{12})<\frac{\varepsilon}{3\delta}$, we have $P\{\delta G_n>\frac{\varepsilon}{3}\}\to0$. Hence
	\[
	\sup_{\theta\in\Theta_\theta}|\widetilde A_n(\theta)-A(\theta)|
	\xrightarrow{p}0.
	\]
	
	For $\widetilde B_n$, define $U_n(\theta)=\frac{1}{n^2}\sum_{i,j=1}^nk_\theta(Z_i,Z_j)$ and $V_n=\frac{1}{n^2}\sum_{r,s=1}^nl(Y_r,Y_s)$. Then $\widetilde B_n(\theta)=U_n(\theta)V_n$. The preceding finite-net argument, with the factor $l$ removed, gives
	\[
	\sup_{\theta\in\Theta_\theta}
	\left|U_n(\theta)-E\{k_\theta(Z_1,Z_2)\}\right|
	\xrightarrow{p}0.
	\]
	Also, $V_n\xrightarrow{p}E\{l(Y_1,Y_2)\}$. Therefore,
	\begin{align*}
		\sup_{\theta\in\Theta_\theta}|\widetilde B_n(\theta)-B(\theta)|
		&\leq
		|V_n|\sup_{\theta\in\Theta_\theta}
		\left|U_n(\theta)-E\{k_\theta(Z_1,Z_2)\}\right|\\
		&\quad+
		\sup_{\theta\in\Theta_\theta}E\{k_\theta(Z_1,Z_2)\}
		\left|V_n-E\{l(Y_1,Y_2)\}\right|.
	\end{align*}
	Since $0<k_\theta\leq1$ and $|l|\leq1$, it follows that
	\[
	\sup_{\theta\in\Theta_\theta}|\widetilde B_n(\theta)-B(\theta)|
	\xrightarrow{p}0.
	\]
	
	Finally, consider $\widetilde C_n$. Define $m_{k,\theta}(x)=E\{k_\theta(x,Z_2)\}$ and $m_l(y)=E\{l(y,Y_2)\}$. Let $O_i=(Z_i,Y_i)$. Since $O_1,O_2,O_3$ are independent copies of $O=(Z,Y)$,
	\[
	C(\theta)=E\{m_{k,\theta}(Z_1)m_l(Y_1)\}.
	\]
	Define $\widehat m_{k,\theta}(Z_i)=\frac{1}{n}\sum_{j=1}^nk_\theta(Z_i,Z_j)$ and $\widehat m_l(Y_i)=\frac{1}{n}\sum_{r=1}^nl(Y_i,Y_r)$. Then
	\[
	\widetilde C_n(\theta)
	=
	\frac{1}{n}\sum_{i=1}^n
	\widehat m_{k,\theta}(Z_i)\widehat m_l(Y_i).
	\]
	Adding and subtracting the corresponding conditional expectations,
	\begin{align*}
		\widetilde C_n(\theta)-C(\theta)
		&=
		\frac{1}{n}\sum_{i=1}^n
		\{\widehat m_{k,\theta}(Z_i)-m_{k,\theta}(Z_i)\}\widehat m_l(Y_i)\\
		&\quad+
		\frac{1}{n}\sum_{i=1}^n
		m_{k,\theta}(Z_i)\{\widehat m_l(Y_i)-m_l(Y_i)\}\\
		&\quad+
		\frac{1}{n}\sum_{i=1}^n
		m_{k,\theta}(Z_i)m_l(Y_i)-C(\theta).
	\end{align*}
	
	For fixed $\theta$, conditional on $Z_i$,
	\[
	\widehat m_{k,\theta}(Z_i)-m_{k,\theta}(Z_i)
	=
	\frac{1}{n}\{k_\theta(Z_i,Z_i)-m_{k,\theta}(Z_i)\}
	+
	\frac{1}{n}\sum_{j\ne i}\{k_\theta(Z_i,Z_j)-m_{k,\theta}(Z_i)\}.
	\]
	The terms in the sum are conditionally independent and have conditional mean zero. Hence,
	\begin{align*}
		&E\left[\left.\{\widehat m_{k,\theta}(Z_i)-m_{k,\theta}(Z_i)\}^2\right|Z_i\right]\\
		&\quad=
		\frac{n-1}{n^2}\operatorname{Var}\{k_\theta(Z_i,Z_j)\mid Z_i\}
		+
		\frac{1}{n^2}\{k_\theta(Z_i,Z_i)-m_{k,\theta}(Z_i)\}^2
		\leq\frac{1}{n},
	\end{align*}
	where the last inequality follows from $0<k_\theta\leq1$. Therefore,
	\[
	E\left[\{\widehat m_{k,\theta}(Z_i)-m_{k,\theta}(Z_i)\}^2\right]
	=O(n^{-1}).
	\]
	The same argument, conditional on $Y_i$, gives
	\[
	E\left[\{\widehat m_l(Y_i)-m_l(Y_i)\}^2\right]
	=O(n^{-1}).
	\]
	Since $|\widehat m_l(Y_i)|\leq1$ and $0\leq m_{k,\theta}(Z_i)\leq1$, the Cauchy--Schwarz and Markov inequalities imply that the first two terms in the preceding decomposition are $o_p(1)$. The last term is $o_p(1)$ by the law of large numbers. Hence, for every fixed $\theta\in\Theta_\theta$,
	\[
	\widetilde C_n(\theta)\xrightarrow{p}C(\theta).
	\]
	
	Furthermore, for any $\theta,\theta'\in\Theta_\theta$,
	\begin{align*}
		|\widetilde C_n(\theta)-\widetilde C_n(\theta')|
		&\leq
		\frac{1}{n^3}\sum_{i,j,r=1}^n
		|k_\theta(Z_i,Z_j)-k_{\theta'}(Z_i,Z_j)||l(Y_i,Y_r)|\\
		&\leq
		\|\theta-\theta'\|\frac{1}{n^3}\sum_{i,j,r=1}^nG_{ij}
		=
		\|\theta-\theta'\|G_n.
	\end{align*}
	Similarly, $|C(\theta)-C(\theta')|\leq E(G_{12})\|\theta-\theta'\|$. The same finite-net argument used for $\widetilde A_n$, together with the pointwise convergence of $\widetilde C_n$, therefore gives
	\[
	\sup_{\theta\in\Theta_\theta}|\widetilde C_n(\theta)-C(\theta)|
	\xrightarrow{p}0.
	\]
	
	Combining the three results,
	\begin{align*}
		\sup_{\theta\in\Theta_\theta}|\widetilde M_n(\theta)-M(\theta)|
		&\leq
		\sup_{\theta\in\Theta_\theta}|\widetilde A_n(\theta)-A(\theta)|
		+
		\sup_{\theta\in\Theta_\theta}|\widetilde B_n(\theta)-B(\theta)|\\
		&\quad+
		2\sup_{\theta\in\Theta_\theta}|\widetilde C_n(\theta)-C(\theta)|
		\xrightarrow{p}0.
	\end{align*}
\end{proof}

\vspace{1em}

\begin{lemma}\label{lem:standardization_consistency}
	Let $\bar X=\frac1n\sum_{i=1}^nX_i$ and $\widehat\Sigma_X=\frac1n\sum_{i=1}^n(X_i-\bar X)(X_i-\bar X)^\top$. Under Assumption~\ref{ass:moment}, $\bar X\xrightarrow{p}\mu_X$ and $\widehat\Sigma_X\xrightarrow{p}\Sigma_X$. Moreover, with probability tending to one, $\widehat\Sigma_X$ is positive definite and $\widehat\Sigma_X^{-1/2}\xrightarrow{p}\Sigma_X^{-1/2}$.
\end{lemma}

\begin{proof}[\textbf{Proof of Lemma~\ref{lem:standardization_consistency}}]
	By Assumption~\ref{ass:moment}, $E\|X\|^4<\infty$, and hence $E\|X\|^2<\infty$. The law of large numbers gives $\bar X\xrightarrow{p}\mu_X$ and
	\[
	\frac1n\sum_{i=1}^nX_iX_i^\top\xrightarrow{p}E(XX^\top).
	\]
	Since $\widehat\Sigma_X=\frac1n\sum_{i=1}^nX_iX_i^\top-\bar X\bar X^\top$, it follows that
	\[
	\widehat\Sigma_X\xrightarrow{p}E(XX^\top)-\mu_X\mu_X^\top=\Sigma_X.
	\]
	By Assumption~\ref{ass:moment}, $\Sigma_X$ is positive definite, so $\lambda_{\min}(\Sigma_X)>0$. Since eigenvalues are continuous functions of a symmetric matrix,
	\[
	\lambda_{\min}(\widehat\Sigma_X)\xrightarrow{p}\lambda_{\min}(\Sigma_X)>0,
	\]
	and hence $P\{\widehat\Sigma_X\succ0\}\to1$. Finally, the map $A\mapsto A^{-1/2}$ is continuous on the cone of positive definite matrices. Thus, by the continuous mapping theorem, $\widehat\Sigma_X^{-1/2}\xrightarrow{p}\Sigma_X^{-1/2}$.
\end{proof}

\vspace{1em}

\begin{lemma}\label{lem:feasible_oracle_equivalence}
	Define $\widehat Z_i=\widehat\Sigma_X^{-1/2}(X_i-\bar X)$ and, for $\theta\in\Theta_\theta$, $\widehat k_{\theta,ij}=\exp\left\{-\frac12{[\theta^\top(\widehat Z_i-\widehat Z_j)]^2}\right\}$. Let $\widehat K_{\theta,ij}=\widehat k_{\theta,ij}$ and define the feasible empirical HSIC criterion by $\widehat M_n(\theta)=\frac1{n^2}\operatorname{tr}(\widehat K_\theta HLH)$. Under Assumption~\ref{ass:moment},
	\[
	\sup_{\theta\in\Theta_\theta}\left|\widehat M_n(\theta)-\widetilde M_n(\theta)\right|\xrightarrow{p}0.
	\]
\end{lemma}

\begin{proof}[\textbf{Proof of Lemma~\ref{lem:feasible_oracle_equivalence}}]
	Write $A=\Sigma_X^{-1/2}$ and $\widehat A=\widehat\Sigma_X^{-1/2}$. Since $\widehat Z_i-\widehat Z_j=\widehat A(X_i-X_j)$ and $Z_i-Z_j=A(X_i-X_j)$, the sample mean $\bar X$ cancels from all pairwise projected differences.
	
	Let $f(t)=\exp(-t^2/2)$. Since $f'(t)=-t\exp(-t^2/2)$, there exists a finite constant $C<\infty$ such that $\sup_{t\in\mathbb R}|f'(t)|\leq C$. Therefore, by the mean value theorem, uniformly over $\theta\in\Theta_\theta$,
	\[
	\left|\widehat k_{\theta,ij}-k_\theta(Z_i,Z_j)\right|
	\leq
	C\left|\theta^\top(\widehat A-A)(X_i-X_j)\right|
	\leq
	C\|\widehat A-A\|_{\mathrm{op}}\|X_i-X_j\|.
	\]
	Hence, defining $D_n=\frac1{n^2}\sum_{i,j=1}^n\sup_{\theta\in\Theta_\theta}\left|\widehat k_{\theta,ij}-k_\theta(Z_i,Z_j)\right|$, we obtain
	\[
	D_n\leq C\|\widehat A-A\|_{\mathrm{op}}\frac1{n^2}\sum_{i,j=1}^n\|X_i-X_j\|
	\leq 2C\|\widehat A-A\|_{\mathrm{op}}\frac1n\sum_{i=1}^n\|X_i\|.
	\]
	Since Assumption~\ref{ass:moment} implies $E\|X\|<\infty$, the law of large numbers yields $\frac1n\sum_{i=1}^n\|X_i\|=O_p(1)$. By Lemma~\ref{lem:standardization_consistency}, $\|\widehat A-A\|_{\mathrm{op}}=o_p(1)$. Consequently, $D_n=o_p(1)$.
	
	Write $\widehat M_n(\theta)=\widehat A_n(\theta)+\widehat B_n(\theta)-2\widehat C_n(\theta)$ in the same manner as $\widetilde M_n(\theta)$. Since $|l(Y_i,Y_j)|\leq1$, we have
	\[
	\sup_{\theta\in\Theta_\theta}\left|\widehat A_n(\theta)-\widetilde A_n(\theta)\right|\leq D_n,\qquad
	\sup_{\theta\in\Theta_\theta}\left|\widehat B_n(\theta)-\widetilde B_n(\theta)\right|\leq D_n,\qquad
	\sup_{\theta\in\Theta_\theta}\left|\widehat C_n(\theta)-\widetilde C_n(\theta)\right|\leq D_n.
	\]
	Therefore,
	\[
	\sup_{\theta\in\Theta_\theta}\left|\widehat M_n(\theta)-\widetilde M_n(\theta)\right|\leq4D_n=o_p(1).
	\]
\end{proof}

\vspace{1em}

\begin{lemma}
	\label{lem:feasible_theta_consistency}
	Let $\widehat\theta\in\operatorname*{arg\,max}_{\theta\in\Theta_\theta}\widehat M_n(\theta)$. Under Assumptions~\ref{ass:moment} and \ref{ass:identification},
	\[
	\widehat\theta\xrightarrow{p}\theta_0.
	\]
\end{lemma}

\begin{proof}[\textbf{Proof of Lemma~\ref{lem:feasible_theta_consistency}}]
	By Lemma~\ref{lem:feasible_oracle_equivalence} and Lemma~\ref{lem:uniform-convergence},
	\begin{align*}
		\sup_{\theta\in\Theta_\theta}\left|\widehat M_n(\theta)-M(\theta)\right|
		&\leq
		\sup_{\theta\in\Theta_\theta}\left|\widehat M_n(\theta)-\widetilde M_n(\theta)\right|
		+
		\sup_{\theta\in\Theta_\theta}\left|\widetilde M_n(\theta)-M(\theta)\right|\xrightarrow{p}0.
	\end{align*}
	
	Fix $\varepsilon>0$ and define $\mathcal A_\varepsilon=\{\theta\in\Theta_\theta:\|\theta-\theta_0\|\geq\varepsilon\}$. By Assumption~\ref{ass:identification},
	\[
	\Delta_\varepsilon:=M(\theta_0)-\sup_{\theta\in\mathcal A_\varepsilon}M(\theta)>0.
	\]
	On the event
	\[
	\sup_{\theta\in\Theta_\theta}\left|\widehat M_n(\theta)-M(\theta)\right|<\frac{\Delta_\varepsilon}{3},
	\]
	we have $\widehat M_n(\theta_0)>M(\theta_0)-\frac{\Delta_\varepsilon}{3}$ and
	\[
	\sup_{\theta\in\mathcal A_\varepsilon}\widehat M_n(\theta)
	<
	\sup_{\theta\in\mathcal A_\varepsilon}M(\theta)+\frac{\Delta_\varepsilon}{3}
	<
	\widehat M_n(\theta_0).
	\]
	Since $\widehat\theta$ maximizes $\widehat M_n$ over $\Theta_\theta$, it follows that $\widehat\theta\notin\mathcal A_\varepsilon$. Therefore,
	\[
	P\left(\|\widehat\theta-\theta_0\|\geq\varepsilon\right)
	\leq
	P\left[
	\sup_{\theta\in\Theta_\theta}\left|\widehat M_n(\theta)-M(\theta)\right|
	\geq
	\frac{\Delta_\varepsilon}{3}
	\right]
	\to0.
	\]
	Thus $\widehat\theta\xrightarrow{p}\theta_0$.
\end{proof}

\vspace{1em}

We are now ready to prove the consistency of the feasible HFIR estimator.

\begin{proof}[\textbf{Proof of Theorem~\ref{thm:beta_consistency}}]
	By Lemma~\ref{lem:standardization_consistency}, $\widehat\Sigma_X^{-1/2}\xrightarrow{p}\Sigma_X^{-1/2}$, and by Lemma~\ref{lem:feasible_theta_consistency}, $\widehat\theta\xrightarrow{p}\theta_0$. Therefore,
	\[
	\widehat v=\widehat\Sigma_X^{-1/2}\widehat\theta
	\xrightarrow{p}
	\Sigma_X^{-1/2}\theta_0.
	\]
	
	Recall that $\theta_0=s_0\frac{\Sigma_X^{1/2}\beta_0}{\|\Sigma_X^{1/2}\beta_0\|}$. Let $c_0=\|\Sigma_X^{1/2}\beta_0\|>0$. Then $\Sigma_X^{-1/2}\theta_0=\frac{s_0}{c_0}\beta_0$, so $\|\Sigma_X^{-1/2}\theta_0\|=\frac1{c_0}$ and consequently
	\[
	\frac{\Sigma_X^{-1/2}\theta_0}{\|\Sigma_X^{-1/2}\theta_0\|}
	=
	s_0\beta_0.
	\]
	By the continuous mapping theorem,
	\[
	\frac{\widehat v}{\|\widehat v\|}
	\xrightarrow{p}
	s_0\beta_0.
	\]
	Since $\beta_{0,1}>0$, $e_1^\top(s_0\beta_0)=s_0\beta_{0,1}\neq0$. Therefore,
	\[
	\operatorname{sign}\left(e_1^\top\widehat v\right)
	\xrightarrow{p}
	s_0.
	\]
	It follows that
	\[
	\widehat\beta
	=
	\operatorname{sign}\left(e_1^\top\widehat v\right)
	\frac{\widehat v}{\|\widehat v\|}
	\xrightarrow{p}
	s_0(s_0\beta_0)
	=
	\beta_0.
	\]
\end{proof}

\section{Proof of Asymptotic Normality}
\label{app:asymptotic-details}

Before proving Theorem~\ref{thm:beta_asymptotic_normality}, we first establish several auxiliary results needed for the local expansion of the feasible HFIR estimator.

\begin{lemma}
	\label{lem:local_parameterization}
	Let $Q=(\theta_0,Q_2)$ be defined as in Assumption~\ref{ass:Local curvature}. There exists $\rho_0\in(0,1)$ such that $\theta(u)\in\operatorname{ri}(\Theta_\theta)$ for all $\|u\|<\rho_0$. Moreover, $\theta(0)=\theta_0$, and, as $u\to0$,
	\[
	\theta(u)-\theta_0=Q_2u-\frac12\theta_0\|u\|^2+o(\|u\|^2).
	\]
	In particular, $Q_2^\top\{\theta(u)-\theta_0\}=u$, and $\theta_0^\top\{\theta(u)-\theta_0\}=-\frac12\|u\|^2+o(\|u\|^2)$.
\end{lemma}

\begin{proof}[\textbf{Proof of Lemma~\ref{lem:local_parameterization}}]
	Since $Q_2^\top\theta_0=0$, $Q_2^\top Q_2=I_{p-1}$, and $\|\theta_0\|=1$, we have $\|\theta(u)\|^2=1-\|u\|^2+\|u\|^2=1$. Furthermore, the first coordinate of $\theta(u)$ is continuous in $u$ and satisfies $\theta_1(0)=\theta_{0,1}>0$. Hence there exists $\rho_0\in(0,1)$ such that $\theta_1(u)>0$ whenever $\|u\|<\rho_0$, and therefore $\theta(u)\in\operatorname{ri}(\Theta_\theta)$ for all $\|u\|<\rho_0$.
	
	Using $\sqrt{1-t}=1-\frac12t+o(t)$ as $t\to0$, with $t=\|u\|^2$, we obtain
	\[
	\theta(u)-\theta_0=Q_2u-\frac12\theta_0\|u\|^2+o(\|u\|^2).
	\]
	The remaining conclusions follow by premultiplying this expression by $Q_2^\top$ and $\theta_0^\top$, respectively.
\end{proof}

\vspace{1em}


\begin{lemma}
	\label{lem:differentiability}
	Under Assumption~\ref{ass:moment}, $M$ is twice continuously
	differentiable in a neighborhood of $\theta_0$. If, in addition, Assumption~\ref{ass:identification} holds, then,
	\[
	Q_2^\top\nabla M(\theta_0)=0.
	\]
\end{lemma}

\begin{proof}[\textbf{Proof of Lemma~\ref{lem:differentiability}}]
	Recall that $M(\theta)=A(\theta)+B(\theta)-2C(\theta)$, where $A(\theta)=E\!\left[k_\theta(Z_1,Z_2)L_{12}\right]$, $B(\theta)=E\!\left[k_\theta(Z_1,Z_2)\right]E(L_{12})$, and $C(\theta)=E\!\left[k_\theta(Z_1,Z_2)L_{13}\right]$.
	
	Let $\Delta Z=Z_1-Z_2$ and $r_\theta=\theta^\top\Delta Z$. For the Gaussian index kernel,
	\[
	k_\theta(Z_1,Z_2)=\exp\left(-\frac{r_\theta^2}{2}\right).
	\]
	Direct differentiation gives
	\[
	\nabla_\theta k_\theta(Z_1,Z_2)
	=
	-r_\theta k_\theta(Z_1,Z_2)\Delta Z,
	\qquad
	\nabla_\theta^2 k_\theta(Z_1,Z_2)
	=
	(r_\theta^2-1)k_\theta(Z_1,Z_2)\Delta Z\Delta Z^\top.
	\]
	Choose a bounded neighborhood $\mathcal N$ of $\theta_0$ such that $\sup_{\theta\in\mathcal N}\|\theta\|\leq C_\mathcal N<\infty.$ Then $|r_\theta| \leq C_\mathcal N\|\Delta Z\|.$ Therefore,
	\[
	\sup_\theta\left\|\nabla_\theta k_\theta(Z_1,Z_2)\right\|
	\leq
	C\|\Delta Z\|^2,
	\qquad
	\sup_{\theta\in\mathcal N}
	\left\|
	\nabla_\theta^2 k_\theta(Z_1,Z_2)
	\right\|
	\leq
	C\left\{
	\|\Delta Z\|^2+\|\Delta Z\|^4
	\right\}.
	\]
	Since $Z=\Sigma_X^{-1/2}(X-\mu_X)$ and $\Sigma_X$ is positive definite, Assumption~\ref{ass:moment} implies $E\|Z\|^4<\infty$. Therefore, the preceding bounds are integrable. Since the response kernel $l$ is bounded, the first- and second-order derivatives of the integrands defining $A(\theta)$, $B(\theta)$, and $C(\theta)$ are dominated by integrable envelope functions. Hence differentiation may be interchanged with expectation up to second order.
	
	The continuity of the kernel derivatives, together with another application of the dominated convergence theorem, implies that $\nabla M(\theta)$ and $\nabla^2M(\theta)$ are continuous in a neighborhood of $\theta_0$. Consequently, $M$ is twice continuously differentiable in a neighborhood of $\theta_0$.
	
	For any $a\in\mathbb R^{p-1}$, define $\theta_a(t)=\theta_0\sqrt{1-t^2\|a\|^2}+tQ_2a$. For $t$ sufficiently close to zero, $\theta_a(t)\in\Theta_\theta$. Since $\theta_0$ maximizes $M$ over $\Theta_\theta$, the function $g_a(t)=M\{\theta_a(t)\}$ satisfies $g_a'(0)=0$. Moreover, $\theta_a'(0)=Q_2a$. Therefore, by the chain rule,
	\[
	0=g_a'(0)=a^\top Q_2^\top\nabla M(\theta_0).
	\]
	Since $a$ is arbitrary, $Q_2^\top\nabla M(\theta_0)=0$.
\end{proof}

\vspace{1em}


\begin{lemma}
	\label{lem:score_projection}
	Let $L_{ij}=l(Y_i,Y_j)$ and define $\dot k_\theta(z,z')=\nabla_\theta k_\theta(z,z')$. Let $S_n(\theta)=\nabla_\theta\widetilde M_n(\theta)$ and $S(\theta)=\nabla_\theta M(\theta)$. Under Assumption~\ref{ass:moment},
	\[
	\sqrt n\{S_n(\theta_0)-S(\theta_0)\}
	=
	\frac1{\sqrt n}\sum_{i=1}^n\psi(O_i)+o_p(1),
	\]
	where $O_i=(Z_i,Y_i)$ and $\psi(o)=\psi_A(o)+\psi_B(o)-2\psi_C(o)$. For $o=(z,y)$,
	\[
	\psi_A(o)=2\left[E\{\dot k_{\theta_0}(z,Z_2)l(y,Y_2)\}-G_A\right],
	\]
	where $G_A=E\{\dot k_{\theta_0}(Z_1,Z_2)L_{12}\}$. Moreover,
	\[
	\psi_B(o)=2L_0\left[E\{\dot k_{\theta_0}(z,Z_2)\}-D_0\right]+2D_0\left[E\{l(y,Y_2)\}-L_0\right],
	\]
	where $D_0=E\{\dot k_{\theta_0}(Z_1,Z_2)\}$ and $L_0=E(L_{12})$. Finally,
	\[
	\psi_C(o)=c_1(o)+c_2(o)+c_3(o)-3G_C,
	\]
	where $G_C=E\{\dot k_{\theta_0}(Z_1,Z_2)L_{13}\}$, $c_1(o)=E\{\dot k_{\theta_0}(z,Z_2)l(y,Y_3)\}$, $c_2(o)=E\{\dot k_{\theta_0}(Z_1,z)l(Y_1,Y_3)\}$, and $c_3(o)=E\{\dot k_{\theta_0}(Z_1,Z_2)l(Y_1,y)\}$. Furthermore, $E\{\psi(O)\}=0$ and $E\|\psi(O)\|^2<\infty$.
\end{lemma}

\begin{proof}[\textbf{Proof of Lemma~\ref{lem:score_projection}}]
	For notational simplicity, write $\dot k_{ij}=\dot k_{\theta_0}(Z_i,Z_j)$. Since $S_n(\theta_0)=\nabla\widetilde A_n(\theta_0)+\nabla\widetilde B_n(\theta_0)-2\nabla\widetilde C_n(\theta_0)$, it suffices to derive the first-order projection of each term.
	
	\medskip
	\noindent
	\textit{Step 1: Projection of the \(A\)-term.}
	
	Let $h_A(o_1,o_2)=\dot k_{\theta_0}(z_1,z_2)l(y_1,y_2)$ and $G_A=E\{h_A(O_1,O_2)\}$. Then
	\[
	\nabla\widetilde A_n(\theta_0)=\frac{1}{n^2}\sum_{i,j=1}^n h_A(O_i,O_j).
	\]
	The diagonal part contains only \(n\) terms and therefore contributes \(O_p(n^{-1})\). Hence
	\[
	\nabla\widetilde A_n(\theta_0)=\frac{1}{n(n-1)}\sum_{i\ne j}h_A(O_i,O_j)+O_p(n^{-1}).
	\]
	Define $h_{A,1}(o)=E\{h_A(o,O_2)\}-G_A$ and $h_{A,2}(o_1,o_2)=h_A(o_1,o_2)-G_A-h_{A,1}(o_1)-h_{A,1}(o_2)$. Then
	\[
	h_A(o_1,o_2)-G_A=h_{A,1}(o_1)+h_{A,1}(o_2)+h_{A,2}(o_1,o_2).
	\]
	Moreover, \(E\{h_{A,1}(O)\}=0\), and \(h_{A,2}\) is degenerate in the sense that $E\{h_{A,2}(O_1,O_2)\mid O_1\}=E\{h_{A,2}(O_1,O_2)\mid O_2\}=0$. Substituting this decomposition gives
	\[
	\frac{1}{n(n-1)}\sum_{i\ne j}\{h_A(O_i,O_j)-G_A\}
	=
	\frac{2}{n}\sum_{i=1}^n h_{A,1}(O_i)
	+
	R_{A,n},
	\]
	where
	\[
	R_{A,n}=\frac{1}{n(n-1)}\sum_{i\ne j}h_{A,2}(O_i,O_j).
	\]
	Moreover,
	\[
	\operatorname{Var}(R_{A,n})
	=
	\frac{1}{n^2(n-1)^2}
	\sum_{i\ne j}\sum_{k\ne l}
	\operatorname{Cov}\left\{h_{A,2}(O_i,O_j),h_{A,2}(O_k,O_l)\right\}.
	\]
	If $\{i,j\}\cap\{k,l\}=\varnothing$, the covariance is zero by independence. If the two index pairs share exactly one index, the covariance is also zero by degeneracy. Hence nonzero covariance terms can arise only when $(k,l)=(i,j)$ or $(k,l)=(j,i)$. There are only $O(n^2)$ such terms. Since $E\|h_{A,2}(O_1,O_2)\|^2<\infty$, each nonzero term is bounded, and thus $\operatorname{Var}(R_{A,n})=O(n^{-2})$. Therefore $R_{A,n}=O_p(n^{-1})=o_p(n^{-1/2})$, and
	\[
	\nabla\widetilde A_n(\theta_0)-\nabla A(\theta_0)
	=
	\frac{1}{n}\sum_{i=1}^n\psi_A(O_i)+o_p(n^{-1/2}),
	\]
	where $\psi_A(o)=2\left[E\{\dot k_{\theta_0}(z,Z_2)l(y,Y_2)\}-G_A\right]$.
	
	\medskip
	\noindent
	\textit{Step 2: Projection of the \(B\)-term.}
	
	Write $\nabla\widetilde B_n(\theta_0)=\widetilde D_n\widetilde L_n$, where $\widetilde D_n=\frac{1}{n^2}\sum_{i,j=1}^n\dot k_{ij}$ and $\widetilde L_n=\frac{1}{n^2}\sum_{i,j=1}^nL_{ij}$. Their population counterparts are \(D_0=E(\dot k_{12})\) and \(L_0=E(L_{12})\).
	
	First consider \(\widetilde D_n\). Define $h_D(o_1,o_2)=\dot k_{\theta_0}(z_1,z_2)$, $h_{D,1}(o)=E\{h_D(o,O_2)\}-D_0$, and $h_{D,2}(o_1,o_2)=h_D(o_1,o_2)-D_0-h_{D,1}(o_1)-h_{D,1}(o_2)$. As in Step 1,
	\[
	\widetilde D_n-D_0
	=
	\frac{2}{n}\sum_{i=1}^n\left[E\{\dot k_{\theta_0}(Z_i,Z_2)\mid O_i\}-D_0\right]
	+
	o_p(n^{-1/2}).
	\]
	Similarly, defining $h_L(o_1,o_2)=l(y_1,y_2)$ and $h_{L,1}(o)=E\{h_L(o,O_2)\}-L_0$, the corresponding Hoeffding decomposition yields
	\[
	\widetilde L_n-L_0
	=
	\frac{2}{n}\sum_{i=1}^n\left[E\{l(Y_i,Y_2)\mid O_i\}-L_0\right]
	+
	o_p(n^{-1/2}).
	\]
	In particular, $\widetilde D_n-D_0=O_p(n^{-1/2})$ and $\widetilde L_n-L_0=O_p(n^{-1/2})$. Using
	\[
	\widetilde D_n\widetilde L_n-D_0L_0
	=
	L_0(\widetilde D_n-D_0)+D_0(\widetilde L_n-L_0)+(\widetilde D_n-D_0)(\widetilde L_n-L_0),
	\]
	the last term is \(O_p(n^{-1})=o_p(n^{-1/2})\). Therefore
	\[
	\nabla\widetilde B_n(\theta_0)-\nabla B(\theta_0)
	=
	\frac{1}{n}\sum_{i=1}^n\psi_B(O_i)+o_p(n^{-1/2}),
	\]
	where
	\[
	\psi_B(o)
	=
	2L_0\left[E\{\dot k_{\theta_0}(z,Z_2)\}-D_0\right]
	+
	2D_0\left[E\{l(y,Y_2)\}-L_0\right].
	\]
	
	\medskip
	\noindent
	\textit{Step 3: Projection of the \(C\)-term.}
	
	Define the generally non-symmetric third-order kernel $h_C(o_1,o_2,o_3)=\dot k_{\theta_0}(z_1,z_2)l(y_1,y_3)$, so that
	\[
	\nabla\widetilde C_n(\theta_0)
	=
	\frac{1}{n^3}\sum_{i,j,r=1}^n h_C(O_i,O_j,O_r),
	\qquad
	G_C=E\{h_C(O_1,O_2,O_3)\}.
	\]
	The terms with at least two equal indices number only \(O(n^2)\). Under the stated moment condition, their normalized contribution is \(O_p(n^{-1})\). It is therefore sufficient to consider
	\[
	\frac{1}{n(n-1)(n-2)}
	\sum_{\substack{i,j,r\\\text{all distinct}}}
	h_C(O_i,O_j,O_r).
	\]
	Because \(h_C\) is not necessarily symmetric, its first-order projection depends on the position occupied by the fixed observation. Define
	\[
	h_{C,1}^{(1)}(o)=E\{h_C(o,O_2,O_3)\}-G_C,\qquad
	h_{C,1}^{(2)}(o)=E\{h_C(O_1,o,O_3)\}-G_C,
	\]
	and
	\[
	h_{C,1}^{(3)}(o)=E\{h_C(O_1,O_2,o)\}-G_C.
	\]
	Explicitly, $h_{C,1}^{(1)}(o)=c_1(o)-G_C$, $h_{C,1}^{(2)}(o)=c_2(o)-G_C$, and $h_{C,1}^{(3)}(o)=c_3(o)-G_C$. Now define
	\[
	h_{C,R}(o_1,o_2,o_3)
	=
	h_C(o_1,o_2,o_3)-G_C-h_{C,1}^{(1)}(o_1)-h_{C,1}^{(2)}(o_2)-h_{C,1}^{(3)}(o_3).
	\]
	Thus
	\[
	h_C(o_1,o_2,o_3)-G_C
	=
	h_{C,1}^{(1)}(o_1)+h_{C,1}^{(2)}(o_2)+h_{C,1}^{(3)}(o_3)+h_{C,R}(o_1,o_2,o_3).
	\]
	Substituting this identity into the sum over distinct indices yields
	\[
	\frac{1}{n(n-1)(n-2)}
	\sum_{\substack{i,j,r\\\text{all distinct}}}
	\{h_C(O_i,O_j,O_r)-G_C\}
	=
	T_{C,1,n}^{(1)}+T_{C,1,n}^{(2)}+T_{C,1,n}^{(3)}+R_{C,n},
	\]
	where, for example,
	\[
	T_{C,1,n}^{(1)}
	=
	\frac{1}{n(n-1)(n-2)}
	\sum_{\substack{i,j,r\\\text{all distinct}}}
	h_{C,1}^{(1)}(O_i).
	\]
	For each fixed \(i\), there are \((n-1)(n-2)\) ordered pairs \((j,r)\) such that \(i,j,r\) are all distinct. Therefore
	\[
	T_{C,1,n}^{(1)}=\frac{1}{n}\sum_{i=1}^n h_{C,1}^{(1)}(O_i).
	\]
	By the same counting argument,
	\[
	T_{C,1,n}^{(2)}=\frac{1}{n}\sum_{i=1}^n h_{C,1}^{(2)}(O_i),
	\qquad
	T_{C,1,n}^{(3)}=\frac{1}{n}\sum_{i=1}^n h_{C,1}^{(3)}(O_i).
	\]
	Hence the complete first-order contribution is
	\[
	\frac{1}{n}\sum_{i=1}^n\left[c_1(O_i)+c_2(O_i)+c_3(O_i)-3G_C\right].
	\]
	The remainder \(R_{C,n}\) contains the second- and third-order degenerate components of the Hoeffding decomposition. To make this explicit, the kernel \(h_{C,R}\) may be decomposed further into three second-order projections and one third-order degenerate kernel. Each second-order degenerate component has stochastic order \(O_p(n^{-1})\), while the third-order degenerate component is \(O_p(n^{-3/2})\). Therefore $R_{C,n}=o_p(n^{-1/2})$. Combining this result with the \(O_p(n^{-1})\) contribution of repeated indices gives
	\[
	\nabla\widetilde C_n(\theta_0)-\nabla C(\theta_0)
	=
	\frac{1}{n}\sum_{i=1}^n\psi_C(O_i)+o_p(n^{-1/2}),
	\]
	where $\psi_C(o)=c_1(o)+c_2(o)+c_3(o)-3G_C$.
	
	\medskip
	\noindent
	\textit{Step 4: Combination of the three projections.}
	
	Combining the preceding expansions,
	\[
	S_n(\theta_0)-S(\theta_0)
	=
	\frac{1}{n}\sum_{i=1}^n\psi_A(O_i)
	+
	\frac{1}{n}\sum_{i=1}^n\psi_B(O_i)
	-
	\frac{2}{n}\sum_{i=1}^n\psi_C(O_i)
	+
	o_p(n^{-1/2}).
	\]
	Thus, with $\psi(o)=\psi_A(o)+\psi_B(o)-2\psi_C(o)$,
	\[
	\sqrt n\{S_n(\theta_0)-S(\theta_0)\}
	=
	\frac{1}{\sqrt n}\sum_{i=1}^n\psi(O_i)+o_p(1).
	\]
	By iterated expectation, $E\{h_{A,1}(O)\}=E\{h_{D,1}(O)\}=E\{h_{L,1}(O)\}=0$, and $E\{h_{C,1}^{(s)}(O)\}=0$ for \(s=1,2,3\). It follows that $E\{\psi(O)\}=0$. Finally, the boundedness of \(l\), together with Assumption~\ref{ass:moment}, implies $E\|\psi(O)\|^2<\infty$. This completes the proof.
\end{proof}

\vspace{1em}


\begin{lemma}
	\label{lem:hessian_consistency}
	Let $m_n(u)=\widetilde M_n\{\theta(u)\}$ and $m(u)=M\{\theta(u)\}$. Under Assumption~\ref{ass:moment}, there exists $\rho>0$ such that, with $\mathcal U=\{u\in\mathbb R^{p-1}:\|u\|\leq\rho\}$,
	\[
	\sup_{u\in\mathcal U}\left\|\nabla_u^2m_n(u)-\nabla_u^2m(u)\right\|\xrightarrow{p}0.
	\]
	If, in addition, Assumption~\ref{ass:Local curvature} holds, then, for every random sequence $\widetilde u_n\xrightarrow{p}0$, $\nabla_u^2m_n(\widetilde u_n)\xrightarrow{p}-J$.
\end{lemma}

\begin{proof}[\textbf{Proof of Lemma~\ref{lem:hessian_consistency}}]
	
	Choose a sufficiently small neighborhood $\mathcal U$ of $0$ whose
	closure is contained in
	$\{u:\|u\|<1\}$.
	Let $D\theta(u)$ denote the Jacobian matrix of $\theta(u)$ and let
	$D^2\theta_j(u)$ denote the Hessian matrix of its $j$th component.
	Since
	\[
	\theta(u)
	=
	\theta_0\sqrt{1-\|u\|^2}+Q_2u,
	\]
	we have
	\[
	D\theta(u)
	=
	Q_2
	-
	\frac{\theta_0u^\top}
	{\sqrt{1-\|u\|^2}}.
	\]
	Moreover,
	\[
	D^2\theta_j(u)
	=
	-(\theta_0)_j
	\left\{
	\frac{I_{p-1}}{\sqrt{1-\|u\|^2}}
	+
	\frac{uu^\top}
	{(1-\|u\|^2)^{3/2}}
	\right\}.
	\]
	Therefore, $D\theta(u)$ and $D^2\theta_j(u)$ are continuous and
	uniformly bounded over $\mathcal U$.
	
	Let
	\[
	S_n(\theta)
	=
	\nabla_\theta\widetilde M_n(\theta),
	\qquad
	H_n(\theta)
	=
	\nabla_\theta^2\widetilde M_n(\theta),
	\]
	and define their population counterparts by
	\[
	S(\theta)
	=
	\nabla_\theta M(\theta),
	\qquad
	H(\theta)
	=
	\nabla_\theta^2M(\theta).
	\]
	By the chain rule,
	\[
	\begin{aligned}
		\nabla_u^2m_n(u)
		={}&
		D\theta(u)^\top
		H_n\{\theta(u)\}
		D\theta(u)\\
		&+
		\sum_{j=1}^p
		[S_n\{\theta(u)\}]_j
		D^2\theta_j(u).
	\end{aligned}
	\]
	Similarly,
	\[
	\begin{aligned}
		\nabla_u^2m(u)
		={}&
		D\theta(u)^\top
		H\{\theta(u)\}
		D\theta(u)\\
		&+
		\sum_{j=1}^p
		[S\{\theta(u)\}]_j
		D^2\theta_j(u).
	\end{aligned}
	\]
	
	For the Gaussian index kernel,
	\[
	\sup_{\theta\in\Theta_\theta}
	\|\nabla_\theta k_\theta(Z_1,Z_2)\|
	\leq
	C\|Z_1-Z_2\|
	\]
	and
	\[
	\sup_{\theta\in\Theta_\theta}
	\|\nabla_\theta^2k_\theta(Z_1,Z_2)\|
	\leq
	C\|Z_1-Z_2\|^2
	\]
	for some constant $C>0$.
	
	Since $E\|Z\|^4<\infty$ and the response kernel is bounded, the
	derivative kernels appearing in $S_n(\theta)$ and $H_n(\theta)$
	admit integrable envelopes. Hence the uniform law of large numbers
	for parameter-indexed V-statistics, together with the corresponding
	result for products of V-statistics, gives
	\[
	\sup_{u\in\mathcal U}
	\left\|
	S_n\{\theta(u)\}
	-
	S\{\theta(u)\}
	\right\|
	\xrightarrow{p}0
	\]
	and
	\[
	\sup_{u\in\mathcal U}
	\left\|
	H_n\{\theta(u)\}
	-
	H\{\theta(u)\}
	\right\|
	\xrightarrow{p}0.
	\]
	
	Combining these results with the uniform boundedness of
	$D\theta(u)$ and $D^2\theta_j(u)$ yields
	\[
	\sup_{u\in\mathcal U}
	\left\|
	\nabla_u^2m_n(u)
	-
	\nabla_u^2m(u)
	\right\|
	\xrightarrow{p}0.
	\]
	
	Now let $\widetilde u_n\xrightarrow{p}0$. With probability tending
	to one, $\widetilde u_n\in\mathcal U$, and hence
	\[
	\begin{aligned}
		&
		\left\|
		\nabla_u^2m_n(\widetilde u_n)
		-
		\nabla_u^2m(0)
		\right\|\\
		\leq{}&
		\sup_{u\in\mathcal U}
		\left\|
		\nabla_u^2m_n(u)
		-
		\nabla_u^2m(u)
		\right\|\\
		&+
		\left\|
		\nabla_u^2m(\widetilde u_n)
		-
		\nabla_u^2m(0)
		\right\|.
	\end{aligned}
	\]
	The first term is $o_p(1)$ by the uniform convergence above.
	The second term is $o_p(1)$ because
	Lemma~\ref{lem:differentiability} and the smoothness of
	$\theta(u)$ imply that $\nabla_u^2m(u)$ is continuous at $u=0$.
	Therefore,
	\[
	\nabla_u^2m_n(\widetilde u_n)
	\xrightarrow{p}
	\nabla_u^2m(0)
	=
	-J.
	\]
\end{proof}

\vspace{1em}


\begin{lemma}
	\label{lem:inverse_sqrt_expansion}
	Let $A_0=\Sigma_X^{-1/2}$, $\widehat A=\widehat\Sigma_X^{-1/2}$, and define $V(X)=(X-\mu_X)(X-\mu_X)^\top-\Sigma_X$. Under Assumption~\ref{ass:moment},
	\[
	\sqrt n(\widehat\Sigma_X-\Sigma_X)
	=
	\frac1{\sqrt n}\sum_{i=1}^nV(X_i)+o_p(1).
	\]
	Moreover, let $\mathcal L_{\Sigma_X}:\mathbb S^p\longrightarrow\mathbb S^p$ denote the linear operator such that, for each $H\in\mathbb S^p$, $K=\mathcal L_{\Sigma_X}(H)$ is the unique symmetric solution of the Sylvester equation
	\[
	\Sigma_X^{1/2}K+K\Sigma_X^{1/2}
	=
	-\Sigma_X^{-1/2}H\Sigma_X^{-1/2}.
	\]
	Then
	\[
	\sqrt n(\widehat A-A_0)
	=
	\frac1{\sqrt n}\sum_{i=1}^n\zeta_A(X_i)+o_p(1),
	\]
	where $\zeta_A(X)=\mathcal L_{\Sigma_X}\{V(X)\}$. In particular, $E\{\zeta_A(X)\}=0$ and $E\|\zeta_A(X)\|^2<\infty$.
\end{lemma}

\begin{proof}[\textbf{Proof of Lemma~\ref{lem:inverse_sqrt_expansion}}]
	Write $\bar X-\mu_X=\frac1n\sum_{i=1}^n(X_i-\mu_X)$. By the definition of the sample covariance matrix,
	\[
	\widehat\Sigma_X
	=
	\frac1n\sum_{i=1}^n(X_i-\mu_X)(X_i-\mu_X)^\top
	-
	(\bar X-\mu_X)(\bar X-\mu_X)^\top.
	\]
	Therefore,
	\[
	\widehat\Sigma_X-\Sigma_X
	=
	\frac1n\sum_{i=1}^n\left[(X_i-\mu_X)(X_i-\mu_X)^\top-\Sigma_X\right]
	-
	(\bar X-\mu_X)(\bar X-\mu_X)^\top.
	\]
	Under Assumption~\ref{ass:moment}, $\bar X-\mu_X=O_p(n^{-1/2})$, and hence $\sqrt n(\bar X-\mu_X)(\bar X-\mu_X)^\top=o_p(1)$. It follows that
	\[
	\sqrt n(\widehat\Sigma_X-\Sigma_X)
	=
	\frac1{\sqrt n}\sum_{i=1}^nV(X_i)+o_p(1).
	\]
	
	We next consider the matrix map $g(\Sigma)=\Sigma^{-1/2}$, $\Sigma\succ0$. Since the inverse square-root map is continuously Fr\'echet differentiable on the cone of positive definite matrices,
	\[
	g(\Sigma_X+H)=g(\Sigma_X)+Dg_{\Sigma_X}[H]+o(\|H\|).
	\]
	We now identify its derivative. Let $A_0=\Sigma_X^{-1/2}$ and $K=Dg_{\Sigma_X}[H]$. The identity $g(\Sigma)\Sigma g(\Sigma)=I_p$ holds for every positive definite $\Sigma$. Differentiating this identity at $\Sigma_X$ in the direction $H$ gives
	\[
	K\Sigma_XA_0+A_0HA_0+A_0\Sigma_XK=0.
	\]
	Since $\Sigma_XA_0=A_0\Sigma_X=\Sigma_X^{1/2}$, we obtain
	\[
	\Sigma_X^{1/2}K+K\Sigma_X^{1/2}=-A_0HA_0.
	\]
	Because $\Sigma_X^{1/2}\succ0$, the corresponding Sylvester equation has a unique solution. Hence $Dg_{\Sigma_X}[H]=\mathcal L_{\Sigma_X}(H)$.
	
	By Lemma~\ref{lem:standardization_consistency}, $\widehat\Sigma_X\xrightarrow{p}\Sigma_X$. The Fr\'echet expansion of $g$ therefore yields
	\[
	\sqrt n(\widehat A-A_0)
	=
	\mathcal L_{\Sigma_X}\left\{\sqrt n(\widehat\Sigma_X-\Sigma_X)\right\}+o_p(1).
	\]
	Using the first part of the proof and the linearity of $\mathcal L_{\Sigma_X}$,
	\[
	\sqrt n(\widehat A-A_0)
	=
	\frac1{\sqrt n}\sum_{i=1}^n\mathcal L_{\Sigma_X}\{V(X_i)\}+o_p(1)
	=
	\frac1{\sqrt n}\sum_{i=1}^n\zeta_A(X_i)+o_p(1).
	\]
	
	Since $E\{V(X)\}=0$ and $\mathcal L_{\Sigma_X}$ is linear, $E\{\zeta_A(X)\}=0$. Furthermore, $\mathcal L_{\Sigma_X}$ is a bounded linear operator in finite dimensions, so for some $C<\infty$, $\|\zeta_A(X)\|\leq C\|V(X)\|$. Under Assumption~\ref{ass:moment}, $E\|X\|^4<\infty$, which implies $E\|V(X)\|^2<\infty$. Consequently, $E\|\zeta_A(X)\|^2<\infty$.
\end{proof}

\vspace{1em}


\begin{lemma}
	\label{lem:feasible_score_expansion}
	For a symmetric positive definite matrix $A$, define
	\[
	k_{\theta,A}(x,x')
	=
	\exp\left\{-\frac12[\theta^\top A(x-x')]^2\right\},
	\qquad
	\dot k_{\theta,A}(x,x')
	=
	\nabla_\theta k_{\theta,A}(x,x').
	\]
	Let $\mathcal S_n(\theta,A)$ denote the empirical HSIC score obtained by replacing $k_\theta(Z_i,Z_j)$ in $\widetilde M_n(\theta)$ with $k_{\theta,A}(X_i,X_j)$. Thus,
	\[
	S_n(\theta)=\mathcal S_n(\theta,A_0),
	\qquad
	\widehat S_n(\theta)=\mathcal S_n(\theta,\widehat A),
	\qquad
	A_0=\Sigma_X^{-1/2},
	\quad
	\widehat A=\widehat\Sigma_X^{-1/2}.
	\]
	
	For a symmetric matrix $B$, define $\dot k_{\theta,A}^{\,A}[B](x,x')=D_A\dot k_{\theta,A}(x,x')[B]$. Writing $d=x-x'$ and $r_{\theta,A}=\theta^\top Ad$. Since $D_A r_{\theta,A}[B]=\theta^\top Bd$ and $D_A k_{\theta,A}[B]=-r_{\theta,A}k_{\theta,A}(x,x')(\theta^\top Bd)$, we obtain
	\begin{align*}
		D_A\dot k_{\theta,A}[B]
		&=
		-\left[
		(\theta^\top Bd)k_{\theta,A}Ad
		+
		r_{\theta,A}D_Ak_{\theta,A}[B]Ad
		+
		r_{\theta,A}k_{\theta,A}Bd
		\right]\\
		&=
		-k_{\theta,A}
		\left[
		r_{\theta,A}Bd
		+
		\left(1-r_{\theta,A}^2\right)
		(\theta^\top Bd)Ad
		\right].
	\end{align*}
	Let $\dot k_0^{\,A}[B](X_1,X_2)=\dot k_{\theta_0,A_0}^{\,A}[B](X_1,X_2)$, and define the linear operator
	\[
	\Gamma_A(B)
	=
	E\{\dot k_0^{\,A}[B](X_1,X_2)L_{12}\}
	+
	L_0E\{\dot k_0^{\,A}[B](X_1,X_2)\}
	-
	2E\{\dot k_0^{\,A}[B](X_1,X_2)L_{13}\},
	\]
	where $L_0=E(L_{12})$. Let $\zeta_A(X)$ be defined in Lemma~\ref{lem:inverse_sqrt_expansion}, and set $\chi_A(X)=\Gamma_A\{\zeta_A(X)\}$. Then, under Assumption~\ref{ass:moment},
	\[
	\sqrt n\{\widehat S_n(\theta_0)-S_n(\theta_0)\}
	=
	\frac1{\sqrt n}\sum_{i=1}^n\chi_A(X_i)+o_p(1).
	\]
	Consequently, defining $\phi(O)=\psi(O)+\chi_A(X)$, we have
	\[
	\sqrt n\{\widehat S_n(\theta_0)-S(\theta_0)\}
	=
	\frac1{\sqrt n}\sum_{i=1}^n\phi(O_i)+o_p(1),
	\]
	Moreover,
	\[
	E\{\phi(O)\}=0,
	\qquad
	E\|\phi(O)\|^2<\infty.
	\]
	If, in addition, Assumption~\ref{ass:identification} holds, then
	\[
	\sqrt n\,Q_2^\top\widehat S_n(\theta_0)
	=
	\frac1{\sqrt n}\sum_{i=1}^n
	Q_2^\top\phi(O_i)
	+
	o_p(1).
	\]
\end{lemma}

\begin{proof}[\textbf{Proof of Lemma~\ref{lem:feasible_score_expansion}}]
	First note that $\widehat Z_i-\widehat Z_j=\widehat A(X_i-X_j)$. Therefore, the sample mean $\bar X$ does not enter the pairwise index differences, and
	\[
	\widehat S_n(\theta)=\mathcal S_n(\theta,\widehat A),
	\qquad
	S_n(\theta)=\mathcal S_n(\theta,A_0).
	\]
	
	For $d=x-x'$ and $r_{\theta,A}=\theta^\top Ad$, we have
	\[
	\dot k_{\theta,A}(x,x')
	=
	-r_{\theta,A}k_{\theta,A}(x,x')Ad.
	\]
	Let $B$ be symmetric. Since $D_A r_{\theta,A}[B]=\theta^\top Bd$ and
	\[
	D_A k_{\theta,A}[B]
	=
	-r_{\theta,A}k_{\theta,A}(x,x')(\theta^\top Bd),
	\]
	differentiating $\dot k_{\theta,A}$ with respect to $A$ gives
	\[
	\begin{aligned}
		D_A\dot k_{\theta,A}[B]
		&=
		-\left[
		(\theta^\top Bd)k_{\theta,A}Ad
		+
		r_{\theta,A}D_Ak_{\theta,A}[B]Ad
		+
		r_{\theta,A}k_{\theta,A}Bd
		\right]\\
		&=
		-k_{\theta,A}
		\left[
		r_{\theta,A}Bd
		+
		(1-r_{\theta,A}^2)(\theta^\top Bd)Ad
		\right].
	\end{aligned}
	\]
	This establishes the displayed expression for $\dot k_{\theta,A}^{\,A}[B]$.
	
	For later use, define $\mathcal G_n(A)[B]=D_A\mathcal S_n(\theta_0,A)[B]$. Since the empirical HSIC score has the decomposition corresponding to the three terms of the HSIC criterion,
	\[
	\begin{aligned}
		\mathcal G_n(A)[B]
		={}&
		\frac1{n^2}\sum_{i,j=1}^n
		\dot k_{\theta_0,A}^{\,A}[B](X_i,X_j)L_{ij}
		\\
		&+
		\left\{
		\frac1{n^2}\sum_{i,j=1}^n
		\dot k_{\theta_0,A}^{\,A}[B](X_i,X_j)
		\right\}
		\left\{
		\frac1{n^2}\sum_{r,s=1}^nL_{rs}
		\right\}
		\\
		&-
		\frac2{n^3}\sum_{i,j,r=1}^n
		\dot k_{\theta_0,A}^{\,A}[B](X_i,X_j)L_{ir}.
	\end{aligned}
	\]
	Its population counterpart is denoted by $\mathcal G(A)[B]$. At $A=A_0$, $\mathcal G(A_0)[B]=\Gamma_A(B)$.
	
	Let $\mathcal N_A$ be a sufficiently small fixed neighborhood of $A_0$ contained in the positive definite cone. Since $A$ is bounded on $\mathcal N_A$, the Gaussian damping terms imply that, for some $C<\infty$,
	\[
	\sup_{A\in\mathcal N_A}
	\sup_{\|B\|\leq1}
	\left\|
	\dot k_{\theta_0,A}^{\,A}[B](X_1,X_2)
	\right\|
	\leq
	C
	\left\{
	\|X_1-X_2\|
	+
	\|X_1-X_2\|^2
	\right\}.
	\]
	Similarly, differentiating once more with respect to $A$ gives an integrable envelope of the form
	\[
	\sup_{A\in\mathcal N_A}
	\sup_{\|B_1\|\leq1,\|B_2\|\leq1}
	\left\|
	D_A^2\dot k_{\theta_0,A}[B_1,B_2]
	\right\|
	\leq
	C\{\|X_1-X_2\|^2+\|X_1-X_2\|^3\}.
	\]
	Under Assumption~\ref{ass:moment}, $E\|X\|^4<\infty$, so the preceding envelopes are integrable. Since the response kernel is bounded, the uniform law of large numbers for fixed-order parameter-indexed V-statistics therefore yields
	\[
	\sup_{A\in\mathcal N_A}
	\|\mathcal G_n(A)-\mathcal G(A)\|_{\mathrm{op}}
	\xrightarrow{p}0.
	\]
	The same envelope argument implies that $\mathcal G(A)$ is continuous at $A_0$.
	
	By Lemma~\ref{lem:inverse_sqrt_expansion}, $\widehat A-A_0=O_p(n^{-1/2})$, and hence, with probability tending to one, the entire line segment
	\[
	A_t=A_0+t(\widehat A-A_0),
	\qquad
	0\leq t\leq1,
	\]
	is contained in $\mathcal N_A$.
	
	By the integral form of the mean-value expansion,
	\[
	\widehat S_n(\theta_0)-S_n(\theta_0)
	=
	\int_0^1\mathcal G_n(A_t)[\widehat A-A_0]\,dt.
	\]
	Therefore,
	\[
	\sqrt n\{\widehat S_n(\theta_0)-S_n(\theta_0)\}
	=
	\left\{\int_0^1\mathcal G_n(A_t)\,dt\right\}
	\left[\sqrt n(\widehat A-A_0)\right].
	\]
	Uniform convergence of $\mathcal G_n$ and continuity of $\mathcal G$ at $A_0$ imply
	\[
	\int_0^1\mathcal G_n(A_t)\,dt
	=
	\Gamma_A+o_p(1)
	\]
	in operator norm. Since $\sqrt n(\widehat A-A_0)=O_p(1)$, it follows that
	\[
	\sqrt n\{\widehat S_n(\theta_0)-S_n(\theta_0)\}
	=
	\Gamma_A\left[\sqrt n(\widehat A-A_0)\right]+o_p(1).
	\]
	
	By Lemma~\ref{lem:inverse_sqrt_expansion},
	\[
	\sqrt n(\widehat A-A_0)
	=
	\frac1{\sqrt n}\sum_{i=1}^n\zeta_A(X_i)+o_p(1).
	\]
	Because $\Gamma_A$ is linear and continuous,
	\[
	\sqrt n\{\widehat S_n(\theta_0)-S_n(\theta_0)\}
	=
	\frac1{\sqrt n}\sum_{i=1}^n\Gamma_A\{\zeta_A(X_i)\}+o_p(1)
	=
	\frac1{\sqrt n}\sum_{i=1}^n\chi_A(X_i)+o_p(1).
	\]
	
	By Lemma~\ref{lem:score_projection},
	\[
	\sqrt n\{S_n(\theta_0)-S(\theta_0)\}
	=
	\frac1{\sqrt n}\sum_{i=1}^n\psi(O_i)+o_p(1).
	\]
	Combining the preceding two expansions gives
	\[
	\sqrt n\{\widehat S_n(\theta_0)-S(\theta_0)\}
	=
	\frac1{\sqrt n}\sum_{i=1}^n\{\psi(O_i)+\chi_A(X_i)\}+o_p(1).
	\]
	Thus, with $\phi(O)=\psi(O)+\chi_A(X)$,
	\[
	\sqrt n\{\widehat S_n(\theta_0)-S(\theta_0)\}
	=
	\frac1{\sqrt n}\sum_{i=1}^n\phi(O_i)+o_p(1).
	\]
	
	By Lemma~\ref{lem:differentiability}, $Q_2^\top S(\theta_0)=0$. Hence
	\[
	\sqrt n\,Q_2^\top\widehat S_n(\theta_0)
	=
	\frac1{\sqrt n}\sum_{i=1}^nQ_2^\top\phi(O_i)+o_p(1).
	\]
	
	Finally, Lemma~\ref{lem:score_projection} gives $E\{\psi(O)\}=0$ and $E\|\psi(O)\|^2<\infty$, while Lemma~\ref{lem:inverse_sqrt_expansion} gives $E\{\zeta_A(X)\}=0$ and $E\|\zeta_A(X)\|^2<\infty$. Since $\Gamma_A$ is a bounded linear operator,
	\[
	E\{\chi_A(X)\}
	=
	\Gamma_A[E\{\zeta_A(X)\}]
	=
	0,
	\qquad
	E\|\chi_A(X)\|^2<\infty.
	\]
	Therefore, $E\{\phi(O)\}=0$ and $E\|\phi(O)\|^2<\infty$.
\end{proof}

\vspace{1em}


\begin{lemma}
	\label{lem:feasible_score_clt}
	Under Assumptions~\ref{ass:moment} and \ref{ass:identification}, let $\Omega_F=\operatorname{Var}\{Q_2^\top\phi(O)\}$, where $\phi(O)$ is defined in Lemma~\ref{lem:feasible_score_expansion}. Then
	\[
	\sqrt n\,Q_2^\top\widehat S_n(\theta_0)
	\overset{d}{\longrightarrow}
	N_{p-1}(0,\Omega_F).
	\]
\end{lemma}

\begin{proof}[\textbf{Proof of Lemma~\ref{lem:feasible_score_clt}}]
	By Lemma~\ref{lem:feasible_score_expansion},
	\[
	\sqrt n\,Q_2^\top\widehat S_n(\theta_0)
	=
	\frac1{\sqrt n}\sum_{i=1}^n Q_2^\top\phi(O_i)+o_p(1).
	\]
	Moreover, $E\{\phi(O)\}=0$ and $E\|\phi(O)\|^2<\infty$. Hence $E\{Q_2^\top\phi(O)\}=0$ and $E\|Q_2^\top\phi(O)\|^2<\infty$. Since $O_1,\ldots,O_n$ are i.i.d., the multivariate central limit theorem gives
	\[
	\frac1{\sqrt n}\sum_{i=1}^n Q_2^\top\phi(O_i)
	\overset{d}{\longrightarrow}
	N_{p-1}(0,\Omega_F).
	\]
	Therefore, by Slutsky's theorem,
	\[
	\sqrt n\,Q_2^\top\widehat S_n(\theta_0)
	\overset{d}{\longrightarrow}
	N_{p-1}(0,\Omega_F).
	\]
\end{proof}

\vspace{1em}


\begin{lemma}
	\label{lem:feasible_hessian_consistency}
	Let $\widehat m_n(u)=\widehat M_n\{\theta(u)\}$ and $m(u)=M\{\theta(u)\}$. Under Assumption~\ref{ass:moment}, there exists $\rho>0$ such that, with $\mathcal U=\{u\in\mathbb R^{p-1}:\|u\|\leq\rho\}$,
	\[
	\sup_{u\in\mathcal U}
	\left\|
	\nabla_u^2\widehat m_n(u)-\nabla_u^2m(u)
	\right\|
	\xrightarrow{p}0.
	\]
	If, in addition, Assumption~\ref{ass:Local curvature} holds, then, for every random sequence $\widehat u_n\xrightarrow{p}0$, $\nabla_u^2\widehat m_n(\widehat u_n)\xrightarrow{p}-J$.
\end{lemma}

\begin{proof}[\textbf{Proof of Lemma~\ref{lem:feasible_hessian_consistency}}]
	Let $A_0=\Sigma_X^{-1/2}$ and $\widehat A=\widehat\Sigma_X^{-1/2}$, and write $\widehat S_n(\theta)=\nabla_\theta\widehat M_n(\theta)$, $\widehat H_n(\theta)=\nabla_\theta^2\widehat M_n(\theta)$, $S_n(\theta)=\nabla_\theta\widetilde M_n(\theta)$, and $H_n(\theta)=\nabla_\theta^2\widetilde M_n(\theta)$.
	
	We first show that, on a sufficiently small neighborhood $\mathcal N_\theta$ of $\theta_0$,
	\[
	\sup_{\theta\in\mathcal N_\theta}
	\|\widehat S_n(\theta)-S_n(\theta)\|
	=o_p(1),
	\qquad
	\sup_{\theta\in\mathcal N_\theta}
	\|\widehat H_n(\theta)-H_n(\theta)\|
	=o_p(1).
	\]
	
	For $d=x-x'$ and $r_{\theta,A}=\theta^\top Ad$, the first and second derivatives of the Gaussian index kernel with respect to $\theta$ are
	\[
	\nabla_\theta k_{\theta,A}(x,x')
	=
	-r_{\theta,A}k_{\theta,A}(x,x')Ad,
	\qquad
	\nabla_\theta^2 k_{\theta,A}(x,x')
	=
	(r_{\theta,A}^2-1)k_{\theta,A}(x,x')(Ad)(Ad)^\top.
	\]
	
	Choose fixed neighborhoods $\mathcal N_\theta$ of $\theta_0$ and $\mathcal N_A$ of $A_0$ such that $\mathcal N_A$ is contained in the positive definite cone. The Gaussian damping terms imply that, for some finite constant $C$,
	\[
	\sup_{\substack{\theta\in\mathcal N_\theta\\A\in\mathcal N_A}}
	\|\nabla_\theta k_{\theta,A}(X_1,X_2)\|
	\leq C\|X_1-X_2\|,
	\qquad
	\sup_{\substack{\theta\in\mathcal N_\theta\\A\in\mathcal N_A}}
	\|\nabla_\theta^2 k_{\theta,A}(X_1,X_2)\|
	\leq C\|X_1-X_2\|^2.
	\]
	Moreover, differentiating these quantities with respect to $A$ gives envelopes satisfying
	\[
	\sup_{\substack{\theta\in\mathcal N_\theta\\A\in\mathcal N_A\\\|B\|\leq1}}
	\left\|
	D_A\nabla_\theta k_{\theta,A}[B]
	\right\|
	\leq
	C\{\|X_1-X_2\|+\|X_1-X_2\|^2\},
	\]
	and
	\[
	\sup_{\substack{\theta\in\mathcal N_\theta\\A\in\mathcal N_A\\\|B\|\leq1}}
	\left\|
	D_A\nabla_\theta^2 k_{\theta,A}[B]
	\right\|
	\leq
	C\{\|X_1-X_2\|^2+\|X_1-X_2\|^3\}.
	\]
	Under Assumption~\ref{ass:moment}, $E\|X\|^4<\infty$, so all the preceding envelopes are integrable.
	
	By Lemma~\ref{lem:standardization_consistency}, $\widehat A\xrightarrow{p}A_0$. Hence, with probability tending to one, $\widehat A\in\mathcal N_A$. Applying the mean-value theorem in the matrix argument $A$, together with the laws of large numbers for the corresponding fixed-order parameter-indexed V-statistics, gives
	\[
	\sup_{\theta\in\mathcal N_\theta}
	\|\widehat S_n(\theta)-S_n(\theta)\|
	\leq
	O_p(1)\|\widehat A-A_0\|
	=
	o_p(1),
	\]
	and
	\[
	\sup_{\theta\in\mathcal N_\theta}
	\|\widehat H_n(\theta)-H_n(\theta)\|
	\leq
	O_p(1)\|\widehat A-A_0\|
	=
	o_p(1).
	\]
	
	Now choose $\rho>0$ sufficiently small so that $\mathcal U=\{u:\|u\|\leq\rho\}$ is contained in the neighborhood used in Lemma~\ref{lem:hessian_consistency} and $\theta(u)\in\mathcal N_\theta$ for all $u\in\mathcal U$. For $u\in\mathcal U$, the chain rule gives
	\[
	\nabla_u^2\widehat m_n(u)
	=
	D\theta(u)^\top
	\widehat H_n\{\theta(u)\}
	D\theta(u)
	+
	\sum_{j=1}^p
	\widehat S_{n,j}\{\theta(u)\}
	D^2\theta_j(u),
	\]
	while
	\[
	\nabla_u^2m_n(u)
	=
	D\theta(u)^\top
	H_n\{\theta(u)\}
	D\theta(u)
	+
	\sum_{j=1}^p
	S_{n,j}\{\theta(u)\}
	D^2\theta_j(u),
	\]
	where $m_n(u)=\widetilde M_n\{\theta(u)\}$.
	
	Since $\mathcal U$ is compact and $\rho<1$, $\sup_{u\in\mathcal U}\|D\theta(u)\|<\infty$ and $\sup_{u\in\mathcal U}\|D^2\theta_j(u)\|<\infty$ for $j=1,\ldots,p$. Therefore,
	\[
	\sup_{u\in\mathcal U}
	\left\|
	\nabla_u^2\widehat m_n(u)-\nabla_u^2m_n(u)
	\right\|
	\leq
	C\sup_{\theta\in\mathcal N_\theta}
	\|\widehat H_n(\theta)-H_n(\theta)\|
	+
	C\sup_{\theta\in\mathcal N_\theta}
	\|\widehat S_n(\theta)-S_n(\theta)\|
	=
	o_p(1).
	\]
	
	By Lemma~\ref{lem:hessian_consistency},
	\[
	\sup_{u\in\mathcal U}
	\left\|
	\nabla_u^2m_n(u)-\nabla_u^2m(u)
	\right\|
	\xrightarrow{p}0.
	\]
	Hence, by the triangle inequality,
	\[
	\sup_{u\in\mathcal U}
	\left\|
	\nabla_u^2\widehat m_n(u)-\nabla_u^2m(u)
	\right\|
	\leq
	\sup_{u\in\mathcal U}
	\left\|
	\nabla_u^2\widehat m_n(u)-\nabla_u^2m_n(u)
	\right\|
	+
	\sup_{u\in\mathcal U}
	\left\|
	\nabla_u^2m_n(u)-\nabla_u^2m(u)
	\right\|
	=
	o_p(1),
	\]
	which proves the uniform convergence.
	
	Finally, let $\widehat u_n\xrightarrow{p}0$. With probability tending to one, $\widehat u_n\in\mathcal U$, and therefore
	\[
	\left\|
	\nabla_u^2\widehat m_n(\widehat u_n)-\nabla_u^2m(0)
	\right\|
	\leq
	\sup_{u\in\mathcal U}
	\left\|
	\nabla_u^2\widehat m_n(u)-\nabla_u^2m(u)
	\right\|
	+
	\left\|
	\nabla_u^2m(\widehat u_n)-\nabla_u^2m(0)
	\right\|.
	\]
	The first term is $o_p(1)$ by the preceding result, while the second is $o_p(1)$ by the continuity of $\nabla_u^2m(u)$ at $u=0$. Consequently,
	\[
	\nabla_u^2\widehat m_n(\widehat u_n)
	\xrightarrow{p}
	\nabla_u^2m(0)
	=
	-J.
	\]
\end{proof}

\vspace{1em}


\begin{lemma}
	\label{lem:feasible_theta_asymptotic_normality}
	Under Assumptions~\ref{ass:moment}, \ref{ass:identification}, and \ref{ass:Local curvature},
	\[
	\sqrt n\,Q_2^\top(\widehat\theta-\theta_0)
	\overset{d}{\longrightarrow}
	N_{p-1}\left(0,J^{-1}\Omega_FJ^{-1}\right),
	\]
	where $\Omega_F$ is defined in Lemma~\ref{lem:feasible_score_clt}.
\end{lemma}

\begin{proof}[\textbf{Proof of Lemma~\ref{lem:feasible_theta_asymptotic_normality}}]
	Let $\mathcal U_0=\{u\in\mathbb R^{p-1}:\|u\|<\rho_0\}$, where $\rho_0$ is given in Lemma~\ref{lem:local_parameterization}, and define $\widehat u_n=Q_2^\top\widehat\theta$. Since $Q_2^\top\theta_0=0$, $\widehat u_n=Q_2^\top(\widehat\theta-\theta_0)$. By Lemma~\ref{lem:feasible_theta_consistency}, $\widehat\theta\xrightarrow{p}\theta_0$, and hence $\widehat u_n\xrightarrow{p}0$ and $\theta_0^\top\widehat\theta\xrightarrow{p}1$. Therefore, with probability tending to one, $\widehat u_n\in\mathcal U_0$ and $\theta_0^\top\widehat\theta>0$.
	
	Since $Q=(\theta_0,Q_2)$ is orthogonal and $\|\widehat\theta\|=1$, $\widehat\theta=\theta_0\theta_0^\top\widehat\theta+Q_2\widehat u_n$ and $(\theta_0^\top\widehat\theta)^2+\|\widehat u_n\|^2=1$. Thus, on the preceding event, $\theta_0^\top\widehat\theta=\sqrt{1-\|\widehat u_n\|^2}$, and consequently
	\[
	\widehat\theta
	=
	\theta_0\sqrt{1-\|\widehat u_n\|^2}
	+
	Q_2\widehat u_n
	=
	\theta(\widehat u_n).
	\]
	
	Define $\widehat m_n(u)=\widehat M_n\{\theta(u)\}$. For every $u\in\mathcal U_0$, Lemma~\ref{lem:local_parameterization} gives $\theta(u)\in\operatorname{ri}(\Theta_\theta)$. Since $\widehat\theta$ maximizes $\widehat M_n$ over $\Theta_\theta$,
	\[
	\widehat m_n(\widehat u_n)
	=
	\widehat M_n(\widehat\theta)
	\geq
	\widehat M_n\{\theta(u)\}
	=
	\widehat m_n(u),
	\qquad
	u\in\mathcal U_0.
	\]
	Consequently, with probability tending to one, $\widehat u_n$ is an interior maximizer of $\widehat m_n$ over $\mathcal U_0$, and therefore $\nabla_u\widehat m_n(\widehat u_n)=0$.
	
	By the integral form of Taylor's theorem,
	\[
	0
	=
	\nabla_u\widehat m_n(0)
	+
	\overline H_n^{\,F}\widehat u_n,
	\qquad
	\overline H_n^{\,F}
	=
	\int_0^1\nabla_u^2\widehat m_n(t\widehat u_n)\,dt.
	\]
	Since $D\theta(0)=Q_2$, the chain rule gives $\nabla_u\widehat m_n(0)=Q_2^\top\widehat S_n(\theta_0)$.
	
	We next show that $\overline H_n^{\,F}\xrightarrow{p}-J$. Let $\mathcal U$ be the neighborhood in Lemma~\ref{lem:feasible_hessian_consistency}, chosen sufficiently small so that $\mathcal U\subset\mathcal U_0$. Since $\widehat u_n\xrightarrow{p}0$, with probability tending to one, $t\widehat u_n\in\mathcal U$ for every $t\in[0,1]$. On this event,
	\[
	\left\|
	\overline H_n^{\,F}
	-
	\nabla_u^2m(0)
	\right\|
	\leq
	\sup_{u\in\mathcal U}
	\left\|
	\nabla_u^2\widehat m_n(u)
	-
	\nabla_u^2m(u)
	\right\|
	+
	\sup_{0\leq t\leq1}
	\left\|
	\nabla_u^2m(t\widehat u_n)
	-
	\nabla_u^2m(0)
	\right\|.
	\]
	The first term is $o_p(1)$ by Lemma~\ref{lem:feasible_hessian_consistency}, and the second term is $o_p(1)$ because $\widehat u_n\xrightarrow{p}0$ and $\nabla_u^2m(u)$ is continuous at $u=0$. Therefore, $\overline H_n^{\,F}\xrightarrow{p}\nabla_u^2m(0)=-J$. Since $J\succ0$, $\overline H_n^{\,F}$ is nonsingular with probability tending to one and
	\[
	-\left(\overline H_n^{\,F}\right)^{-1}
	\xrightarrow{p}
	J^{-1}.
	\]
	
	It follows that, with probability tending to one,
	\[
	\sqrt n\,\widehat u_n
	=
	-\left(\overline H_n^{\,F}\right)^{-1}
	\sqrt n\,Q_2^\top\widehat S_n(\theta_0).
	\]
	By Lemma~\ref{lem:feasible_score_clt},
	\[
	\sqrt n\,Q_2^\top\widehat S_n(\theta_0)
	\overset{d}{\longrightarrow}
	N_{p-1}(0,\Omega_F).
	\]
	Therefore, by Slutsky's theorem,
	\[
	\sqrt n\,\widehat u_n
	\overset{d}{\longrightarrow}
	N_{p-1}\left(0,J^{-1}\Omega_FJ^{-1}\right).
	\]
	Finally, $\widehat u_n=Q_2^\top(\widehat\theta-\theta_0)$, which proves the result.
\end{proof}

\vspace{1em}


\begin{lemma}
	\label{lem:feasible_theta_ambient_asymptotic_normality}
	Under the conditions of Lemma~\ref{lem:feasible_theta_asymptotic_normality},
	\[
	\sqrt n(\widehat\theta-\theta_0)
	\overset{d}{\longrightarrow}
	N_p(0,\Sigma_{\theta,F}),
	\qquad
	\Sigma_{\theta,F}
	=
	Q_2J^{-1}\Omega_FJ^{-1}Q_2^\top.
	\]
	Moreover,
	\[
	\sqrt n(\widehat\theta-\theta_0)
	=
	\frac1{\sqrt n}\sum_{i=1}^n
	Q_2J^{-1}Q_2^\top\phi(O_i)
	+
	o_p(1).
	\]
\end{lemma}

\begin{proof}[\textbf{Proof of Lemma~\ref{lem:feasible_theta_ambient_asymptotic_normality}}]
	From the proof of Lemma~\ref{lem:feasible_theta_asymptotic_normality}, with probability tending to one,
	\[
	\widehat\theta-\theta_0
	=
	Q_2\widehat u_n
	+
	\theta_0\left\{\sqrt{1-\|\widehat u_n\|^2}-1\right\},
	\qquad
	\widehat u_n
	=
	Q_2^\top(\widehat\theta-\theta_0).
	\]
	By Lemma~\ref{lem:feasible_theta_asymptotic_normality}, $\sqrt n\,\widehat u_n=O_p(1)$, and therefore $\|\widehat u_n\|=O_p(n^{-1/2})$.
	
	Using $\sqrt{1-x}=1-\frac12x+o(x)$ as $x\to0$,
	\[
	\sqrt{1-\|\widehat u_n\|^2}-1
	=
	-\frac12\|\widehat u_n\|^2
	+
	o_p(\|\widehat u_n\|^2).
	\]
	Since $\|\widehat u_n\|^2=O_p(n^{-1})$, it follows that
	\[
	\sqrt n\left|\sqrt{1-\|\widehat u_n\|^2}-1\right|
	=
	o_p(1).
	\]
	Hence
	\[
	\sqrt n(\widehat\theta-\theta_0)
	=
	Q_2\sqrt n\,\widehat u_n
	+
	o_p(1).
	\]
	
	From the proof of Lemma~\ref{lem:feasible_theta_asymptotic_normality},
	\[
	\sqrt n\,\widehat u_n
	=
	J^{-1}\sqrt n\,Q_2^\top\widehat S_n(\theta_0)
	+
	o_p(1).
	\]
	By Lemma~\ref{lem:feasible_score_expansion},
	\[
	\sqrt n\,Q_2^\top\widehat S_n(\theta_0)
	=
	\frac1{\sqrt n}\sum_{i=1}^nQ_2^\top\phi(O_i)
	+
	o_p(1).
	\]
	Therefore,
	\[
	\sqrt n(\widehat\theta-\theta_0)
	=
	\frac1{\sqrt n}\sum_{i=1}^n
	Q_2J^{-1}Q_2^\top\phi(O_i)
	+
	o_p(1).
	\]
	
	Since $E\{\phi(O)\}=0$ and $E\|\phi(O)\|^2<\infty$, the multivariate central limit theorem and Slutsky's theorem give
	\[
	\sqrt n(\widehat\theta-\theta_0)
	\overset{d}{\longrightarrow}
	N_p\left(0,Q_2J^{-1}\Omega_FJ^{-1}Q_2^\top\right).
	\]
	This proves the result.
\end{proof}

\vspace{1em}


\begin{proof}[\textbf{Proof of Theorem~\ref{thm:beta_asymptotic_normality}}]
	Let $\widehat A=\widehat\Sigma_X^{-1/2}$, $\widehat v=\widehat A\widehat\theta$, and $v_0=A_0\theta_0$. By definition,
	\[
	\widehat\beta
	=
	\operatorname{sign}(e_1^\top\widehat v)\frac{\widehat v}{\|\widehat v\|}.
	\]
	Moreover, $v_0=A_0\theta_0=s_0r_0\beta_0$. Because $\beta_{0,1}>0$, $\operatorname{sign}(e_1^\top v_0)=s_0$. By the consistency of $\widehat A$ and $\widehat\theta$, $\widehat v\xrightarrow{p}v_0$. Since $e_1^\top v_0\neq0$,
	\[
	P\{\operatorname{sign}(e_1^\top\widehat v)=s_0\}\to1.
	\]
	Thus, with probability tending to one,
	\[
	\widehat\beta
	=
	s_0\frac{\widehat v}{\|\widehat v\|}.
	\]
	
	We first derive the first-order expansion of $\widehat v$. Write
	\[
	\widehat v-v_0
	=
	A_0(\widehat\theta-\theta_0)
	+
	(\widehat A-A_0)\theta_0
	+
	(\widehat A-A_0)(\widehat\theta-\theta_0).
	\]
	By Lemma~\ref{lem:inverse_sqrt_expansion}, $\widehat A-A_0=O_p(n^{-1/2})$, and by Lemma~\ref{lem:feasible_theta_ambient_asymptotic_normality}, $\widehat\theta-\theta_0=O_p(n^{-1/2})$. Hence
	\[
	\sqrt n(\widehat A-A_0)(\widehat\theta-\theta_0)
	=
	o_p(1),
	\]
	and therefore
	\[
	\sqrt n(\widehat v-v_0)
	=
	A_0\sqrt n(\widehat\theta-\theta_0)
	+
	\sqrt n(\widehat A-A_0)\theta_0
	+
	o_p(1).
	\]
	
	By Lemma~\ref{lem:feasible_theta_ambient_asymptotic_normality},
	\[
	\sqrt n(\widehat\theta-\theta_0)
	=
	\frac1{\sqrt n}\sum_{i=1}^n
	Q_2J^{-1}Q_2^\top\phi(O_i)
	+
	o_p(1),
	\]
	while Lemma~\ref{lem:inverse_sqrt_expansion} gives
	\[
	\sqrt n(\widehat A-A_0)
	=
	\frac1{\sqrt n}\sum_{i=1}^n\zeta_A(X_i)
	+
	o_p(1).
	\]
	Consequently,
	\[
	\sqrt n(\widehat v-v_0)
	=
	\frac1{\sqrt n}\sum_{i=1}^n
	\left[
	A_0Q_2J^{-1}Q_2^\top\phi(O_i)
	+
	\zeta_A(X_i)\theta_0
	\right]
	+
	o_p(1).
	\]
	
	Now consider $g(v)=s_0v/\|v\|$. This map is continuously differentiable in a neighborhood of $v_0\neq0$, with derivative
	\[
	Dg_{v_0}[h]
	=
	\frac{s_0}{\|v_0\|}
	\left(
	I_p-\frac{v_0v_0^\top}{\|v_0\|^2}
	\right)h.
	\]
	Since $\|v_0\|=r_0$ and $v_0/\|v_0\|=s_0\beta_0$,
	\[
	Dg_{v_0}[h]
	=
	\frac{s_0}{r_0}
	(I_p-\beta_0\beta_0^\top)h
	=
	\frac{s_0}{r_0}P_{\beta_0}h.
	\]
	
	By the delta method,
	\[
	\sqrt n(\widehat\beta-\beta_0)
	=
	\frac{s_0}{r_0}P_{\beta_0}\sqrt n(\widehat v-v_0)
	+
	o_p(1)
	=
	\frac1{\sqrt n}\sum_{i=1}^n\xi_\beta(X_i,Y_i)
	+
	o_p(1),
	\]
	where
	\[
	\xi_\beta(X,Y)
	=
	\frac{s_0}{r_0}
	P_{\beta_0}
	\left[
	A_0Q_2J^{-1}Q_2^\top\phi(O)
	+
	\zeta_A(X)\theta_0
	\right].
	\]
	
	By Lemmas~\ref{lem:feasible_score_expansion} and \ref{lem:inverse_sqrt_expansion}, $E\{\phi(O)\}=0$, $E\{\zeta_A(X)\}=0$, and both have finite second moments. Hence $E\{\xi_\beta(X,Y)\}=0$ and $E\|\xi_\beta(X,Y)\|^2<\infty$. The multivariate central limit theorem therefore gives
	\[
	\frac1{\sqrt n}\sum_{i=1}^n\xi_\beta(X_i,Y_i)
	\overset{d}{\longrightarrow}
	N_p(0,\Sigma_\beta),
	\qquad
	\Sigma_\beta
	=
	\operatorname{Var}\{\xi_\beta(X,Y)\}.
	\]
	The conclusion follows from Slutsky's theorem.
\end{proof}

\vspace{1em}

\begin{lemma}
	\label{lem:feasible_covariance_consistency}
	Suppose the conditions of Theorem~\ref{thm:beta_asymptotic_normality} hold. Let $\widehat{\dot k}_{ij}=\dot k_{\widehat\theta,\widehat A}(X_i,X_j)$, where $\widehat A=\widehat\Sigma_X^{-1/2}$, and let $\bar L_i=n^{-1}\sum_{j=1}^nL_{ij}$ and $\bar L=n^{-1}\sum_{i=1}^n\bar L_i$. Define
	\[
	\widehat d_i=\frac1n\sum_{j=1}^n\widehat{\dot k}_{ij},\qquad
	\widehat a_i=\frac1n\sum_{j=1}^n\widehat{\dot k}_{ij}L_{ij},\qquad
	\widehat D=\frac1n\sum_{i=1}^n\widehat d_i,\qquad
	\widehat G_A=\frac1n\sum_{i=1}^n\widehat a_i.
	\]
	Also define
	\[
	\widehat c_{1i}=\widehat d_i\bar L_i,\qquad
	\widehat c_{2i}=\frac1n\sum_{j=1}^n\widehat{\dot k}_{ji}\bar L_j,\qquad
	\widehat c_{3i}=\frac1n\sum_{j=1}^n\widehat d_jL_{ji},\qquad
	\widehat G_C=\frac1n\sum_{i=1}^n\widehat c_{1i},
	\]
	and
	\[
	\widehat\psi_{A,i}=2(\widehat a_i-\widehat G_A),\qquad
	\widehat\psi_{B,i}=2\bar L(\widehat d_i-\widehat D)+2\widehat D(\bar L_i-\bar L),
	\]
	\[
	\widehat\psi_{C,i}=\widehat c_{1i}+\widehat c_{2i}+\widehat c_{3i}-3\widehat G_C,\qquad
	\widehat\psi_i=\widehat\psi_{A,i}+\widehat\psi_{B,i}-2\widehat\psi_{C,i}.
	\]
	Let
	\[
	\widehat V_i=(X_i-\bar X)(X_i-\bar X)^\top-\widehat\Sigma_X,\qquad
	\widehat\zeta_{A,i}=\mathcal L_{\widehat\Sigma_X}(\widehat V_i),
	\]
	where $\mathcal L_\Sigma$ is the Fr\'echet derivative operator defined in Lemma~\ref{lem:inverse_sqrt_expansion}. Let $\widetilde L_{ij}=L_{ij}-\bar L_i-\bar L_j+\bar L$, and define
	\[
	\widehat\Gamma_A(B)=\frac1{n^2}\sum_{i,j=1}^nD_A\dot k_{\widehat\theta,\widehat A}(X_i,X_j)[B]\widetilde L_{ij},\qquad
	\widehat\chi_{A,i}=\widehat\Gamma_A(\widehat\zeta_{A,i}),\qquad
	\widehat\phi_i=\widehat\psi_i+\widehat\chi_{A,i}.
	\]
	Choose $Q_2$ in Assumption~\ref{ass:Local curvature} by a locally continuous orthonormal construction and let $\widehat Q_2$ be the same construction at $\widehat\theta$. Set
	\[
	\widehat J=-\widehat Q_2^\top\widehat H_n(\widehat\theta)\widehat Q_2+
	\{\widehat\theta^\top\widehat S_n(\widehat\theta)\}I_{p-1},
	\]
	where $\widehat S_n(\theta)=\nabla_\theta\widehat M_n(\theta)$ and $\widehat H_n(\theta)=\nabla_\theta^2\widehat M_n(\theta)$. Let $\bar\phi=n^{-1}\sum_{i=1}^n\widehat\phi_i$, $\widehat v=\widehat A\widehat\theta$, $\widehat r=\|\widehat v\|$, $\widehat s=\operatorname{sign}(e_1^\top\widehat v)$, and $P_{\widehat\beta}=I_p-\widehat\beta\widehat\beta^\top$. Define
	\[
	\widehat\xi_{\beta,i}
	=
	\frac{\widehat s}{\widehat r}P_{\widehat\beta}
	\left[
	\widehat A\widehat Q_2\widehat J^{-1}\widehat Q_2^\top(\widehat\phi_i-\bar\phi)
	+
	\widehat\zeta_{A,i}\widehat\theta
	\right].
	\]
	Then
	\[
	\frac1n\sum_{i=1}^n\|\widehat\xi_{\beta,i}-\xi_\beta(X_i,Y_i)\|^2=o_p(1).
	\]
	Consequently, if $\bar\xi_\beta=n^{-1}\sum_{i=1}^n\widehat\xi_{\beta,i}$ and
	\[
	\widehat\Sigma_\beta
	=
	\frac1n\sum_{i=1}^n
	(\widehat\xi_{\beta,i}-\bar\xi_\beta)
	(\widehat\xi_{\beta,i}-\bar\xi_\beta)^\top,
	\]
	then $\widehat\Sigma_\beta\xrightarrow{p}\Sigma_\beta$.
\end{lemma}

\begin{proof}[\textbf{Proof of Lemma~\ref{lem:feasible_covariance_consistency}}]
	We first show that
	\[
	\frac1n\sum_{i=1}^n\|\widehat\psi_i-\psi(O_i)\|^2=o_p(1).
	\]
	For each kernel appearing in $\widehat d_i$, $\widehat a_i$, $\bar L_i$, $\widehat c_{2i}$, and $\widehat c_{3i}$, the corresponding leave-one-out empirical conditional mean is consistent in average $L_2$. For example, if $h$ denotes any one of these kernels and $h_i=E\{h(O_i,O')\mid O_i\}$, then
	\[
	E\left[\frac1n\sum_{i=1}^n\left\{\frac1{n-1}\sum_{j\ne i}h(O_i,O_j)-h_i\right\}^2\right]=O(n^{-1}).
	\]
	Hence the average squared error is $o_p(1)$ by Markov's inequality. The diagonal terms are negligible for the kernels considered here. Applying this argument repeatedly, together with the Cauchy--Schwarz inequality, gives average $L_2$ consistency for the empirical quantities entering $\widehat\psi_{A,i}$, $\widehat\psi_{B,i}$, and $\widehat\psi_{C,i}$.
	
	It remains to account for replacing $(\theta_0,A_0)$ by $(\widehat\theta,\widehat A)$. On fixed neighborhoods of $(\theta_0,A_0)$, the first derivatives of $\dot k_{\theta,A}$ have an envelope bounded by $C\{\|X_1-X_2\|+\|X_1-X_2\|^2\}$. Hence Assumption~\ref{ass:moment}, $\widehat\theta\xrightarrow{p}\theta_0$, and $\widehat A\xrightarrow{p}A_0$ give
	\[
	\frac1{n^2}\sum_{i,j=1}^n
	\|\widehat{\dot k}_{ij}-\dot k_{\theta_0,A_0}(X_i,X_j)\|^2=o_p(1).
	\]
	Since $l$ is bounded, the preceding two results apply to every term in $\widehat\psi_{A,i}$, $\widehat\psi_{B,i}$, and $\widehat\psi_{C,i}$. Thus
	\[
	\frac1n\sum_{i=1}^n\|\widehat\psi_i-\psi(O_i)\|^2=o_p(1).
	\]
	
	Next consider the contribution from estimating $A_0$. Since $\bar X\xrightarrow{p}\mu_X$ and $\widehat\Sigma_X\xrightarrow{p}\Sigma_X$,
	\[
	\frac1n\sum_{i=1}^n\|\widehat V_i-V(X_i)\|^2=o_p(1).
	\]
	The map $\Sigma\mapsto\mathcal L_\Sigma$ is continuous in operator norm on a neighborhood of the positive definite matrix $\Sigma_X$. Therefore,
	\[
	\frac1n\sum_{i=1}^n
	\|\widehat\zeta_{A,i}-\zeta_A(X_i)\|^2=o_p(1),
	\qquad
	\frac1n\sum_{i=1}^n\|\widehat\zeta_{A,i}\|^2=O_p(1).
	\]
	For a symmetric matrix $B$, write $g_{\theta,A,B}(X_i,X_j)=D_A\dot k_{\theta,A}(X_i,X_j)[B]$. Since $g_{\theta,A,B}$ and $L_{ij}$ are symmetric in $(i,j)$,
	\[
	\frac1{n^2}\sum_{i,j=1}^ng_{\theta,A,B}(X_i,X_j)\widetilde L_{ij}
	\]
	is exactly the derivative, in direction $B$, of the centered empirical HSIC score. Its population counterpart at $(\theta_0,A_0)$ is $\Gamma_A(B)$. Moreover, uniformly over $\theta$ and $A$ in fixed neighborhoods of $(\theta_0,A_0)$ and over symmetric $\|B\|\leq1$, $g_{\theta,A,B}$ has an integrable envelope under Assumption~\ref{ass:moment}. The uniform law of large numbers for the corresponding finite-order V-statistics, together with $\widehat\theta\xrightarrow{p}\theta_0$ and $\widehat A\xrightarrow{p}A_0$, therefore gives
	\[
	\|\widehat\Gamma_A-\Gamma_A\|_{\mathrm{op}}=o_p(1).
	\]
	Hence
	\[
	\begin{aligned}
		\frac1n\sum_{i=1}^n
		\|\widehat\chi_{A,i}-\chi_A(X_i)\|^2
		&\leq
		2\|\widehat\Gamma_A-\Gamma_A\|_{\mathrm{op}}^2
		\frac1n\sum_{i=1}^n\|\widehat\zeta_{A,i}\|^2\\
		&\quad+
		2\|\Gamma_A\|_{\mathrm{op}}^2
		\frac1n\sum_{i=1}^n
		\|\widehat\zeta_{A,i}-\zeta_A(X_i)\|^2
		=o_p(1).
	\end{aligned}
	\]
	It follows that
	\[
	\frac1n\sum_{i=1}^n\|\widehat\phi_i-\phi(O_i)\|^2=o_p(1).
	\]
	Since $E\{\phi(O)\}=0$, we also have $\bar\phi=o_p(1)$ and
	\[
	\frac1n\sum_{i=1}^n\|\widehat\phi_i-\bar\phi-\phi(O_i)\|^2=o_p(1).
	\]
	
	We next consider the remaining plug-in quantities. The consistency of $\widehat\theta$ implies $\widehat Q_2\xrightarrow{p}Q_2$. The uniform score and Hessian consistency established in the proof of Lemma~\ref{lem:feasible_hessian_consistency}, together with $\widehat\theta\xrightarrow{p}\theta_0$ and $\widehat Q_2\xrightarrow{p}Q_2$, gives
	\[
	\widehat J\xrightarrow{p}J.
	\]
	Since $J\succ0$, it follows that $\widehat J$ is nonsingular with probability tending to one and $\widehat J^{-1}\xrightarrow{p}J^{-1}$.
	Also, $\widehat A\xrightarrow{p}A_0$, $\widehat\beta\xrightarrow{p}\beta_0$, $\widehat r\xrightarrow{p}r_0$, and $\widehat s\xrightarrow{p}s_0$. Combining these results with the preceding average $L_2$ limits gives
	\[
	\frac1n\sum_{i=1}^n
	\|\widehat\xi_{\beta,i}-\xi_\beta(X_i,Y_i)\|^2=o_p(1).
	\]
	
	Finally, let $\xi_i=\xi_\beta(X_i,Y_i)$. Since $E(\xi_i)=0$ and $E\|\xi_i\|^2<\infty$,
	\[
	\frac1n\sum_{i=1}^n\xi_i\xi_i^\top\xrightarrow{p}\Sigma_\beta,
	\qquad
	\frac1n\sum_{i=1}^n\xi_i\xrightarrow{p}0.
	\]
	The average $L_2$ consistency above and the Cauchy--Schwarz inequality imply
	\[
	\left\|
	\frac1n\sum_{i=1}^n
	\widehat\xi_{\beta,i}\widehat\xi_{\beta,i}^\top
	-
	\frac1n\sum_{i=1}^n\xi_i\xi_i^\top
	\right\|=o_p(1),
	\qquad
	\bar\xi_\beta=o_p(1).
	\]
	Therefore $\widehat\Sigma_\beta\xrightarrow{p}\Sigma_\beta$.
\end{proof}

\vspace{1em}

\begin{proof}[\textbf{Proof of Theorem~\ref{thm:feasible_wald_inference}}]
	By Lemma~\ref{lem:feasible_covariance_consistency},
	\[
	\widehat\Sigma_\beta\xrightarrow{p}\Sigma_\beta.
	\]
	Under $H_0:R\beta_0=r$,
	Theorem~\ref{thm:beta_asymptotic_normality} gives
	\[
	\sqrt n(R\widehat\beta-r)
	\overset{d}{\longrightarrow}
	N_d(0,R\Sigma_\beta R^\top).
	\]
	Since $R\Sigma_\beta R^\top\succ0$,
	\[
	R\widehat\Sigma_\beta R^\top
	\xrightarrow{p}
	R\Sigma_\beta R^\top,
	\]
	and $R\widehat\Sigma_\beta R^\top$ is nonsingular with probability tending
	to one. The stated chi-square limit follows from Slutsky's theorem.
\end{proof}

\section{Additional Inference Comparison with IFR}
\label{app:ifr_inference}

We also compare HFIR with IFR in a simpler positive-spherical model on $\mathbb S_+^2$. We set $n=200$ and $p=12$, and generate
\[
X_i\sim N_p(0,\Sigma),
\qquad
\Sigma_{jk}=0.2^{|j-k|}.
\]
For each value of $\delta$, the true index direction is
\[
\beta_0(\delta)
=
\left(
\sqrt{\frac{1-\delta^2}{5}},
\ldots,
\sqrt{\frac{1-\delta^2}{5}},
\delta,
0,\ldots,0
\right)^\top,
\]
where the first five entries are equal and the sixth entry is $\delta$. Thus $\delta=0$ corresponds to
\[
H_0:\beta_{0,6}=0,
\]
while $\delta>0$ determines the strength of the alternative. We use
\[
\delta\in
\{0,0.02,0.04,0.06,0.08,0.10,0.12,0.15,0.18,
0.21,0.24,0.27,0.30,0.35,0.40,0.45,0.50\}.
\]

The response is generated on $\mathbb S_+^2$. Let
\[
\mu_0=\frac1{\sqrt3}(1,1,1)^\top,
\qquad
b=\frac1{\sqrt2}(-1,0,1)^\top,
\]
and define
\[
\eta_i=X_i^\top\beta_0(\delta),
\qquad
\theta_i=0.30\tanh(\eta_i),
\qquad
\mu_i=\cos(\theta_i)\mu_0+\sin(\theta_i)b.
\]
Given $\mu_i$, generate $z_i\sim N_3(0,I_3)$ and define the random unit tangent direction
\[
V_i
=
\frac{(I_3-\mu_i\mu_i^\top)z_i}
{\|(I_3-\mu_i\mu_i^\top)z_i\|}.
\]
The perturbation radius is
\[
R_i
=
\min\left\{
|N(0,0.08^2)|,\,
0.8\arcsin\!\left(\min_j\mu_{ij}\right)
\right\},
\]
and the response is generated by
\[
Y_i
=
\cos(R_i)\mu_i+\sin(R_i)V_i.
\]
The truncation keeps the generated responses in $\mathbb S_+^2$. We use 500 Monte Carlo replications for each value of $\delta$.

\begin{figure}[t]
	\centering
	\includegraphics[width=0.65\textwidth]{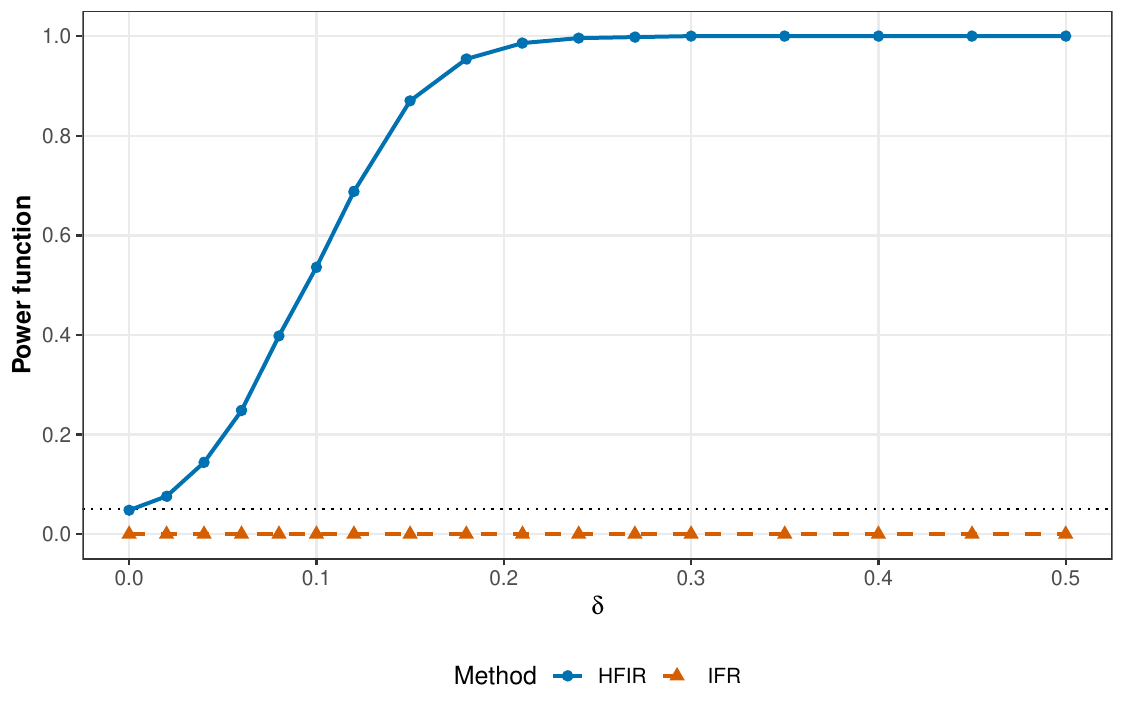}
	\caption{Empirical rejection probabilities of HFIR and IFR in the $\mathbb S_+^2$ single-index experiment. The null hypothesis is $H_0:\beta_{0,6}=0$, with $\beta_{0,6}=\delta$. Results are based on 500 Monte Carlo replications with $n=200$. The horizontal dotted line denotes the nominal $5\%$ significance level.}
	\label{fig:hfir_ifr_power}
\end{figure}

For both methods, we test $H_0:\beta_{0,6}=0$ at the nominal $5\%$ level. Figure~\ref{fig:hfir_ifr_power} compares the empirical rejection probabilities. At $\delta=0$, the rejection probability of HFIR is $0.048$, close to the nominal level. Its power then increases rapidly with the signal strength, reaching $0.536$ at $\delta=0.10$, $0.870$ at $\delta=0.15$, and $0.954$ at $\delta=0.18$. The rejection probability equals one for $\delta\geq0.30$. In contrast, under our implementation, the empirical rejection probability of IFR is zero over the entire grid considered, including at the null.

The comparison is intended as a finite-sample diagnostic rather than a comprehensive comparison of the two inferential procedures. In this simple setting, the HFIR Wald-type procedure is well calibrated under the null and gains power quickly as the coefficient moves away from zero. The implemented IFR procedure, by contrast, does not reject in any of the 500 replications at any value of $\delta$ considered.


\section{Proofs for Fr\'echet Prediction}
\label{app:prediction}

Before proving the prediction results, we first establish several auxiliary uniform bounds for the local Fr\'echet regression estimator.

\begin{lemma}
	\label{lem:kernel_moment_uniform}
	Under Assumptions~\ref{ass:prediction_target} and
	\ref{ass:smoothing}, for $j=0,1,2$,
	\[
	\sup_{\beta\in\mathcal N_0}
	\sup_{t\in\mathcal T_\beta}
	\left|
	\widehat\mu_j(t,\beta)-\mu_j(t,\beta)
	\right|
	=
	O_p\!\left[
	h^j
	\left\{
	\frac{\log(1/h)}{nh}
	\right\}^{1/2}
	\right].
	\]
\end{lemma}

\begin{proof}[\textbf{Proof of Lemma~\ref{lem:kernel_moment_uniform}}]
	For $j=0,1,2$, define
	\[
	\varphi_j(v)=v^j\mathcal K(v).
	\]
	Since $\mathcal K$ is absolutely continuous, so is $\varphi_j$, with
	\[
	\varphi_j'(v)
	=
	jv^{j-1}\mathcal K(v)+v^j\mathcal K'(v).
	\]
	Assumption~\ref{ass:smoothing} implies
	\[
	\int_{\mathbb R}|\varphi_j(v)|\,dv<\infty
	\]
	and
	\[
	\int_{\mathbb R}|\varphi_j'(v)|\,dv<\infty.
	\]
	Indeed, the first bound follows from the finite fourth moment of
	$\mathcal K$, while the second follows from
	\[
	\int_{\mathbb R}
	(1+|v|^2)|\mathcal K'(v)|\,dv<\infty.
	\]
	
	Because $\varphi_j'$ is integrable, $\varphi_j$ has finite limits at
	$\pm\infty$. Since $\varphi_j$ is also integrable, these limits must be
	zero. Hence
	\[
	|\varphi_j(v)|
	=
	\left|
	\int_v^\infty \varphi_j'(s)\,ds
	\right|
	\leq
	\int_{\mathbb R}|\varphi_j'(s)|\,ds,
	\]
	so $\varphi_j$ is bounded. Moreover,
	\[
	\operatorname{TV}(\varphi_j)
	=
	\int_{\mathbb R}|\varphi_j'(v)|\,dv
	<\infty,
	\]
	and therefore $\varphi_j$ is of bounded variation. It also follows that
	\[
	\int_{\mathbb R}\varphi_j^2(v)\,dv
	\leq
	\|\varphi_j\|_\infty
	\int_{\mathbb R}|\varphi_j(v)|\,dv
	<\infty.
	\]
	
	For fixed $h$, consider the function class
	\[
	\mathscr G_{j,h}
	=
	\left\{
	g_{\beta,t,h}(x)
	=
	\mathcal K_h(x^\top\beta-t)
	(x^\top\beta-t)^j:
	\beta\in\mathcal N_0,\ 
	t\in\mathcal T_\beta
	\right\}.
	\]
	Since
	\[
	g_{\beta,t,h}(x)
	=
	h^{j-1}
	\varphi_j\!\left(
	\frac{x^\top\beta-t}{h}
	\right),
	\]
	we may write
	\[
	g_{\beta,t,h}(x)
	=
	h^{j-1}\varphi_j(a^\top x+b),
	\qquad
	a=\frac{\beta}{h},
	\qquad
	b=-\frac{t}{h}.
	\]
	
	Since $\varphi_j$ is bounded and of bounded variation, the class
	obtained by composing $\varphi_j$ with affine functions is of VC type.
	Consequently, there exist constants $A,v<\infty$, independent of $h$,
	such that, for every probability measure $Q$ and every
	$0<\epsilon<1$,
	\[
	N\!\left(
	\epsilon\|G_{j,h}\|_{Q,2},
	\mathscr G_{j,h},
	L^2(Q)
	\right)
	\leq
	\left(\frac{A}{\epsilon}\right)^v,
	\]
	where $G_{j,h}$ is an envelope of $\mathscr G_{j,h}$.
	
	Let $M_j=\|\varphi_j\|_\infty$. Since
	\[
	|g_{\beta,t,h}(x)|
	\leq
	M_jh^{j-1},
	\]
	we may take the constant envelope
	\[
	G_{j,h}(x)=M_jh^{j-1}.
	\]
	Thus,
	\[
	U_{j,h}
	:=
	\sup_{g\in\mathscr G_{j,h}}\|g\|_\infty
	\leq
	M_jh^{j-1}.
	\]
	
	We next bound the variances. For every
	$g_{\beta,t,h}\in\mathscr G_{j,h}$,
	\[
	\operatorname{Var}\{g_{\beta,t,h}(X)\}
	\leq
	E\{g_{\beta,t,h}(X)^2\}.
	\]
	Writing $U_\beta=X^\top\beta$ and changing variables
	$u=t+hv$, we obtain
	\[
	\begin{aligned}
		E\{g_{\beta,t,h}(X)^2\}
		&=
		\int_{\mathbb R}
		h^{2j-2}
		\varphi_j^2\!\left(\frac{u-t}{h}\right)
		f_{U_\beta}(u)\,du\\
		&=
		h^{2j-1}
		\int_{\mathbb R}
		\varphi_j^2(v)
		f_{U_\beta}(t+hv)\,dv.
	\end{aligned}
	\]
	By Assumption~\ref{ass:smoothing},
	$f_{U_\beta}$ is uniformly bounded over
	$\beta\in\mathcal N_0$ and $u\in\mathbb R$. Therefore,
	\[
	\begin{aligned}
		\sup_{\beta\in\mathcal N_0}
		\sup_{t\in\mathcal T_\beta}
		E\{g_{\beta,t,h}(X)^2\}
		&\leq
		Ch^{2j-1}
		\int_{\mathbb R}\varphi_j^2(v)\,dv\\
		&\leq
		Ch^{2j-1}.
	\end{aligned}
	\]
	We may therefore take
	\[
	\sigma_{j,h}^2=Ch^{2j-1}.
	\]
	By the maximal inequality for bounded VC-type classes; see Corollary 5.1 of \citet{chernozhukov2014gaussian},
	\[
	\begin{aligned}
		E\left[
		\sup_{g\in\mathscr G_{j,h}}
		\left|
		\sum_{i=1}^n
		\{g(X_i)-Eg(X)\}
		\right|
		\right]
		\leq
		C\Bigg[
		&
		U_{j,h}
		\log\!\left(
		\frac{AU_{j,h}}{\sigma_{j,h}}
		\right)
		\\
		&+
		\sqrt{
			n\sigma_{j,h}^2
			\log\!\left(
			\frac{AU_{j,h}}{\sigma_{j,h}}
			\right)
		}
		\Bigg],
	\end{aligned}
	\]
	where the fixed VC exponent is absorbed into the constant \(C\).
	Since $U_{j,h}=O(h^{j-1})$ and
	$\sigma_{j,h}=O(h^{j-1/2})$,
	\[
	\frac{U_{j,h}}{\sigma_{j,h}}
	=
	O(h^{-1/2}),
	\]
	and hence
	\[
	\log\!\left(
	\frac{AU_{j,h}}{\sigma_{j,h}}
	\right)
	=
	O\{\log(1/h)\}.
	\]
	After dividing by $n$, we obtain
	\[
	\begin{aligned}
		E\left[
		\sup_{g\in\mathscr G_{j,h}}
		|(P_n-P)g|
		\right]
		\leq C\Bigg[
		&
		\frac{h^{j-1}\log(1/h)}{n}+
		h^{j-1/2}
		\left\{
		\frac{\log(1/h)}{n}
		\right\}^{1/2}
		\Bigg].
	\end{aligned}
	\]
	The second term equals
	\[
	h^j
	\left\{
	\frac{\log(1/h)}{nh}
	\right\}^{1/2}.
	\]
	Furthermore,
	\[
	\frac{
		h^{j-1}\log(1/h)/n
	}{
		h^j\{\log(1/h)/(nh)\}^{1/2}
	}
	=
	\left\{
	\frac{\log(1/h)}{nh}
	\right\}^{1/2}
	\longrightarrow0.
	\]
	The last convergence follows from
	$nh/\log(1/h)\to\infty$, which is implied by the stronger bandwidth
	condition in Assumption~\ref{ass:smoothing}.
	
	It follows that
	\[
	E\left[
	\sup_{g\in\mathscr G_{j,h}}
	|(P_n-P)g|
	\right]
	=
	O\!\left[
	h^j
	\left\{
	\frac{\log(1/h)}{nh}
	\right\}^{1/2}
	\right].
	\]
	Finally,
	\[
	\widehat\mu_j(t,\beta)-\mu_j(t,\beta)
	=
	(P_n-P)g_{\beta,t,h}.
	\]
	Therefore, Markov's inequality yields
	\[
	\sup_{\beta\in\mathcal N_0}
	\sup_{t\in\mathcal T_\beta}
	\left|
	\widehat\mu_j(t,\beta)-\mu_j(t,\beta)
	\right|
	=
	O_p\!\left[
	h^j
	\left\{
	\frac{\log(1/h)}{nh}
	\right\}^{1/2}
	\right].
	\]
\end{proof}

\vspace{1em}

\begin{proof}[\textbf{Proof of Theorem~\ref{thm:uniform_frechet_rate}}]
	Let
	\[
	\mathcal I_0
	=
	\left\{
	(\beta,t):
	\beta\in\mathcal N_0,\ 
	t\in\mathcal T_\beta
	\right\}.
	\]
	For notational simplicity, write
	\[
	m_{\beta,t}
	=
	m_\oplus(t,\beta),
	\qquad
	\widetilde m_{\beta,t}
	=
	\widetilde m_{\oplus,h}(t,\beta),
	\qquad
	\widehat m_{\beta,t}
	=
	\widehat m_{\oplus,h}(t,\beta).
	\]
	By the triangle inequality,
	\[
	d(\widehat m_{\beta,t},m_{\beta,t})
	\leq
	d(\widehat m_{\beta,t},\widetilde m_{\beta,t})
	+
	d(\widetilde m_{\beta,t},m_{\beta,t}).
	\]
	We control the smoothing bias and the stochastic error separately.
	
	\medskip
	\noindent
	\textit{Step1: Smoothing bias.}
	
	Let
	\[
	\lambda_\ell
	=
	\int_{\mathbb R}v^\ell\mathcal K(v)\,dv.
	\]
	Since $\mathcal K$ is a symmetric probability density,
	$\lambda_0=1$, $\lambda_1=\lambda_3=0$, and
	$0<\lambda_2<\infty$.
	
	Recall that
	\[
	\mu_j(t,\beta)
	=
	E\!\left[
	\mathcal K_h(U_\beta-t)(U_\beta-t)^j
	\right],
	\qquad
	j=0,1,2.
	\]
	Changing variables from $u$ to $v=(u-t)/h$ gives
	\[
	\mu_j(t,\beta)
	=
	h^j
	\int_{\mathbb R}
	v^j\mathcal K(v)
	f_{U_\beta}(t+hv)\,dv.
	\]
	By Taylor's theorem,
	\[
	f_{U_\beta}(t+hv)
	=
	f_{U_\beta}(t)
	+
	hv f_{U_\beta}'(t)
	+
	R_{\beta,t}(h,v),
	\]
	where, by Assumption~\ref{ass:smoothing},
	\[
	|R_{\beta,t}(h,v)|
	\leq
	Ch^2v^2
	\]
	uniformly over $(\beta,t)\in\mathcal I_0$ and $v\in\mathbb R$.
	
	Using the symmetry of $\mathcal K$ and its finite moments, we obtain
	uniformly over $(\beta,t)\in\mathcal I_0$,
	\[
	\mu_0(t,\beta)
	=
	f_{U_\beta}(t)+O(h^2),
	\]
	\[
	\mu_1(t,\beta)
	=
	h^2\lambda_2 f_{U_\beta}'(t)+O(h^3),
	\]
	and
	\[
	\mu_2(t,\beta)
	=
	h^2\lambda_2 f_{U_\beta}(t)+O(h^4).
	\]
	In particular,
	\[
	\mu_0(t,\beta)=O(1),
	\qquad
	\mu_1(t,\beta)=O(h^2),
	\qquad
	\mu_2(t,\beta)=O(h^2).
	\]
	
	Since
	\[
	\sigma_0^2(t,\beta)
	=
	\mu_0(t,\beta)\mu_2(t,\beta)
	-
	\mu_1^2(t,\beta),
	\]
	the preceding expansions imply
	\[
	\sigma_0^2(t,\beta)
	=
	h^2\lambda_2 f_{U_\beta}(t)^2
	+
	O(h^4)
	\]
	uniformly over $\mathcal I_0$. By the uniform positive lower bound for
	$f_{U_\beta}(t)$, there exists $c>0$ such that, for all sufficiently
	small $h$,
	\[
	\inf_{(\beta,t)\in\mathcal I_0}
	h^{-2}\sigma_0^2(t,\beta)
	\geq c.
	\]
	
	Define
	\[
	a_h(t,\beta)
	=
	\frac{\mu_2(t,\beta)}{\sigma_0^2(t,\beta)},
	\qquad
	b_h(t,\beta)
	=
	\frac{\mu_1(t,\beta)}{\sigma_0^2(t,\beta)}.
	\]
	Then
	\[
	\sup_{(\beta,t)\in\mathcal I_0}
	\left\{
	|a_h(t,\beta)|+|b_h(t,\beta)|
	\right\}
	\leq C.
	\]
	Consequently, the population local-linear weight can be written as
	\[
	S_h(u,t,\beta)
	=
	\mathcal K_h(u-t)
	\left\{
	a_h(t,\beta)
	-
	b_h(t,\beta)(u-t)
	\right\}.
	\]
	
	The exact local-linear moment identities are
	\[
	E\{S_h(U_\beta,t,\beta)\}=1
	\]
	and
	\[
	E\{S_h(U_\beta,t,\beta)(U_\beta-t)\}=0.
	\]
	Indeed,
	\[
	E\{S_h(U_\beta,t,\beta)\}
	=
	\frac{\mu_2\mu_0-\mu_1^2}{\sigma_0^2}
	=
	1,
	\]
	whereas
	\[
	E\{S_h(U_\beta,t,\beta)(U_\beta-t)\}
	=
	\frac{\mu_2\mu_1-\mu_1\mu_2}{\sigma_0^2}
	=
	0.
	\]
	
	For $q=0,1,2$, changing variables as above yields
	\[
	\begin{aligned}
		&E\!\left[
		|S_h(U_\beta,t,\beta)|
		\left|
		\frac{U_\beta-t}{h}
		\right|^q
		\right]\leq
		C
		\int_{\mathbb R}
		\left\{
		|\mathcal K(v)|
		+
		h|v\mathcal K(v)|
		\right\}
		|v|^q
		f_{U_\beta}(t+hv)\,dv.
	\end{aligned}
	\]
	The density is uniformly bounded and the required kernel moments are
	finite. Therefore,
	\[
	\sup_{(\beta,t)\in\mathcal I_0}
	E\!\left[
	|S_h(U_\beta,t,\beta)|
	\left|
	\frac{U_\beta-t}{h}
	\right|^q
	\right]
	\leq C,
	\qquad q=0,1,2.
	\]
	
	We now study the smoothing bias without expanding the conditional
	criterion at the possibly distant random point $U_\beta$. Define
	\[
	r_{\omega,\beta}(u)
	=
	\int_\Omega
	d^2(y,\omega)
	f_{U_\beta\mid Y}(u\mid y)\,dP_Y(y).
	\]
	Bayes' formula gives
	\[
	\mathcal F(\omega,t,\beta)
	=
	\frac{r_{\omega,\beta}(t)}
	{f_{U_\beta}(t)}.
	\]
	
	Since $\Omega$ is totally bounded, let
	$D_\Omega=\operatorname{diam}(\Omega)<\infty$. For
	$\ell=0,1,2$, differentiation under the integral gives
	\[
	r_{\omega,\beta}^{(\ell)}(u)
	=
	\int_\Omega
	d^2(y,\omega)
	\partial_u^\ell
	f_{U_\beta\mid Y}(u\mid y)\,dP_Y(y).
	\]
	Assumption~\ref{ass:smoothing} therefore implies
	\[
	\sup_{\omega,\beta,u}
	\left|
	r_{\omega,\beta}^{(\ell)}(u)
	\right|
	<\infty,
	\qquad \ell=0,1,2.
	\]
	
	Moreover,
	\[
	\begin{aligned}
		\left|
		d^2(y,\omega_1)-d^2(y,\omega_2)
		\right|
		&\leq
		\left\{
		d(y,\omega_1)+d(y,\omega_2)
		\right\}
		d(\omega_1,\omega_2)\leq
		2D_\Omega d(\omega_1,\omega_2).
	\end{aligned}
	\]
	Hence, for $\ell=0,1,2$,
	\[
	\sup_{\beta,u}
	\left|
	r_{\omega_1,\beta}^{(\ell)}(u)
	-
	r_{\omega_2,\beta}^{(\ell)}(u)
	\right|
	\leq
	C d(\omega_1,\omega_2).
	\]
	
	For $j=0,1$, define
	\[
	\nu_j(\omega,t,\beta)
	=
	E\!\left[
	\mathcal K_h(U_\beta-t)
	(U_\beta-t)^j
	d^2(Y,\omega)
	\right].
	\]
	By conditioning on $Y$ and changing variables,
	\[
	\nu_j(\omega,t,\beta)
	=
	h^j
	\int_{\mathbb R}
	v^j\mathcal K(v)
	r_{\omega,\beta}(t+hv)\,dv.
	\]
	The same Taylor argument used for $\mu_j$ gives
	\[
	\nu_0(\omega,t,\beta)
	=
	r_{\omega,\beta}(t)+O(h^2)
	\]
	and
	\[
	\nu_1(\omega,t,\beta)
	=
	h^2\lambda_2
	r_{\omega,\beta}'(t)+O(h^3)
	\]
	uniformly over $\omega$ and $(\beta,t)\in\mathcal I_0$.
	
	The smoothed population criterion satisfies
	\[
	\widetilde{\mathcal F}_h(\omega,t,\beta)
	=
	\frac{
		\mu_2(t,\beta)\nu_0(\omega,t,\beta)
		-
		\mu_1(t,\beta)\nu_1(\omega,t,\beta)
	}{
		\sigma_0^2(t,\beta)
	}.
	\]
	Using the preceding expansions,
	\[
	\mu_2\nu_0-\mu_1\nu_1
	=
	h^2\lambda_2
	f_{U_\beta}(t)r_{\omega,\beta}(t)
	+
	O(h^4),
	\]
	while
	\[
	\sigma_0^2
	=
	h^2\lambda_2 f_{U_\beta}(t)^2+O(h^4).
	\]
	Since $f_{U_\beta}(t)$ is uniformly bounded away from zero,
	\[
	\sup_{\omega\in\Omega}
	\sup_{(\beta,t)\in\mathcal I_0}
	\left|
	\widetilde{\mathcal F}_h(\omega,t,\beta)
	-
	\mathcal F(\omega,t,\beta)
	\right|
	\leq
	Ch^2.
	\]
	
	We also need a Lipschitz version of this bias bound. Let
	\[
	\delta r_\beta(u)
	=
	r_{\omega_1,\beta}(u)
	-
	r_{\omega_2,\beta}(u),
	\]
	and let
	\[
	\delta\nu_j(t,\beta)
	=
	\nu_j(\omega_1,t,\beta)
	-
	\nu_j(\omega_2,t,\beta).
	\]
	The derivative bounds above imply
	\[
	\delta\nu_0(t,\beta)
	=
	\delta r_\beta(t)
	+
	O\!\left\{
	h^2d(\omega_1,\omega_2)
	\right\}
	\]
	and
	\[
	\delta\nu_1(t,\beta)
	=
	h^2\lambda_2\delta r_\beta'(t)
	+
	O\!\left\{
	h^3d(\omega_1,\omega_2)
	\right\}.
	\]
	Therefore,
	\[
	\begin{aligned}
		\mu_2\delta\nu_0-\mu_1\delta\nu_1
		&=
		h^2\lambda_2
		f_{U_\beta}(t)\delta r_\beta(t)+
		O\!\left\{
		h^4d(\omega_1,\omega_2)
		\right\}.
	\end{aligned}
	\]
	Dividing by $\sigma_0^2$ gives
	\[
	\begin{aligned}
		&
		\widetilde{\mathcal F}_h(\omega_1,t,\beta)
		-
		\widetilde{\mathcal F}_h(\omega_2,t,\beta)=
		\frac{\delta r_\beta(t)}
		{f_{U_\beta}(t)}
		+
		O\!\left\{
		h^2d(\omega_1,\omega_2)
		\right\}.
	\end{aligned}
	\]
	Since
	\[
	\mathcal F(\omega_1,t,\beta)
	-
	\mathcal F(\omega_2,t,\beta)
	=
	\frac{\delta r_\beta(t)}
	{f_{U_\beta}(t)},
	\]
	we conclude that, for
	\[
	R_h(\omega,t,\beta)
	=
	\widetilde{\mathcal F}_h(\omega,t,\beta)
	-
	\mathcal F(\omega,t,\beta),
	\]
	\[
	\sup_{(\beta,t)\in\mathcal I_0}
	\left|
	R_h(\omega_1,t,\beta)
	-
	R_h(\omega_2,t,\beta)
	\right|
	\leq
	Ch^2d(\omega_1,\omega_2).
	\]
	
	Since $\widetilde m_{\beta,t}$ minimizes
	$\widetilde{\mathcal F}_h(\cdot,t,\beta)$,
	\[
	\begin{aligned}
		&\mathcal F(\widetilde m_{\beta,t},t,\beta)
		-
		\mathcal F(m_{\beta,t},t,\beta)\leq
		R_h(m_{\beta,t},t,\beta)
		-
		R_h(\widetilde m_{\beta,t},t,\beta).
	\end{aligned}
	\]
	The uniform $O(h^2)$ bias bound and
	Assumption~\ref{ass:frechet_separation} first imply
	\[
	\sup_{(\beta,t)\in\mathcal I_0}
	d(\widetilde m_{\beta,t},m_{\beta,t})
	=o(1).
	\]
	Hence, for all sufficiently small $h$, the first curvature condition
	applies uniformly. The Lipschitz bias bound then gives
	\[
	\begin{aligned}
		c_1
		d(\widetilde m_{\beta,t},m_{\beta,t})^{\kappa_1}
		&\leq
		\mathcal F(\widetilde m_{\beta,t},t,\beta)
		-
		\mathcal F(m_{\beta,t},t,\beta)\leq
		Ch^2d(\widetilde m_{\beta,t},m_{\beta,t}).
	\end{aligned}
	\]
	Dividing by the distance when it is nonzero yields
	\[
	d(\widetilde m_{\beta,t},m_{\beta,t})^{\kappa_1-1}
	\leq
	Ch^2.
	\]
	The result is immediate when the distance is zero. Consequently,
	\[
	\sup_{(\beta,t)\in\mathcal I_0}
	d(\widetilde m_{\beta,t},m_{\beta,t})
	=
	O\!\left(
	h^{2/(\kappa_1-1)}
	\right).
	\]
	
	\medskip
	\noindent
	\textit{Step 2: Uniform stochastic error.}
	
	Set
	\[
	\lambda_n=\left\{\frac{\log(1/h)}{nh}\right\}^{1/2}.
	\]
	By Lemma~\ref{lem:kernel_moment_uniform},
	\[
	\sup_{(\beta,t)\in\mathcal I_0}
	\left|\widehat\mu_j(t,\beta)-\mu_j(t,\beta)\right|
	=
	O_p(h^j\lambda_n),
	\qquad j=0,1,2.
	\]
	In particular,
	\[
	\sup_{(\beta,t)\in\mathcal I_0}
	\left|\widehat\sigma_0^2(t,\beta)-\sigma_0^2(t,\beta)\right|
	=
	O_p(h^2\lambda_n).
	\]
	Since $\lambda_n\to0$ and, by Step 1, $\inf_{(\beta,t)\in\mathcal I_0}\sigma_0^2(t,\beta)\geq ch^2$ for all sufficiently small $h$, it follows that, with probability tending to one,
	\[
	\inf_{(\beta,t)\in\mathcal I_0}\widehat\sigma_0^2(t,\beta)\geq\frac{c}{2}h^2.
	\]
	
	Define
	\[
	a_h(t,\beta)=\frac{\mu_2(t,\beta)}{\sigma_0^2(t,\beta)},
	\qquad
	b_h(t,\beta)=\frac{\mu_1(t,\beta)}{\sigma_0^2(t,\beta)},
	\]
	and
	\[
	\widehat a_h(t,\beta)=\frac{\widehat\mu_2(t,\beta)}{\widehat\sigma_0^2(t,\beta)},
	\qquad
	\widehat b_h(t,\beta)=\frac{\widehat\mu_1(t,\beta)}{\widehat\sigma_0^2(t,\beta)}.
	\]
	Using the preceding uniform moment bounds together with $\mu_0=O(1)$, $\mu_1=O(h^2)$, $\mu_2=O(h^2)$, and $\sigma_0^2\asymp h^2$ uniformly over $\mathcal I_0$, a standard expansion of the ratios gives
	\[
	\sup_{(\beta,t)\in\mathcal I_0}|\widehat a_h(t,\beta)-a_h(t,\beta)|=O_p(\lambda_n),
	\qquad
	\sup_{(\beta,t)\in\mathcal I_0}|\widehat b_h(t,\beta)-b_h(t,\beta)|=O_p(\lambda_n/h).
	\]
	
	Recall that
	\[
	S_h(u,t,\beta)
	=
	\mathcal K_h(u-t)\{a_h(t,\beta)-b_h(t,\beta)(u-t)\},
	\]
	whereas
	\[
	\widehat S_{i,h}(t,\beta)
	=
	\mathcal K_h(U_{i,\beta}-t)
	\left\{
	\widehat a_h(t,\beta)
	-
	\widehat b_h(t,\beta)(U_{i,\beta}-t)
	\right\}.
	\]
	The same VC-type argument as in Lemma~\ref{lem:kernel_moment_uniform}, applied to $\mathcal K(v)$ and $|v|\mathcal K(v)$, yields
	\[
	\sup_{(\beta,t)\in\mathcal I_0}
	\frac1n\sum_{i=1}^n\mathcal K_h(U_{i,\beta}-t)
	=
	O_p(1),
	\qquad
	\sup_{(\beta,t)\in\mathcal I_0}
	\frac1n\sum_{i=1}^n
	\mathcal K_h(U_{i,\beta}-t)|U_{i,\beta}-t|
	=
	O_p(h).
	\]
	Consequently,
	\[
	\begin{aligned}
		\sup_{(\beta,t)\in\mathcal I_0}
		\frac1n\sum_{i=1}^n
		\left|
		\widehat S_{i,h}(t,\beta)
		-
		S_h(U_{i,\beta},t,\beta)
		\right|
		&\leq
		\sup_{\beta,t}|\widehat a_h-a_h|
		\sup_{\beta,t}\frac1n\sum_{i=1}^n\mathcal K_h(U_{i,\beta}-t)\\
		&\quad+
		\sup_{\beta,t}|\widehat b_h-b_h|
		\sup_{\beta,t}\frac1n\sum_{i=1}^n
		\mathcal K_h(U_{i,\beta}-t)|U_{i,\beta}-t|\\
		&=
		O_p(\lambda_n).
	\end{aligned}
	\]
	Let
	\[
	Z_{n,h}(\omega,t,\beta)
	=
	\widehat{\mathcal F}_{n,h}(\omega,t,\beta)
	-
	\widetilde{\mathcal F}_h(\omega,t,\beta)
	=
	A_{n,h}(\omega,t,\beta)+B_{n,h}(\omega,t,\beta),
	\]
	where
	\[
	A_{n,h}(\omega,t,\beta)
	=
	\frac1n\sum_{i=1}^n
	\left\{
	\widehat S_{i,h}(t,\beta)
	-
	S_h(U_{i,\beta},t,\beta)
	\right\}
	d^2(Y_i,\omega)
	\]
	and
	\[
	B_{n,h}(\omega,t,\beta)
	=
	(P_n-P)
	\left[
	S_h(U_\beta,t,\beta)d^2(Y,\omega)
	\right].
	\]
	Since $\Omega$ is totally bounded, let $D_\Omega=\operatorname{diam}(\Omega)<\infty$. Then $d^2(Y,\omega)\leq D_\Omega^2$, and hence
	\[
	\sup_{\omega\in\Omega}
	\sup_{(\beta,t)\in\mathcal I_0}
	|A_{n,h}(\omega,t,\beta)|
	=
	O_p(\lambda_n)
	=
	o_p(1).
	\]
	
	We next consider the population-weight empirical-process term. As verified below through the enlarged class $\mathscr W_h^*$, for each fixed $\omega\in\Omega$ the preceding class has polynomial entropy uniformly in $h$. Hence the same VC-type maximal inequality as in Lemma~\ref{lem:kernel_moment_uniform} gives
	\[
	\sup_{(\beta,t)\in\mathcal I_0}|B_{n,h}(\omega,t,\beta)|
	=
	O_p\!\left\{
	\left(\frac{\log(1/h)}{nh}\right)^{1/2}
	+
	\frac{\log(1/h)}{nh}
	\right\}
	=
	o_p(1).
	\]
	
	To extend this uniformly over $\omega\in\Omega$, fix $\delta>0$ and let $\{\omega_1,\ldots,\omega_{N_\delta}\}$ be a finite $\delta$-net of $\Omega$. Since $|d^2(y,\omega)-d^2(y,\omega')|\leq2D_\Omega d(\omega,\omega')$,
	\[
	\sup_{(\beta,t)\in\mathcal I_0}
	|B_{n,h}(\omega,t,\beta)-B_{n,h}(\omega_k,t,\beta)|
	\leq
	2D_\Omega\delta
	\left\{
	\sup_{\beta,t}P_n|S_h|
	+
	\sup_{\beta,t}P|S_h|
	\right\}.
	\]
	The two quantities in braces are $O_p(1)$ uniformly over $(\beta,t)\in\mathcal I_0$, by the same kernel-moment argument used above. Since $N_\delta<\infty$, first letting $n\to\infty$ and then $\delta\downarrow0$ gives
	\[
	\sup_{\omega\in\Omega}\sup_{(\beta,t)\in\mathcal I_0}
	|B_{n,h}(\omega,t,\beta)|
	=
	o_p(1).
	\]
	Consequently,
	\[
	\rho_n
	=
	\sup_{\omega\in\Omega}\sup_{(\beta,t)\in\mathcal I_0}
	|Z_{n,h}(\omega,t,\beta)|
	=
	o_p(1).
	\]
	
	We first use this result to establish uniform consistency of the empirical minimizer for the smoothed population minimizer. Define
	\[
	D_n
	=
	\sup_{(\beta,t)\in\mathcal I_0}
	d(\widehat m_{\beta,t},\widetilde m_{\beta,t}).
	\]
	Fix $\delta>0$. By Assumption~\ref{ass:frechet_separation}, there exists $c_\delta>0$ such that, for all sufficiently small $h$,
	\[
	\inf_{(\beta,t)\in\mathcal I_0}
	\inf_{d(\omega,\widetilde m_{\beta,t})>\delta}
	\left\{
	\widetilde{\mathcal F}_h(\omega,t,\beta)
	-
	\widetilde{\mathcal F}_h(\widetilde m_{\beta,t},t,\beta)
	\right\}
	\geq
	c_\delta.
	\]
	On the event $\{D_n>\delta\}$, for some $(\beta,t)\in\mathcal I_0$,
	$d(\widehat m_{\beta,t},\widetilde m_{\beta,t})>\delta$, and therefore
	\[
	\widetilde{\mathcal F}_h(\widehat m_{\beta,t},t,\beta)
	-
	\widetilde{\mathcal F}_h(\widetilde m_{\beta,t},t,\beta)
	\geq
	c_\delta.
	\]
	On the other hand, by the minimizing property of $\widehat m_{\beta,t}$,
	\[
	\widetilde{\mathcal F}_h(\widehat m_{\beta,t},t,\beta)
	-
	\widetilde{\mathcal F}_h(\widetilde m_{\beta,t},t,\beta)
	\leq
	\left|Z_{n,h}(\widehat m_{\beta,t},t,\beta)\right|
	+
	\left|Z_{n,h}(\widetilde m_{\beta,t},t,\beta)\right|
	\leq
	2\rho_n.
	\]
	Hence
	\[
	P(D_n>\delta)
	\leq
	P(2\rho_n\geq c_\delta)+o(1)
	\longrightarrow0.
	\]
	Since $\delta>0$ is arbitrary, $D_n=o_p(1)$. By Assumption~\ref{ass:frechet_entropy}, there exists $r_E>0$ such that the local entropy integral is uniformly bounded for all radii not exceeding $r_E$. Without loss of generality, replace $r_2$ by $r_2\wedge\frac12\wedge\frac{r_E}{4}$. The curvature condition remains valid after decreasing $r_2$, while the separation condition may still be applied with any fixed positive radius. Thus, throughout the remainder of the proof, $0<r_2\leq1/2$, and the entropy condition is available for all metric balls arising below.
	
	We now sharpen this consistency result to obtain a uniform rate. For $r>0$, define the local oscillation
	\[
	\Delta_n(r)
	=
	\sup_{(\beta,t)\in\mathcal I_0}
	\sup_{\substack{\omega\in\Omega:\\
			d(\omega,\widetilde m_{\beta,t})\leq r}}
	\left|
	Z_{n,h}(\omega,t,\beta)
	-
	Z_{n,h}(\widetilde m_{\beta,t},t,\beta)
	\right|.
	\]
	For the empirical-weight component, the squared-distance inequality gives
	\[
	\begin{aligned}
		&|A_{n,h}(\omega,t,\beta)
		-
		A_{n,h}(\widetilde m_{\beta,t},t,\beta)|\\
		&\qquad\leq
		2D_\Omega
		d(\omega,\widetilde m_{\beta,t})
		\frac1n\sum_{i=1}^n
		\left|
		\widehat S_{i,h}(t,\beta)
		-
		S_h(U_{i,\beta},t,\beta)
		\right|.
	\end{aligned}
	\]
	Hence, uniformly for $0<r\leq1$,
	\[
	\sup_{(\beta,t)\in\mathcal I_0}
	\sup_{d(\omega,\widetilde m_{\beta,t})\leq r}
	|A_{n,h}(\omega,t,\beta)
	-
	A_{n,h}(\widetilde m_{\beta,t},t,\beta)|
	=
	O_p(r\lambda_n).
	\]
	Let
	\[
	\Delta_{A,n}(r)
	=
	\sup_{(\beta,t)\in\mathcal I_0}
	\sup_{d(\omega,\widetilde m_{\beta,t})\leq r}
	\left|
	A_{n,h}(\omega,t,\beta)
	-
	A_{n,h}(\widetilde m_{\beta,t},t,\beta)
	\right|,
	\]
	and define
	\[
	\Delta_{B,n}(r)
	=
	\sup_{(\beta,t)\in\mathcal I_0}
	\sup_{d(\omega,\widetilde m_{\beta,t})\leq r}
	\left|
	B_{n,h}(\omega,t,\beta)
	-
	B_{n,h}(\widetilde m_{\beta,t},t,\beta)
	\right|.
	\]
	Then $\Delta_n(r)\leq\Delta_{A,n}(r)+\Delta_{B,n}(r)$.
	
	For the population-weight component, consider the local increment class
	\[
	\mathscr G_{h,r}
	=
	\left\{
	(x,y)\mapsto
	S_h(x^\top\beta,t,\beta)
	\left[d^2(y,\omega)-d^2(y,\widetilde m_{\beta,t})\right]:
	(\beta,t)\in\mathcal I_0,\ 
	d(\omega,\widetilde m_{\beta,t})\leq r
	\right\}.
	\]
	The squared-distance inequality gives
	\[
	\left|d^2(y,\omega)-d^2(y,\widetilde m_{\beta,t})\right|
	\leq 2D_\Omega r.
	\]
	Also, by Step 1,
	\[
	\sup_{(\beta,t)\in\mathcal I_0}
	\left\{|a_h(t,\beta)|+|b_h(t,\beta)|\right\}
	\leq C.
	\]
	Define the population weight class $\mathscr W_h=\left\{x\mapsto S_h(x^\top\beta,t,\beta):(\beta,t)\in\mathcal I_0\right\}$.
	Rather than imposing any additional regularity on $(\beta,t)\mapsto a_h(t,\beta)$ and $(\beta,t)\mapsto b_h(t,\beta)$, consider the enlarged class
	\[
	\mathscr W_h^*
	=
	\left\{
	x\mapsto
	a\mathcal K_h(x^\top\beta-t)
	-
	b\mathcal K_h(x^\top\beta-t)(x^\top\beta-t):
	\beta\in\mathcal N_0,\ t\in\mathcal T,\ |a|\leq C,\ |b|\leq C
	\right\},
	\]
	so that $\mathscr W_h\subset\mathscr W_h^*$.
	
	Writing $\varphi_0(v)=\mathcal K(v)$ and $\varphi_1(v)=v\mathcal K(v)$, we have
	\[
	\mathcal K_h(x^\top\beta-t)
	=
	h^{-1}\varphi_0\!\left(\frac{x^\top\beta-t}{h}\right),
	\qquad
	\mathcal K_h(x^\top\beta-t)(x^\top\beta-t)
	=
	\varphi_1\!\left(\frac{x^\top\beta-t}{h}\right).
	\]
	As shown in Lemma~\ref{lem:kernel_moment_uniform}, $\varphi_0$ and $\varphi_1$ are bounded functions of bounded variation. Hence the classes obtained by composing them with affine functions have polynomial entropy uniformly in $h$. Adding the bounded scalar parameters $a$ and $b$ and taking finite linear combinations preserves this property.  Consequently, the enlarged class $\mathscr W_h^*$ is a finite-dimensional VC-type class with polynomial entropy uniformly in $h$. In the product-covering construction below, we use a polynomial $L^2(P_X)$ discretization of this class, together with the metric-space covering of the response component, exactly as in the local Fr\'echet-regression entropy argument of Chen and M\"uller~\cite{chen2022uniform}.
	
	Moreover, since the first component has envelope of order $h^{-1}$ and the second has bounded envelope,
	\[
	\sup_{w\in\mathscr W_h}\|w\|_\infty
	\leq
	Ch^{-1}.
	\]
	
	We next show that closeness of two local-linear weights also controls the corresponding smoothed Fr\'echet minimizers. For $q=(\beta,t)\in\mathcal I_0$, write $W_q(x)=S_h(x^\top\beta,t,\beta)$, $\widetilde{\mathcal F}_{h,q}(\omega)=\widetilde{\mathcal F}_h(\omega,t,\beta)$, and $\widetilde m_q=\widetilde m_{\beta,t}$. For $q,q'\in\mathcal I_0$, boundedness of $\Omega$ gives
	\[
	\sup_{\omega\in\Omega}
	\left|
	\widetilde{\mathcal F}_{h,q}(\omega)
	-
	\widetilde{\mathcal F}_{h,q'}(\omega)
	\right|
	\leq
	D_\Omega^2E|W_q(X)-W_{q'}(X)|
	\leq
	D_\Omega^2\|W_q-W_{q'}\|_{P_X,2}.
	\]
	Since $\widetilde m_q$ and $\widetilde m_{q'}$ minimize their respective criteria,
	\[
	\widetilde{\mathcal F}_{h,q}(\widetilde m_{q'})
	-
	\widetilde{\mathcal F}_{h,q}(\widetilde m_q)
	\leq
	2D_\Omega^2\|W_q-W_{q'}\|_{P_X,2}.
	\]
	By the uniform separation condition in Assumption~\ref{ass:frechet_separation}, applied with $\varepsilon=r_2/2$, there exists a constant $\delta_0>0$ such that, for all sufficiently small $h$,
	\[
	\|W_q-W_{q'}\|_{P_X,2}\leq\delta_0
	\quad\Longrightarrow\quad
	d(\widetilde m_q,\widetilde m_{q'})<r_2/2.
	\]
	Hence the second curvature condition in Assumption~\ref{ass:frechet_curvature} applies, and
	\[
	d(\widetilde m_q,\widetilde m_{q'})
	\leq
	C\|W_q-W_{q'}\|_{P_X,2}^{1/\kappa_2}.
	\]
	Thus the movement of the center $\widetilde m_q$ is controlled by the same weight-class metric used to cover the finite-dimensional index $q=(\beta,t)$.
	
	This observation allows us to adapt the product-entropy argument of Chen and M\"uller~\cite{chen2022uniform}. Since $\mathscr W_h\subset\mathscr W_h^*$ and $\mathscr W_h^*$ is of VC type, its covering numbers are polynomial uniformly over probability measures.
	
	Fix $0<\eta<1$. We first construct an $L^2(P_X)$ net for $\mathscr W_h$ with radius $\delta_P=c_0(\eta r)^{\kappa_2}$, where $c_0>0$ is sufficiently small, and choose its centers from $\mathscr W_h$. Let $W_{q'}$ be the representative associated with $W_q$. Then $\|W_q-W_{q'}\|_{P_X,2}\leq2\delta_P$. Choosing $c_0$ sufficiently small ensures both $2\delta_P\leq\delta_0$ and
	\[
	d(\widetilde m_q,\widetilde m_{q'})
	\leq
	C\eta r.
	\]
	After decreasing $c_0$ further if necessary, we may take the constant on the right-hand side to be at most $r/2$. Hence $d(\omega,\widetilde m_q)\leq r$ implies $d(\omega,\widetilde m_{q'})\leq3r/2$.
	
	Now let $Q$ be an arbitrary probability measure on the sample space, and let $Q_X$ denote its $X$-marginal. Within each of the preceding $L^2(P_X)$ cells, take an $L^2(Q_X)$ net for the weight functions with radius $c_1\eta h^{-1}$, where $c_1>0$ is sufficiently small. The uniform VC-type entropy of $\mathscr W_h^*$ implies that the number of such representatives is polynomial in $\eta^{-1}$, uniformly in $Q$. Denote a resulting weight representative by $W^*$.
	
	For each first-stage representative $q'$, cover $B_{3r/2}(\widetilde m_{q'})$ by $d$-balls of radius $c_2\eta r$, and let $\omega^*$ denote a corresponding representative. Consider
	\[
	g^*(x,y)
	=
	W^*(x)
	\left[
	d^2(y,\omega^*)-d^2(y,\widetilde m_{q'})
	\right].
	\]
	Using $|d^2(y,z_1)-d^2(y,z_2)|\leq2D_\Omega d(z_1,z_2)$ together with $\sup_{w\in\mathscr W_h}\|w\|_\infty\leq Ch^{-1}$, we obtain, for sufficiently small $c_0,c_1,c_2$,
	\[
	\|g_{q,\omega}-g^*\|_{Q,2}
	\leq
	C\eta rh^{-1},
	\qquad
	g_{q,\omega}(x,y)
	=
	W_q(x)
	\left[
	d^2(y,\omega)-d^2(y,\widetilde m_q)
	\right].
	\]
	Thus, taking a constant envelope $G_{h,r}$ of order $rh^{-1}$, the preceding construction yields a uniform $L^2(Q)$ covering of $\mathscr G_{h,r}$.
	
	By Step~1, there exists $C_b<\infty$ such that
	\[
	\sup_{(\beta,t)\in\mathcal I_0}
	d(\widetilde m_{\beta,t},m_{\beta,t})
	\leq
	C_bh^{2/(\kappa_1-1)}.
	\]
	Since $a_n\geq h^{2/(\kappa_1-1)}$, if $L>2C_b$ and $r\geq La_n$, then
	\[
	B_{3r/2}(\widetilde m_{\beta,t})
	\subset
	B_{2r}(m_{\beta,t})
	\]
	uniformly over $(\beta,t)\in\mathcal I_0$.
	
	Consequently, there exist constants $C_0,C_1,C_2>0$, independent of $n,h,r$, such that, for $0<\eta<1$ and $La_n\leq r\leq2r_2$,
	\[
	\sup_Q
	N\!\left(
	\eta\|G_{h,r}\|_{Q,2},
	\mathscr G_{h,r},
	L^2(Q)
	\right)
	\leq
	C_1(\eta rh^2)^{-C_0}
	\sup_{\beta\in\mathcal N_0}
	\sup_{t\in\mathcal T_\beta}
	N\!\left(
	C_2\eta r,
	B_{2r}\{m_{\beta,t}\},
	d
	\right).
	\]
	The precise polynomial power is immaterial.
	
	By the choice $r_2\leq r_E/4$, whenever $r\leq2r_2$ we have $2r\leq r_E$. Hence Assumption~\ref{ass:frechet_entropy}, after a fixed rescaling of its radius, gives
	\[
	\sup_Q
	\int_0^1
	\sqrt{
		1+
		\log
		N\!\left(
		\eta\|G_{h,r}\|_{Q,2},
		\mathscr G_{h,r},
		L^2(Q)
		\right)
	}
	\,d\eta
	=
	O\!\left\{\sqrt{-\log(rh)}\right\},
	\]
	uniformly for $La_n\leq r\leq2r_2$.
	
	The uniform-entropy maximal inequality for empirical processes therefore yields
	\[
	E^*\{\Delta_{B,n}(r)\}
	\leq
	C\frac{r}{\sqrt n\,h}\sqrt{-\log(rh)},
	\qquad
	La_n\leq r\leq2r_2.
	\]
	
	For every fixed $\varepsilon>0$, $\sqrt{-\log(rh)}\leq\sqrt{-\log r}+\sqrt{-\log h}$. Since $\sup_{0<r\leq1}r^{\varepsilon/2}\sqrt{-\log r}<\infty$, we have $\sqrt{-\log r}\leq C_\varepsilon r^{-\varepsilon/2}$. Consequently,
	\[
	E^*\{\Delta_{B,n}(r)\}
	\leq
	C\frac1{\sqrt n\,h}
	\left\{
	r^{1-\varepsilon/2}
	+
	r\sqrt{-\log h}
	\right\},
	\qquad
	La_n\leq r\leq2r_2.
	\]
	
	For the empirical-weight component, define
	\[
	R_n
	=
	\lambda_n^{-1}
	\sup_{(\beta,t)\in\mathcal I_0}
	\frac1n\sum_{i=1}^n
	\left|
	\widehat S_{i,h}(t,\beta)
	-
	S_h(U_{i,\beta},t,\beta)
	\right|.
	\]
	The preceding weight approximation gives $R_n=O_p(1)$. Let $M_n=h^{-1/4}$ and $\mathcal A_n=\{R_n\leq M_n\}$. Since $M_n\to\infty$, $P(\mathcal A_n)\to1$, and $M_nh^{1/2}=h^{1/4}\to0$.
	
	Let $c_n=(nh^2)^{-1/2}$. Since $\lambda_n=h^{1/2}c_n\sqrt{-\log h}$, on $\mathcal A_n$, uniformly for $0<r\leq1$,
	\[
	\Delta_{A,n}(r)
	\leq
	CM_nr\lambda_n
	=
	CM_nh^{1/2}r c_n\sqrt{-\log h}.
	\]
	Thus the empirical-weight oscillation is uniformly negligible, on $\mathcal A_n$, relative to $r c_n\sqrt{-\log h}$.
	
	Define
	\[
	b_{n,1}
	=
	c_n^{1/(\kappa_2-1+\varepsilon/2)}
	=
	(nh^2)^{-1/\{2(\kappa_2-1)+\varepsilon\}},
	\qquad
	b_{n,2}
	=
	\left(
	\frac{nh^2}{-\log h}
	\right)^{-1/\{2(\kappa_2-1)\}}.
	\]
	Then
	\[
	c_n=b_{n,1}^{\kappa_2-1+\varepsilon/2},
	\qquad
	c_n\sqrt{-\log h}=b_{n,2}^{\kappa_2-1}.
	\]
	By definition,
	\[
	a_n
	=
	\max\left\{
	h^{2/(\kappa_1-1)},
	b_{n,1},
	b_{n,2}
	\right\},
	\]
	and hence $a_n\geq b_{n,1}$ and $a_n\geq b_{n,2}$.
	
	Define $\mathcal B_n=\{D_n<r_2\}$. Since $D_n=o_p(1)$, $P(\mathcal B_n)\to1$. On $\mathcal B_n$, for every $(\beta,t)\in\mathcal I_0$,
	\[
	d(\widehat m_{\beta,t},\widetilde m_{\beta,t})
	\leq
	D_n
	<
	r_2.
	\]
	Hence the minimizing property of $\widehat m_{\beta,t}$ and Assumption~\ref{ass:frechet_curvature} imply
	\[
	c_2d(\widehat m_{\beta,t},\widetilde m_{\beta,t})^{\kappa_2}
	\leq
	\left|
	Z_{n,h}(\widehat m_{\beta,t},t,\beta)
	-
	Z_{n,h}(\widetilde m_{\beta,t},t,\beta)
	\right|.
	\]
	
	Fix a sufficiently large constant $L>2C_b$. For $j\geq1$, define
	\[
	\mathcal E_{n,j}(L)
	=
	\left\{
	2^{j-1}La_n
	<
	D_n
	\leq
	2^jLa_n
	\right\},
	\qquad
	s_{n,j}=2^{j-1}La_n,
	\qquad
	r_{n,j}=2^jLa_n.
	\]
	On $\mathcal E_{n,j}(L)\cap\mathcal B_n$, there exists $(\beta,t)\in\mathcal I_0$ such that
	\[
	s_{n,j}
	<
	d(\widehat m_{\beta,t},\widetilde m_{\beta,t})
	\leq
	D_n
	<
	r_2,
	\]
	and $d(\widehat m_{\beta,t},\widetilde m_{\beta,t})\leq r_{n,j}$. Therefore, whenever $s_{n,j}<r_2$,
	\[
	c_2s_{n,j}^{\kappa_2}
	\leq
	\Delta_n(r_{n,j})
	\leq
	\Delta_{A,n}(r_{n,j})
	+
	\Delta_{B,n}(r_{n,j}).
	\]
	Since $r_{n,j}=2s_{n,j}<2r_2\leq1$, all the preceding local oscillation bounds apply.
	
	We first control the empirical-weight term on $\mathcal A_n$. Since $a_n\geq b_{n,2}$ and $c_n\sqrt{-\log h}=b_{n,2}^{\kappa_2-1}$,
	\[
	c_n\sqrt{-\log h}
	\leq
	a_n^{\kappa_2-1}.
	\]
	Therefore, on $\mathcal A_n$,
	\[
	\frac{\Delta_{A,n}(r_{n,j})}{s_{n,j}^{\kappa_2}}
	\leq
	CM_nh^{1/2}
	\frac{r_{n,j}a_n^{\kappa_2-1}}{s_{n,j}^{\kappa_2}}
	\leq
	CM_nh^{1/2}L^{-(\kappa_2-1)}2^{-j(\kappa_2-1)}.
	\]
	Since $M_nh^{1/2}\to0$, the right-hand side converges to zero uniformly in $j\geq1$. Hence, for all sufficiently large $n$, on $\mathcal A_n$,
	\[
	\Delta_{A,n}(r_{n,j})
	\leq
	\frac{c_2}{2}s_{n,j}^{\kappa_2}
	\]
	for every relevant shell. Consequently,
	\[
	\mathcal E_{n,j}(L)\cap\mathcal A_n\cap\mathcal B_n
	\subset
	\left\{
	\Delta_{B,n}(r_{n,j})
	\geq
	\frac{c_2}{2}s_{n,j}^{\kappa_2}
	\right\}.
	\]
	By Markov's inequality and the population-weight oscillation bound,
	\[
	P\{
	\mathcal E_{n,j}(L)
	\cap\mathcal A_n
	\cap\mathcal B_n
	\}
	\leq
	C\frac{c_nr_{n,j}^{1-\varepsilon/2}}
	{s_{n,j}^{\kappa_2}}
	+
	C\frac{c_n\sqrt{-\log h}\,r_{n,j}}
	{s_{n,j}^{\kappa_2}}.
	\]
	For the first term, using $c_n=b_{n,1}^{\kappa_2-1+\varepsilon/2}$ and $a_n\geq b_{n,1}$,
	\[
	\frac{
		c_n(2^jLa_n)^{1-\varepsilon/2}
	}{
		(2^{j-1}La_n)^{\kappa_2}
	}
	\leq
	C
	L^{-(\kappa_2-1+\varepsilon/2)}
	2^{-j(\kappa_2-1+\varepsilon/2)}.
	\]
	For the second term, using $c_n\sqrt{-\log h}=b_{n,2}^{\kappa_2-1}$ and $a_n\geq b_{n,2}$,
	\[
	\frac{
		c_n\sqrt{-\log h}\,(2^jLa_n)
	}{
		(2^{j-1}La_n)^{\kappa_2}
	}
	\leq
	C
	L^{-(\kappa_2-1)}
	2^{-j(\kappa_2-1)}.
	\]
	Since $\kappa_2>1$, both geometric series are summable. Since $D_n=o_p(1)$, $P(D_n\geq r_2)\to0$. Therefore,
	\[
	P(D_n>La_n)
	\leq
	P(\mathcal B_n^c)
	+
	P(\mathcal A_n^c)
	+
	\sum_{\substack{j\geq1:\\ s_{n,j}<r_2}}
	P\{
	\mathcal E_{n,j}(L)
	\cap\mathcal A_n
	\cap\mathcal B_n
	\}.
	\]
	Using the preceding shell bounds and extending the finite sums to infinite geometric series,
	\[
	\begin{aligned}
		P(D_n>La_n)
		\leq{}&
		P(\mathcal B_n^c)
		+
		P(\mathcal A_n^c)
		\\
		&+
		CL^{-(\kappa_2-1+\varepsilon/2)}
		\sum_{j=1}^{\infty}
		2^{-j(\kappa_2-1+\varepsilon/2)}+
		CL^{-(\kappa_2-1)}
		\sum_{j=1}^{\infty}
		2^{-j(\kappa_2-1)}.
	\end{aligned}
	\]
	Since $\kappa_2>1$, both geometric series are finite. Moreover, $P(\mathcal B_n^c)\to0$ and $P(\mathcal A_n^c)\to0$. Hence
	\[
	\limsup_{n\to\infty}P(D_n>La_n)
	\leq
	CL^{-(\kappa_2-1+\varepsilon/2)}
	+
	CL^{-(\kappa_2-1)}.
	\]
	Letting $L\to\infty$ gives $D_n=O_p(a_n)$.
	
	Combining this stochastic bound with the smoothing-bias result from
	Step 1,
	\[
	\sup_{(\beta,t)\in\mathcal I_0}
	d(\widetilde m_{\beta,t},m_{\beta,t})
	=
	O\!\left(
	h^{2/(\kappa_1-1)}
	\right)
	=
	O(a_n),
	\]
	we obtain
	\[
	\begin{aligned}
		&
		\sup_{\beta\in\mathcal N_0}
		\sup_{t\in\mathcal T_\beta}
		d\!\left\{
		\widehat m_{\oplus,h}(t,\beta),
		m_\oplus(t,\beta)
		\right\}\leq
		\sup_{(\beta,t)\in\mathcal I_0}
		d(\widehat m_{\beta,t},\widetilde m_{\beta,t})
		+
		\sup_{(\beta,t)\in\mathcal I_0}
		d(\widetilde m_{\beta,t},m_{\beta,t})=
		O_p(a_n).
	\end{aligned}
	\]
\end{proof}

\vspace{1em}

\begin{proof}[\textbf{Proof of Theorem~\ref{thm:frechet_prediction_rate}}]
	By the Theorem~\ref{thm:beta_asymptotic_normality} for $\widehat\beta$, which follows
	under Assumptions~\ref{ass:moment},
	\ref{ass:identification}, and
	\ref{ass:Local curvature},
	\[
	\|\widehat\beta-\beta_0\|
	=
	O_p(n^{-1/2}).
	\]
	In particular, since $\mathcal N_0$ is a neighborhood of $\beta_0$,
	\[
	P(\widehat\beta\in\mathcal N_0)\longrightarrow1.
	\]
	
	Recall that
	\[
	\widehat Y_\oplus(x)
	=
	\widehat m_{\oplus,h}
	(x^\top\widehat\beta,\widehat\beta)
	\]
	and
	\[
	Y_\oplus(x)
	=
	m_\oplus(x^\top\beta_0,\beta_0).
	\]
	On the event $\{\widehat\beta\in\mathcal N_0\}$, the triangle
	inequality gives, for every $x\in\mathcal X$,
	\[
	\begin{aligned}
		d\!\left\{
		\widehat Y_\oplus(x),
		Y_\oplus(x)
		\right\}
		&\leq
		d\!\left\{
		\widehat m_{\oplus,h}
		(x^\top\widehat\beta,\widehat\beta),
		m_\oplus
		(x^\top\widehat\beta,\widehat\beta)
		\right\}\\
		&\quad+
		d\!\left\{
		m_\oplus
		(x^\top\widehat\beta,\widehat\beta),
		m_\oplus
		(x^\top\beta_0,\beta_0)
		\right\}.
	\end{aligned}
	\]
	
	Since $x^\top\widehat\beta\in\mathcal T_{\widehat\beta}$ for every
	$x\in\mathcal X$, Theorem~\ref{thm:uniform_frechet_rate} implies
	\[
	\begin{aligned}
		&\sup_{x\in\mathcal X}
		d\!\left\{
		\widehat m_{\oplus,h}
		(x^\top\widehat\beta,\widehat\beta),
		m_\oplus
		(x^\top\widehat\beta,\widehat\beta)
		\right\}\\
		&\quad\leq
		\sup_{\beta\in\mathcal N_0}
		\sup_{t\in\mathcal T_\beta}
		d\!\left\{
		\widehat m_{\oplus,h}(t,\beta),
		m_\oplus(t,\beta)
		\right\}
		=
		O_p(a_n).
	\end{aligned}
	\]
	
	By Assumption~\ref{ass:link_stability},
	\[
	\begin{aligned}
		&\sup_{x\in\mathcal X}
		d\!\left\{
		m_\oplus
		(x^\top\widehat\beta,\widehat\beta),
		m_\oplus
		(x^\top\beta_0,\beta_0)
		\right\}\\
		&\quad\leq
		C\|\widehat\beta-\beta_0\|^\tau
		=
		O_p(n^{-\tau/2}).
	\end{aligned}
	\]
	
	Combining the preceding two bounds yields, on an event whose
	probability tends to one,
	\[
	\sup_{x\in\mathcal X}
	d\!\left\{
	\widehat Y_\oplus(x),
	Y_\oplus(x)
	\right\}
	=
	O_p\!\left(
	a_n+n^{-\tau/2}
	\right).
	\]
	This proves the result.
\end{proof}

\vspace{1em}

\begin{proof}[\textbf{Proof of Corollary~\ref{cor:frechet_prediction_rate}}]
	When $\kappa_1=\kappa_2=2$,
	\[
	a_n
	=
	\max\left\{
	h^2,\,
	(nh^2)^{-1/(2+\varepsilon)},\,
	\left(
	\frac{nh^2}{-\log h}
	\right)^{-1/2}
	\right\}.
	\]
	The first term is increasing in $h$, whereas the second term is
	decreasing in $h$. Hence, their maximum is minimized in order by
	balancing them:
	\[
	h^2
	\asymp
	(nh^2)^{-1/(2+\varepsilon)}.
	\]
	Solving this relation gives
	\[
	h\asymp n^{-1/(6+2\varepsilon)}
	\]
	and
	\[
	h^2
	\asymp
	(nh^2)^{-1/(2+\varepsilon)}
	\asymp
	n^{-1/(3+\varepsilon)}.
	\]
	Moreover, for any bandwidth sequence,
	\[
	\max\left\{
	h^2,\,
	(nh^2)^{-1/(2+\varepsilon)}
	\right\}
	\]
	cannot have an order smaller than $n^{-1/(3+\varepsilon)}$.
	Thus, the stated bandwidth is order-optimal for the first two terms
	in $a_n$.
	
	Under this bandwidth choice,
	$nh^2\asymp n^{(2+\varepsilon)/(3+\varepsilon)}$ and
	$-\log h\asymp\log n$. Therefore,
	\[
	\begin{aligned}
		\left(
		\frac{nh^2}{-\log h}
		\right)^{-1/2}
		&\asymp
		(\log n)^{1/2}
		n^{-(2+\varepsilon)/\{2(3+\varepsilon)\}}\\
		&=
		o\!\left(n^{-1/(3+\varepsilon)}\right),
	\end{aligned}
	\]
	because
	\[
	\frac{2+\varepsilon}{2(3+\varepsilon)}
	-
	\frac{1}{3+\varepsilon}
	=
	\frac{\varepsilon}{2(3+\varepsilon)}
	>0.
	\]
	Hence the third term does not affect the optimal order, and
	\[
	a_n
	=
	O\!\left(n^{-1/(3+\varepsilon)}\right).
	\]
	The bandwidth also satisfies $h\to0$ and
	\[
	\frac{nh^2}{-\log h}
	\asymp
	\frac{n^{(2+\varepsilon)/(3+\varepsilon)}}{\log n}
	\longrightarrow\infty.
	\]
	
	Theorem~\ref{thm:frechet_prediction_rate} now yields
	\[
	\sup_{x\in\mathcal X}
	d\!\left\{
	\widehat Y_\oplus(x),
	Y_\oplus(x)
	\right\}
	=
	O_p\!\left(
	n^{-1/(3+\varepsilon)}
	+
	n^{-\tau/2}
	\right).
	\]
	If $\tau=1$, then
	$n^{-1/2}=o\{n^{-1/(3+\varepsilon)}\}$, and hence
	\[
	\sup_{x\in\mathcal X}
	d\!\left\{
	\widehat Y_\oplus(x),
	Y_\oplus(x)
	\right\}
	=
	O_p\!\left(n^{-1/(3+\varepsilon)}\right).
	\]
\end{proof}

\end{document}